\documentclass[11pt,letterpaper]{article}
\usepackage[T1]{fontenc}
\usepackage{lmodern}
\usepackage[margin=1in]{geometry}
\usepackage{mathtools,amssymb,amsthm,booktabs,graphicx,microtype}
\usepackage{array,xcolor,caption,enumitem,needspace,tikz}
\usepackage{xurl,placeins}
\usepackage[hidelinks]{hyperref}
\newenvironment{keywords}{\par\smallskip\noindent\textbf{Keywords.} }{\par}
\definecolor{ink}{HTML}{152F47}
\definecolor{lake}{HTML}{00605B}
\definecolor{graytext}{HTML}{4C5964}
\definecolor{rust}{HTML}{A74428}
\hypersetup{pdftitle={Can a Fund Deliver a Forecast?},pdfauthor={Yiming Ma and Xinyu Chen},
 pdfsubject={Delegated investment and the value of financial research},
 pdfkeywords={Delegated investment, Portfolio choice, Information design, Performance fees}}
\graphicspath{{figures/}}
\newtheorem{theorem}{Theorem}
\newtheorem{proposition}{Proposition}
\newtheorem{corollary}{Corollary}
\newtheorem{lemma}{Lemma}
\newcommand{\R}{\mathbb R}
\newcommand{\E}{\mathbb E}

\newcommand{\C}{\mathcal C}

\newcommand{\1}{\mathbf 1}
\newcommand{\KL}{D_{\rm KL}}
\newcommand{\rank}{\operatorname{rank}}

\newcommand{\entry}[1]{\par\noindent\hangindent=1.4em\hangafter=1 #1\par}

\newcommand{\AIdisclosure}{The authors used OpenAI Codex (GPT-6) to help formulate the research questions, review the literature, construct examples and counterexamples, develop and check proofs, write and test the numerical code, and draft and revise the manuscript. The authors oversaw the analysis and take responsibility for the results, code and final text.}

\newcommand{\appendixheader}{%
  \numberwithin{equation}{section}%
  \numberwithin{table}{section}%
  \numberwithin{figure}{section}%
}

\title{Can a Fund Deliver a Forecast?\thanks{\AIdisclosure}}
\author{Yiming Ma \and Xinyu Chen\thanks{Corresponding author. Email: \href{mailto:heartie.chen@connect.polyu.hk}{heartie.chen@connect.polyu.hk}.}}
\date{15 December 2026}

\begin{document}
\pdfbookmark[1]{Can a Fund Deliver a Forecast?}{titlepage}
\maketitle
\begin{abstract}
\noindent A manager who puts capital at risk can demonstrate trading skill. Investors who subscribe before the forecast also need to know whether the manager is right when they invest more. Separate records of calls and positions can leave that question open. In complete markets, a binary forecast guarantees a gain precisely when the investor cannot simulate it from private information. The minimum fund count then equals the size of the smallest set of states on which simulation fails, minus one. In a six-state market with an interaction hedge, we impose a five percent limit on the probability of approving a mandate below a return hurdle under any admissible law. With one fund and separate records, the best guaranteed probability of hiring the benchmark manager lies between ten and fifteen percent. A vote on matched records or a second fund raises it to one. A binding randomized program achieves the same result with one fund at a time if relative orders can change after the draw. Fixed relative orders eliminate this benefit.

\end{abstract}
\par

\section{Introduction}

When can performance pay replace due diligence? Consider a pension plan that hires a manager to forecast the market. The plan's investment office chooses which industries to overweight before the manager makes the call. By putting capital at risk, the manager can demonstrate skill. What does the plan learn about the return on the dollars it will actually invest?

Suppose the plan wants to expand its existing positions when the market outlook improves. Two desks, one overweight technology and the other underweight, both want more market exposure. They want opposite adjustments to technology exposure. A pooled fund gives each dollar the same return. Each desk can choose how much to invest, but it must place its order before the call. The plan needs to know whether the manager tends to be right when the desk invests more. Separate records of positions and calls can leave that question unanswered indefinitely.

The plan approves a standing mandate before either party receives new information. It limits the probability of hiring a manager whose expected gain for the client, net of fees, falls below a stated hurdle. The limit applies to every admissible joint distribution, including those under which the manager has no skill. The manager knows its own performance and can decline the mandate to trade privately.

Theorem~\ref{th:launch} compares contracts for the same manager in a six-state market. The buyer can trade the market, a sector spread and their product. It caps the probability of hiring below the hurdle at five percent under every admissible law. With one fund, separate records and a test of each selected mandate, the best guaranteed probability of hiring the target manager lies between ten and fifteen percent, however long the history. With 1,191 independent observations, a custodian can raise that probability to one by reporting the outcome of a single vote on matched records. A second fund can achieve the same result without matching. The manager's signature puts a floor on the performance of the proposed trade. It leaves open which client position benefits.

The plan could also approve a program that alternates between two strategies. If the manager commits before the draw and the plan can adjust orders to the selected strategy, the same fee schedule secures approval with one fund operating at a time and no history. If relative orders are fixed before the draw, a single fixed mandate does at least as well under every joint distribution.

Two contractual rights determine what a signature reveals. When the manager knows how calls and positions overlap, paying on the client's realized profits can induce the manager to choose the fund that fits the client. When the manager can earn more privately on pledged capital, a less skilled rival with lower costs may profitably imitate every acceptable offer. Section~\ref{sec:shorter} gives the threshold at which a statistical test becomes necessary even with direct execution and a full archive.

How many funds does a buyer need for a positive guarantee? Theorem~\ref{th:main} links this number to the smallest set of states on which simulation in the sense of Blackwell (1953) fails. The test adds a common portfolio constraint to the robust aggregation problem of de Oliveira et al.\ (2026). Admati and Pfleiderer (1990) compare direct sales of information with sales through a fund. Deb et al.\ (2018) and Bates et al.\ (2026) show how contingent rewards can screen sellers. Our question is what the buyer can implement once a seller has passed the screen. Li (2023) studies information aggregation through profit sharing. In our model, whose profits determine the payment governs what the seller can reveal. Appendix~\ref{app:related} develops these comparisons.

We use US equity returns to price the decision to match records. At higher option prices, two industry pairs pass a finite-sample test for the matched purchase even though every unlinked fund with fully funded standing orders fails to cover the fee. The calculation fixes the manager's forecasting ability and lets the investor trade the repriced options independently.

\section{Trading before and after a forecast}\label{sec:model}

There are $n\ge2$ terminal states $i$ with probabilities $p_i>0$ and strictly positive state prices $q_i$ summing to one. A portfolio is its payoff vector. The safe asset pays one. The investor starts with one dollar. Both parties take prices as given and can trade every state claim at these prices. There is no market in securities written on the private report itself. Information need not be public before trading closes.

The investor observes $X\in\{1,\ldots,m\}$. Later the manager observes $Y\in\{1,\ldots,r\}$, $r\ge2$. The records give
\[
        w_{ix}=\Pr(X=x\mid i),\qquad g_{iy}=\Pr(Y=y\mid i).
\]
Both arrays are strictly positive and row stochastic. The records could equivalently be given as distributions of calibrated posterior probabilities with the frequencies of their messages. Put $\mu_x=\sum_i p_iw_{ix}$ and $r_{xi}=p_iw_{ix}/\mu_x$ for the investor's posterior, with two subscripts distinguishing this from the number of reports.

A possible match in state $i$ is a stochastic matrix $Z$ whose row $x$ specifies the report distribution conditional on $x,i$. Define
\begin{equation}\label{eq:C}
 \C_i=\{Z\in\R_+^{m\times r}: Z\1=\1,\ w_i^\top Z=g_i^\top\}.
\end{equation}
Here $w_i$ and $g_i$ are column vectors of state-specific frequencies. A joint law uses one $Z_i\in\C_i$ per state and gives $(i,x,y)$ mass $p_i w_{ix} Z_i(x,y)$. Every such law can be generated by drawing the signals first and the terminal state last. Both parties trade before the state is realized.

The investor has a strictly increasing, strictly concave differentiable utility $U$ with positive derivative on positive wealth. We assume interior conditional optima given $X$ alone. Denote these portfolios by $W_x^0$, each of price one. Thus
\begin{equation}\label{eq:FOC}
            r_{xi} U'(W^0_{xi})=\lambda_x q_i,\qquad \lambda_x>0.
\end{equation}
For log utility $q_i W^0_{xi}=r_{xi}$. We use this private optimum as the benchmark for each mandate.

\subsection{The two products}

The investor evaluates a mandate before either signal arrives. For example, a sponsor approves the annual rule at date zero. At date one its desk sees $X$ and selects the prescribed subscriptions. At date two the manager sees $Y$ and trades. The sponsor can execute a contingent rule but cannot demand a fresh guarantee at date one. Under direct purchase, the investor receives $Y$ in time to choose any positive $W_{xy}$ of price one. A separately managed account that can act on both inputs can implement the same set of payoffs.

With $k$ funds, each fund $j$ trades after $Y$ and delivers a unit-cost nonnegative payoff $F^j_y$ per dollar. After $X$ and before $Y$, the investor chooses holdings $a_{xj}$ and may retain any personal portfolio independent of $Y$. Equivalently,
\begin{equation}\label{eq:pooled}
         W_{xy}=B_x+\sum_{j=1}^k a_{xj}(F^j_y-\1),
          \qquad q^\top B_x=1,\qquad W_{xy}>0.
\end{equation}
The sponsor chooses fund policies and subscription rules jointly at date zero. Each fund's trading policy is fixed before subscriptions arrive. The manager cannot use order size to tailor the portfolio to a particular subscriber. We allow signed subscriptions, so the investor can use a fund as an overlay or choose zero exposure.

The actual personal book is $B_x-\1\sum_j a_{xj}$. We call the implementation \emph{unlevered} when subscriptions and that book are nonnegative in all states. Unless specified, the more permissive rule \eqref{eq:pooled} applies. It includes a plan that retains custody of its assets and uses funded exposures or zero-cost swaps. A managed dollar here is a distinct contingent payoff. Multiple share classes of the same portfolio with no payoff differences do not add a trading direction.\footnote{For institutional context, the SEC's Form N-PORT, General Instructions, defines a series through undivided interests in a portfolio. SEC Release IA-4509, Section II.A.1, describes aggregate reporting for separately managed accounts. This initial comparison prices gross portfolios. Section~\ref{sec:launch} adds charges and a participation decision.}

The guaranteed improvement of a policy is
\begin{equation}\label{eq:criterion}
 L(W)=\min_{Z_i\in\C_i}\
       \sum_{i,x,y}p_iw_{ix}Z_i(x,y)
                  \{U(W_{xy}(i))-U(W^0_{xi})\}.
\end{equation}
Write $V_k$ for the supremum of $L(W)$ under \eqref{eq:pooled} and $V_D$ for its supremum under direct access. The outside option guarantees zero. Under log utility a proportional fee $f$ paid before trading changes gross gain $V$ to $V+\log(1-f)$. The maximum fee as a share of wealth is $1-\exp(-V)$. We report log gains in log basis points, equal to $10^4$ times the expected change in natural log wealth. For each match the criterion averages over the investor's private signal. Appendix~\ref{sec:timing} examines approval after the investor learns more about the signal.

\subsection{Known dependence and a single risky trade}\label{sec:benchmark}

For a known joint law, a positive direct gain implies that some client message contributes a strictly positive conditional gain. Design one fund to follow that message's direct policy after every report. Subscribe with the whole dollar at that message alone and retain the private optimum otherwise. This implements a positive gain even under advance subscription. With separate records the profitable message may change with the match. The argument would require one message and policy that work uniformly.

Conversely, even with unknown dependence, if only one risky direction trades and the report is binary, every feasible half difference $(W_{x,+}-W_{x,-})/2$ is a scalar multiple of the same trade. A fund can take a small position in either direction, with the client rescaling its units. The average remains in the private book. One fund then replicates every direct plan under signed trading.

\subsection{A test using only the records}

Call the manager \emph{simulable on $S$} if there exists a single matrix $Z$ belonging to every $\C_i$ for $i\in S$. Such a matrix is a rule for generating the report from $X$ plus randomization. The rule cannot use $i$. Simulability on all states is equivalent to $Y$ being a garbling of $X$. In the binary case write $z_x=\Pr(Y=+\mid x)$ and $g_i=\Pr(Y=+\mid i)$ when no confusion arises. The test on $S$ becomes
\begin{equation}\label{eq:binary}
        0\le z_x\le1,\qquad \sum_x w_{ix}z_x=g_i
                                      \quad \text{for every }i\in S.
\end{equation}
Each set consists of the investor's possible simulation probabilities in one state. The test contains neither preferences nor state prices.

\Needspace{5\baselineskip}
\begin{theorem}[The first dollar of research value]\label{th:main}
For a binary manager report and $k\ge1$,
\[
       V_k>0
       \quad\Longleftrightarrow\quad
       \text{simulation fails on some } S \text{ with } |S|\le k+1 .
\]
The equivalence holds for every utility satisfying the assumptions above, with an interior optimum as in \eqref{eq:FOC}. Direct access has positive value precisely when simulation fails on the whole market. Whenever $V_k>0$, an unlevered mandate can deliver a strict gain with wealth unchanged outside the witnessing states.
\end{theorem}

If the full test passes, both direct and delegated access have zero value. Otherwise the minimum fund count is the size of a smallest failed test minus one, and at most $\min(m,n-1)$ funds suffice for a strict gain. In practice the records can be checked by linear feasibility on the relevant subsets.

The proof in Appendix~\ref{sec:proof} uses subscriptions to weight the conditional frequencies of the report. If one law makes all $k$ weighted frequencies constant across states, every funded adjustment has nonpositive value at the tangent to the initial book. Otherwise a small position earns a strict gain. With a binary report the projected sets lie in $k$ dimensions. Helly's theorem bounds the number of states needed to witness separation. Conversely, the separating vectors for a failed test on at most $k+1$ states sum to zero. They span at most $k$ dimensions, so $k$ zero-price adjustments suffice.

For example, a sponsor forecasting the leading sector in a rising market can hold $90\%$ of its up-market exposure in a twenty-sector index and tilt $10\%$ to its favorite. A manager predicts the sign of the market with $52.5\%$ accuracy. In Appendix~\ref{sec:assets} one fund delivers the entire forecast if only the market trades. Once sector securities trade, at least ten strategies are needed for a positive guarantee and the direct fee ceiling stays at $12.50$ basis points. The change operates through the private book. We will also find a loss from broader trading access when that book stays fixed.

\section{When does a fund need a custodian?}\label{sec:six}

An institution has two possible positions. The sponsor knows the manager's accuracy in each state and can purchase an additional trade, a comparison of historical records or both.

The market $H=\pm1$ and a market-neutral spread $R=-1,0,1$ are independent and uniform. The six states have equal probabilities and prices. With log utility, the private desk receives $X=\pm1$ and holds
\[
        \Pr(X=x\mid H,R)=(1+xbR)/2,\qquad
        W_x^0=1+xbR,\qquad 0<b\le 1/2 .
\]
The book is optimal even if every state claim trades. The manager makes a binary market call $Y\in\{-1,1\}$ and publicly documents $\E[Y\mid H,R]=\gamma H$, $0<\gamma<1$. The original market offers cash and the two risky trades $H$ and $R$. The additional contract pays $HR$. Both sides get the same rights. The custodian can send one yes/no answer about the joint population record before the sponsor chooses which single portfolio to launch. Neither the current market call nor the next private position is observed at launch.

\begin{theorem}[Which purchases are indispensable?]\label{th:six}
Write $g_1=b/(3+b)$ and $g_2=2b/(3+b)$. The purchases required for a positive guaranteed gain from one fund depend on skill.
\begin{enumerate}[leftmargin=1.7em,itemsep=1pt]
\item If $0<\gamma\le g_1$, both the new trade and the matched answer are necessary and together sufficient. Without the trade even a direct buyer cannot secure a gain.
\item If $g_1<\gamma\le g_2$, the trade is necessary and sufficient without a match.
\item If $g_2<\gamma<1$, the original market already suffices without a match.
\end{enumerate}
With the new trade, direct value is $d(\gamma)=[(1+\gamma)\log(1+\gamma)+(1-\gamma)\log(1-\gamma)]/2$. One bit and one unlevered fund secure at least half of this value in every region.
\end{theorem}

With $b=1/4$, the two critical hit rates are $53.85\%$ and $57.69\%$. At $52.5\%$ no single fund can guarantee a positive fee from the separate records, even with the interaction trade. Matching the history changes the offering. A single question about where the correct forecasts occurred can secure at least $6.25$ of the $12.51$ log basis points available per period. At $55\%$ only the new trade is needed for a first dollar. At $60\%$ neither purchase is necessary. Willingness to pay for more than a first dollar can persist.

Market completeness matters for Theorem~\ref{th:main}. At $R=0$ the two market signs have identical client frequencies and different forecasts. Complete markets would let the fund trade just this pair. The span of $1,H,R,HR$ omits $H\mathbf1_{\{R=0\}}$. Add that claim at price zero and buy $\gamma$ units of $1+YH\mathbf1_{\{R=0\}}$ against $W_x^0$ in the $52.5\%$ example. The personal holding stays positive. Both initial books equal one where the fund trades, so one fund earns $d(\gamma)/3$, or $4.168$ gross log basis points, without matching.

\begin{proof}
Put $z_{xr}=\E[YH\mid X=x,R=r]$. The public table imposes
\[
       z_{xr}=\gamma+(x-br)u_r,\qquad |z_{xr}|\le1 .
\]
Every such choice is feasible by taking $\E[Y\mid x,H,r]=Hz_{xr}$. In this construction the spread trade $YR$ has zero derivative separately at each $x$. In any law, the derivative of the common market trade $YH$ is $\gamma-b\E[R u_R]$, since $W_x^0$ cancels the message probability up to a factor of two. The box at $r=1$ implies $u_1\le(1+\gamma)/(1+b)$ and at $r=-1$ it implies $-u_{-1}\le(1+\gamma)/(1+b)$. Thus the common trade is strictly profitable for $\gamma>g_2$. For $\gamma\le g_2$, take $u_r=3\gamma r/(2b)$. The largest absolute entry is at most $\max(\gamma,\gamma/2+3\gamma/(2b))\le1$. Both conditional market derivatives vanish. This one law neutralizes every direct trade in the original market by the tangent bound. Even full knowledge of this law cannot help.

In the enlarged market take subscriptions $1+xb$ and a common direction $YH(1+R)$. Its derivative is $\gamma+bu_0/3$, strictly positive for $\gamma>g_1$ because $|u_0|\le1-\gamma$. Small trades can be funded without borrowing.

For necessity, fix any signed subscriptions $a_+,a_-$. If their sum is zero, $u=0$ suffices. Otherwise let $\theta=(a_+-a_-)/(a_++a_-)$. Neutrality of the market and interaction derivatives requires zero mean and zero first moment in $r$ of
\[
                            w_r=\gamma+(\theta-br)u_r .
\]
By reversing both $x$ and $r$ we may take $\theta\ge0$. At $\theta\ge b$ use $u_0=-3\gamma/\theta$ and $u_{\pm1}=0$. Then $(w_{-1},w_0,w_1)=(\gamma,-2\gamma,\gamma)$. For $0\le\theta<b$ take
\[
 u_0=-3\gamma/b,\quad u_1=3\gamma/(2b),\quad
 u_{-1}=-\frac{3\gamma}{2b}\frac{b-\theta}{b+\theta}.
\]
Here $w_{-1}=w_1=-w_0/2$. All entries obey the box when $\gamma\le g_1$, since $3\gamma/b\le1-\gamma$ and $(1+b)3\gamma/(2b)\le 1-\gamma$. Thus some compatible law nullifies every trade of the proposed fund. The law may depend on the subscriptions. This is why disclosing the whole marginal record can leave a role for matching.

Finally $W_x^0(1+\gamma YH)$ costs one for each report, uses the new trade and gives $d(\gamma)$ under every match. Under conditional independence given the state it is the complete-market posterior portfolio, proving optimality. Let $t=\E[XYH]$. The conditional success scores are $\gamma+xt$. The custodian recommends the positive type if $t\ge0$ and the negative type otherwise. Launch the direct portfolio of the recommended type. That type subscribes with its full dollar and the other keeps its initial book. The recommended type earns at least $d(\gamma)$ in expected log gain and occurs with probability one half. The per-dollar trading instruction is fixed before orders arrive.
\end{proof}

\subsection{Who is allowed to compare the records?}\label{sec:rights}

A time stamp can solve the problem. A desk with dated positions and dated manager calls can perform the comparison itself. Even without a call file, a known exposure and a realized fund return may reveal the call whenever that exposure is nonzero. A common key or a sufficiently detailed joint summary has the same effect. In those cases the buyer belongs in the linked column of the analysis.

Consider instead a risk office that releases frequencies of its private decisions by market state. A procurement team can inspect the manager's registered calls but lacks authority to use the dated positions for evaluating an outside strategy. The manager cannot inspect them either. A custodian already holding the positions might obtain a narrow mandate to run an approved comparison and release the selected portfolio. This requires authorization on both sides and observations of the same decisions. Without that permission, or with nonoverlapping histories, even the custodian cannot supply the service.

There are precedents for separating these rights. The confidentiality provision (V.4) in Fidelity Contrafund's 2024 management contract limits use of confidential material to contracted services and generally requires consent for outside disclosure, with exceptions including public information and required disclosures. Vanguard Wellington's 2026 filing permits release of complete holdings to analytical service providers subject to a written confidentiality and trading restriction. Frequency and lag depend on the use. We assume the contract also restricts access to the private signals behind these holdings.

\subsection{What does the custodian need to know?}

The proof uses a population comparison. Now suppose the custodian has $N$ independent observations. If the two type-specific designs use an exposure $\eta<\gamma$, a vote on $XYH$ recommends which type should trade. A short file makes the recommendation imprecise. For $1{,}191$ independent observations and $\gamma=.05$, requiring at most a $5\%$ probability of choosing a rule whose population gain falls below the target supports only $.0141$ log basis point with these designs and this statistic (Appendix~\ref{sec:binarytest}).

\subsection{Designing the portfolio to economize on matches}\label{sec:center}

The sponsor can use the same sample more effectively by changing the portfolio. Choose a sign $j=\pm1$ and trade
\begin{equation}\label{eq:arm}
           W_{xy}^{j}=1+xbR+s(1+jbx)yH(1+jR),\qquad
           0<s\le\frac{1-b}{2(1+b)} .
\end{equation}
Both types subscribe. They buy $2s(1+jbx)$ units of the same portfolio with return $1+yH(1+jR)/2$. The private book left after payment is nonnegative. If $R=j$, both accounts increase their exposures by the same percentage. If $R=-j$, neither account trades on the call. Dependence between the call and the account affects the log gain only at $R=0$.

Write $L(a,z)=\tfrac12\log(1-a^2)+z\operatorname{arctanh}(a)$, the gain from taking exposure $a$ at signed success rate $z$. Set
\begin{align}
 B(s)&=\tfrac13 L(2s,\gamma)+
       \tfrac16\{L((1+b)s,\gamma)+L((1-b)s,\gamma)\},\nonumber\\
 D(s)&=\tfrac16\{\operatorname{arctanh}((1+b)s)
                     -\operatorname{arctanh}((1-b)s)\}.\label{eq:armvalue}
\end{align}
The population gain is $B(s)+jD(s)u_0$, where $u_0=\E[XYH\mid R=0]$. This follows by evaluating the three spread levels in turn. At the extremes the public performance table suffices. At the middle level the two private books have the same terminal payoff before the trade, but subscribe in different amounts. The question that matters is which subscription tends to be larger when the call is right.

\Needspace{4\baselineskip}
\begin{proposition}[Linking only the middle spread]\label{prop:center}
Suppose the file retains $XYH$ only when $R=0$ and a blank otherwise. Let $K\sim\operatorname{Bin}(N,1/3)$ count paid links, and write
\[
 T_N(u)=\E_K\left[\Pr\{M<K/2\mid K\}+
                 \tfrac12\Pr\{M=K/2\mid K\}\right],\quad
 M\mid K\sim\operatorname{Bin}(K,(1+u)/2).
\]
For $0<\delta<1-\gamma$, the best worst-case failure probability for a target $B(s)-D(s)\delta$ using \eqref{eq:arm} with fixed $s$ is $T_N(\delta)$. Majority among paid links with fair tie breaking attains it.
\end{proposition}
\begin{proof}
A wrong sign loses the target only if $|u_0|>\delta$. The informative observations have mean $u_0$ and their count is independent of that parameter. The error probability decreases with the absolute mean. For sharpness, take opposite means just above the boundary in absolute value and $u_{-1}=u_1=0$. These laws respect the public table. The number of nonblank rows has the same distribution under both alternatives. Conditional on that count, the likelihood ratio gives majority with equal errors under fair tie breaking. Average over the count and approach the boundary.
\end{proof}

At $b=.25$, $\gamma=.05$, $N=1{,}191$, the root of $T_N(\delta)=.05$ is $.0824764$. Optimizing $B(s)-D(s)\delta$ gives $s=.0255505$ and $5.512$ log basis points. This takes 397 links \emph{in expectation}, against 1,191 for the earlier $.0141$ target. Table~\ref{tab:cross} compares both designs using each summary. With the population value of $u_0$ known, the best guarantee in this pair is $7.410$ log basis points.

\begin{table}[htbp]\centering
\caption{The question and the portfolio must be chosen together. Largest nonnegative targets in log basis points per period, rounded for the two specified families at five percent failure. Sizes are fixed before sampling. The public record is known. Zero allows the investor to keep the private book.}
\label{tab:cross}
\begin{tabular}{lrr}
\toprule
 & All $XYH$, no labels & $XYH$ only at $R=0$\\
\midrule
Fund for one client type & $.0141$ & $0$\\
Fund for both types in \eqref{eq:arm} & $0$ & $5.5121$\\
\bottomrule
\end{tabular}
\end{table}

To see why the crossed choices fail, the mean of an unlabelled sign is
\[
                   t=\{u_0+(1-b^2)(u_{-1}+u_1)\}/3 .
\]
With $u_0=0$ and $u_{-1}=u_1=\pm.2$ the middle file has identical distributions under both signs, but opposite client types lose on any positive type-specific exposure. Conversely take $u_0=\pm.7$ and $u_{-1}=u_1=-u_0/[2(1-b^2)]$. Then $t=0$ under both laws, yet the wrong design in \eqref{eq:arm} has derivative $\gamma-b|u_0|/3<0$ at zero. All four laws satisfy the probability box. No decision using the wrong file can keep the worst failure probability below one half for a strictly positive target. Both files ultimately produce one recommendation. An unrestricted custodian with the raw data can compute either summary. The comparison is about which dates must be matched and which information can be discarded.

\subsection{What if skill has to be proved from the same history?}\label{sec:power}

The preceding comparison prices matching conditional on skill. Consider a separate experiment without a verified manager table. A buyer may decline to launch. It sees $N$ independent complete rows from any law with the fixed private margin. A procedure is safe at $(v,\alpha)$ if the probability that it launches a rule with population log gain below $v$ is at most $\alpha$ at every such law. This concerns the joint event of approval and a shortfall. Always declining passes this test. Statistical selection with the option to abstain also appears in the policy improvement literature (Thomas et al., 2015, Algorithm 4). What is the largest probability of \emph{approval} when the manager really has the skill in the example?

\begin{proposition}[An approval ceiling attained by two funds]\label{prop:power}
Let the benchmark be a manager independent of the client conditional on the state, with success probability $p_1=(1+\gamma)/2$ in every state. Let $0<v<d(\gamma)$, $d(\eta)=v$, $0<\eta<\gamma$, and $p_0=(1+\eta)/2$. Let $a(k)$ be the upper-tail test on $k$ successes with exact size $\alpha$ under $\operatorname{Bin}(N,p_0)$, randomizing at the boundary. The highest approval probability among all safe procedures, including full direct access, is
\[
                     \E_{K\sim\operatorname{Bin}(N,p_1)} a(K).
\]
Two unlevered funds and the total number of successful calls suffice. No matching is needed for this approval benchmark.
\end{proposition}
\begin{proof}
Take the same independent conditional experiment with success probability $1/2<p<p_0$ tending up to $p_0$. Even the complete-market optimum adds only $d(2p-1)<v$. Every approval is therefore an error. By continuity on the finite sample space, approval at $p_0$ has probability at most $\alpha$. The likelihood ratio against $p_1$ depends only on the number of correct calls. The Neyman--Pearson bound gives the stated ceiling.

When the test passes, offer the two portfolios $W_x^0(1+\eta YH)$, one for each private position. Under \emph{any} law their unconditional log gain is $L(\eta,\E[YH])$. It falls below $v$ exactly when the population hit rate is below $p_0$. The upper-tail test has size at most $\alpha$ throughout that region. This proves attainability without assuming independence for validity.
\end{proof}

At $p_1=.525$, $\alpha=.05$ and $N=1{,}191$, even direct purchase can be approved at most $29.84\%$ of the time for $1.5625$ log basis points and $15.61\%$ of the time for five. Reaching $80\%$ approval requires respectively 5,912 and 18,273 independent forecasts. Approval power is nondecreasing because additional observations can be ignored. The calculation uses the exact randomized test. These are bounds for new observations drawn under a stable law. They explain how a high conditional value of a match can coexist with low demand for a newly documented manager.

Appendix~\ref{sec:binarytest} gives a conservative test for a single portfolio. We next ask how the manager's willingness to sign changes the evidence needed for approval.

\section{When can performance pay replace due diligence?}\label{sec:launch}

A manager may lack skill, or a profitable trade may fit the client's portfolio poorly. We now allow any binary forecast law, including bias, systematic mistakes and dependence on the client's position. The risk-neutral firm knows its own performance and service cost. The client observes neither directly.

\subsection{A common approval standard}

Keep the six equally likely states and the two private books of Section~\ref{sec:six}. Market and spread trades are available. A sponsor decides whether to add the interaction $HR$. A mandate covers a fresh draw from the population that generated the $N$ independent historical observations. The forecast rule is registered in advance and its calls are recorded mechanically. The firm cannot rewrite its history, substitute a new rule or observe the client's order. Without linkage the buyer sees outcomes and calls, and knows the population frequencies of its own positions. It does not receive a second file tabulating those positions on the same sample. Linking adds the corresponding private messages. The archive is available before offers. The order on the new mandate remains private.

The buyer can randomize publicly, make no offer or present a menu. In this contracting problem, $k$ denotes cash pledged per client dollar. A firm that signs places $k\in[0,K]$ dollars in escrow and incurs a fixed service cost $c\in[c_L,c_H]$. The client receives the gross trading payoff less the charge $T_y(i)$. Net wealth must be positive. The charge is the same for both private positions and satisfies $T_y(i)\ge-k$ and $|T_+(i)-T_-(i)|\le2D$. The firm chooses the most profitable offer if its expected surplus is nonnegative. Entry ties favor signing. Other ties follow a fixed public rule. The firm can invest the pledged amount privately if it declines. Any capital outside the pledge earns the same return in either case. Appendix~\ref{sec:capital} derives the general financing constraint.

Write $S=YH$. A restricted firm can privately hold cash or a fully funded position
\[
                   1+\epsilon H(1+jR)/2,\qquad
                         \epsilon,j\in\{-1,1\},
\]
when the interaction is available. It can choose after seeing the call and mix positions. A broader license also allows $1\pm H$. Both licenses govern the firm's opportunities after it declines the mandate.

Apply the $(v,\alpha)$ standard of Section~\ref{sec:power} to the net population log gain. For every law and cost the probability of hiring for less than $v$ must be at most $\alpha$. By default a public draw selects an offer before signing. The event is measured over the archive and that draw. A public draw that leads to hiring below the hurdle counts as an error, even if a different draw would more than compensate the client. The buyer maximizes the minimum hiring probability over all matches for a target firm with cost $c_H$ and $\E[S\mid H,R]=G$.

We also allow the sponsor to approve an entire program. The firm chooses a binding contract and posts one reserve before an independent internal draw $j$ with probabilities $p_j$. The trading rule and the payment in every branch are specified at signing. Only one fund operates in each branch. Let $L_j(P)$ be its population mean log gain net of the promised payment at law $P$. The two tests use the same error budget. Under program approval the event is
\[
 \left\{\text{hire and }\sum_j p_j L_j(P)<v\right\}.
\]
One law governs all branches. The client averages log gains before applying the hurdle. The firm cannot exit after the internal draw. Public randomization over which program to offer remains subject to the error test.

\subsection{Which investment decisions require a match?}

Take $b=.25$, $G=.05$, $v=3$ log basis points, $\alpha=.05$ and $N=1{,}191$. The cost and payment parameters in basis points of account wealth are $c_L=.42$, $c_H=.50$, $K=17$ and $D=33$. We convert these amounts to fractions of a dollar in wealth formulas.

\begin{theorem}[What signing and matching can replace]\label{th:launch}
Panel A of Table~\ref{tab:launch} gives the best guaranteed hiring probabilities, with bounds in row two. The first two ceilings hold for any archive length. In row three the sign of the historical sum of $XS$ at $R=0$, with a fair coin breaking ties, suffices.

Panel B revisits row two of Panel A. Approving the program leaves the optimum unchanged if subscriptions are fixed before the draw. Orders contingent on the draw permit certain approval without history using the fee schedule of Panel A, row three.
\end{theorem}

\begin{table}[!htbp]\centering
\renewcommand{\baselinestretch}{1.15}\selectfont
\caption{Approval at a hurdle of three log basis points. Panel B uses the market, records and outside options in the second row of Panel A. Ranges give lower and upper bounds on the optimum.}\label{tab:launch}
\small
\begin{tabular}{llllr}
\toprule
\multicolumn{5}{l}{\emph{A. Review of the selected mandate}}\\
Client & $HR$ & File & Firm's alternative & Approval\\
\midrule
Direct access & No & Full & Cash only & $5\%$\\
One fund & Yes & Unlinked & Restricted & $10$--$15\%$\\
One fund & Yes & One answer & Restricted & $100\%$\\
Two funds & Yes & Unlinked & Restricted & $100\%$\\
Direct access & Yes & Full & Broader & $20.36\%$\\
\midrule
\multicolumn{5}{l}{\emph{B. Review of the entire program, one fund active, no links}}\\
\multicolumn{4}{l}{Relative orders fixed before the internal draw} & $10$--$15\%$\\
\multicolumn{4}{l}{Orders may depend on the internal draw} & $100\%$\\
\bottomrule
\end{tabular}
\end{table}

The first row exhausts the five percent error allowance by making an offer at random. In row two an offer that names each side five percent of the time and otherwise declines attains ten percent. At most one side can cause a shortfall under any given law. Three matches with identical unlinked files put a fifteen percent ceiling on arbitrary offers. With the interaction trade, either a matched answer or a second active fund suffices for certainty. Broader private investment rights for the seller undo much of that advantage.

How much ignorance about dependence does the comparison require? Center a total variation ball at conditional independence for each candidate pair of signal margins. At radius $.10$ the second row of Panel A is bounded by $10$--$20\%$ and the other rows are unchanged. At radius $.014$ either of the two funds in the following construction can operate alone with no archive. These are sufficient radii, leaving an intermediate region open. Appendix~\ref{app:paidtv} proves both claims.

\subsection{What the manager actually offers}

At $R=0$ the custodian counts the positive and negative values of $XS$. It recommends the majority sign $j\in\{-1,1\}$, flipping a fair coin if the counts are equal. Before private news arrives the sponsor launches
\[
                  F_y=1+.05(1+jR)yH .
\]
The fund can gain or lose at most ten percent. A base subscription of $.33$ is committed, and the investor can add units of the same return after forming its own view. The manager rebates $16.41$ basis points of the account and receives twenty percent of positive profits on the base subscription. It receives no additional charge for extra units. With $B=16.5$ basis points, $k=16.41$ basis points and $A=B-k$, this is
\begin{equation}\label{eq:base}
    T=-k+.20(.33)(F_y-1)_+=-k+B(1+jR)(1+S).
\end{equation}
The largest payment is $49.59$ basis points. The rebate is due in every state. The firm receives an expected $.915$ basis point at the target. Its best private investment on the reserve earns $.41025$ basis point above cash. The target therefore enters strictly after paying its $.50$ basis point cost.

What does that signature tell the buyer? Let $m_j=\E[(1+jR)S]$. A firm can hold $1+(1+jR)S/2$ privately. Any signer must therefore satisfy
\begin{equation}\label{eq:launchfloor}
           A+(B-k/2)m_j\ge c_L,\qquad
              m_j\ge\frac{.42-.09}{16.5-16.41/2}=.039783\ldots .
\end{equation}
Signing therefore puts a lower bound on the score of the chosen fund. That score weights correct calls by the fund's exposure, $1+jR$.

For $s=.02$ let the investor buy
\[
 n_x=\{(1-A)s(1+jbx)+B\}/.05
\]
dollars of the fund and hold $1+(1-A)xbR+BjR-n_x$ separately. Subscriptions range from $.333$ to $.533$ up to rounding, and the residual book is positive. Subtracting \eqref{eq:base}, net wealth is exactly
\begin{equation}\label{eq:paidsame}
      (1-A)\{1+xbR+s(1+jbx)(1+jR)S\}.
\end{equation}
Thus the performance award can be financed with more units of the same fund and a spread trade. The award screens the seller while leaving the earlier matching problem intact. A charge on \emph{all} units would depend on the private order and need not screen in this way.

The client earns $6.537$ log basis points at the conditionally independent target, with the actual charge included. To get a guarantee the sponsor needs a bound at every law at which the firm signs. At the two nonzero spreads \eqref{eq:paidsame} changes each client's wealth by the same percentage or leaves it at the common scale $1-A$. Only the middle spread still requires a comparison with the private book. For every admissible law, the probability that the firm signs and the chosen mandate's population gain falls below $3.086$ log basis points is less than $.05$. Appendix~\ref{app:joint} proves the bounds.

\subsection{Can the sponsor approve a program instead?}\label{sec:program}

The relevant deadline is the last opportunity to revise the order. To see why, fix the subscription at $n_x$ units and allow the private book $B_{xj}$ to adjust after the draw. In the notation of \eqref{eq:pooled}, average net wealth across branches is
\[
 \sum_j p_j\{B_{xj}+n_x(F_{jy}-1)-T_j\}
     =\bar B_x+n_x(\bar F_y-1)-\bar T .
\]
This is a single feasible mandate. Averaging preserves prices, nonnegativity of the fund and the bounds on public charges at the same reserve. This step uses the full class of public charges, since the average of two performance fees may have a different shape. Replacing every program in a menu this way leaves the risk-neutral seller's payoffs and choices unchanged, including ties. By concavity the fixed mandate gives at least the program's mean log gain under every law. A degenerate program gives the reverse inclusion. The same argument covers a common rescaling of both orders. For $n_{xj}=\lambda_j n_x$ with $\lambda_j\ge0$, use $\bar\lambda n_x$ units of the fund weighted by $p_j\lambda_j/\bar\lambda$ if $\bar\lambda>0$, and zero units otherwise.

Now draw the side $j$ fairly after signing and announce it before orders close. Use exactly \eqref{eq:base} and \eqref{eq:paidsame} in each branch. The desk investing about $.533$ on one side invests $.333$ on the other. The manager commits before learning $j$ and receives the same expected fee at the target. If it can wait and select a side, it may accept only when the client loses. In any signing population the average of the two fund scores must exceed or equal the floor in \eqref{eq:launchfloor}. The exposure to the unknown middle-spread match changes sign across branches and cancels. The worst mean gain is $4.4685$ log basis points, rounded. The gain stays above three log basis points when the probability of the positive side ranges from $.46$ to $.54$ (Appendix~\ref{app:sharp}).

The ability to change orders must be substantial for this particular offer. Keep the fair draw and the average subscription fixed. Reduce the difference in orders between branches for the same desk, leaving the fee and the spread hedge unchanged. The three-point cutoff occurs at about $19.10\%$ of account wealth, close to the proposed $20\%$ difference. A narrow rebalancing band can defeat this implementation. Appendix~\ref{app:sharp} gives the calculation.

\paragraph{Who can exercise this option?}
Consider a retirement plan. A committee selecting funds for a participant menu has a reason to evaluate each proposed investment. In \href{https://www.supremecourt.gov/opinions/21pdf/595us1r10_4hdj.pdf}{\emph{Hughes v.\ Northwestern University}, 595 U.S.\ 170, 176--177 (2022)}, the availability of other sound choices did not discharge the duty to evaluate the investments included. A subscriber buying a unit of a managed portfolio may evaluate the portfolio as a whole.\footnote{For disclosure purposes the US Department of Labor distinguishes an allocation model over designated alternatives from ownership of a unit in a vehicle holding them (\href{https://www.dol.gov/agencies/ebsa/employers-and-advisers/guidance/field-assistance-bulletins/2012-02r}{Field Assistance Bulletin 2012-02R, Q28}). Prudence depends on the investment's role in the portfolio or menu (\href{https://www.law.cornell.edu/cfr/text/29/2550.404a-1}{29 CFR 2550.404a-1(b)}). The numerical hurdle and probability limit are sponsor choices.}

A fund of funds offers a second distinction. Under \href{https://www.sec.gov/files/rules/final/2020/33-10871.pdf}{SEC Rule 12d1-4(b)(2)(i)}, a management company relying on the rule to cross the statutory three percent ownership limit must have its adviser assess complexity and fees and find no duplication of fees and expenses before crossing it for that acquired fund. The adviser reports the basis to the board. The finding attaches to the purchased fund. It does not prescribe a return test for every internal trade.

Even within a single vehicle, the investor may learn about a trade too late to revise the order. Fidelity Series Opportunistic Insights Fund (2026) sells to specified affiliated vehicles at the next net asset value after a proper order. Its ordinary public holdings schedule has a thirty-day lag from month end, longer for some securities. An affiliated buyer may have earlier access. For an allocator with a standing instruction, the relevant question is whether that instruction directs the intermediary to change the order with the strategy. A subscriber need never see the draw personally.

\subsection{The cost of matching and the limits of the offer}

At the five percent error limit, the highest safe hurdle for the vote with the posted contract is $3.095393$ log basis points. Against a three-point hurdle, the remaining proportional budget is $10^8(1-\exp(-.095393/10^4))$, about \$954 per \$100 million. Acquisition pays for permission, validation and pairing. Disclosure pays for releasing the final bit. If the fixed cost of securing permission and validating the file is $F$, screening a date costs $a$, joining a selected date costs $m$, and releasing the decision costs $d_0$, the expected resource bill is
\[
                      F+1{,}191a+397m+d_0.
\]
At zero other costs the budget allows \$2.40 per expected join. A buyer who must cover every realization of the count with no pooling across mandates can reserve only \$0.80 per possible join. The first calculation supposes a fixed quote with the provider bearing the volume risk. The second covers all 1,191 joins. Both leave less room if the hedge costs anything.

The archive can also be too short. With 400 independent observations the same calculation gives only $2.103$ log basis points. With 2,400 it gives $3.501$. The first sufficient sample size for this rule is 1,042. Persistence or instability of the trading rule matters. The sponsor cannot infer the required number of independent draws by counting dates.

The two-fund construction in Appendix~\ref{app:joint} can support $7.826$ log basis points up to rounding. Its budget beyond the approval threshold is about \$48,244 per \$100 million. These budgets cover costs deducted proportionately before investment for the specified designs. The extra portfolio uses a common award for a correct call and avoids the cost of linking records. If the second portfolio and its settlement system can be run cheaply, the comparison favors operating both.

On the seller's side the specific offer in \eqref{eq:base} leaves only $.00475$ basis point, or \$47.50 per \$100 million, above the alternative at the target. A private gross return above $1+(.915-.50)/16.41$ on the reserve would defeat entry at this quote. On the buyer's side, reducing the cost floor from $.42$ to below $.41605$ basis point exhausts the stated log bound at 1,191 observations. Lower service costs can make signing less informative. Section~\ref{sec:shorter} allows the buyer to redesign the offer.

The source of refunds is also decisive. If the firm's capital cannot be pledged and a first-time client cannot receive more than it previously paid, then $K=0$. Even with direct access and all the data, approval in the restricted market falls to at most $20.36\%$. A dollar of earlier client fees available for refund is not automatically a dollar of fresh capital. When all payments to date are nonnegative in cumulative discounted dollars on every path, a client holding those same payments in cash could finance the entire refund history against the same gross trading instructions. A calculation starting at renewal can assign value to a right financed earlier.

An actual adviser illustrates the distinction. Orbis Investment Management (U.S.) reports managing a private US equity fund and providing written recommendations to an affiliate, with monthly compensation for both. Its 2024 brochure describes a refund of a portion of previously paid performance fees after subsequent underperformance. It also describes trading priority for clients over group companies. To apply Table~\ref{tab:launch}, a buyer would also need the fee rates, the initial pledge, the firm's outside trading rights and confirmation that both services use the same forecasts.

\subsection{Can the manager supply the missing comparison?}\label{sec:incidence}

A firm that knows how its calls interact with the client's book can supply the missing comparison. The contract changes two payments and keeps the live order private until settlement.

\Needspace{4\baselineskip}
\begin{proposition}[Who knows the overlap?]\label{prop:order}
Keep the restricted alternative, the interaction trade and the terms of Table~\ref{tab:launch}. Permit the custodian to use the number of units held to settle the payment after trading.
\begin{enumerate}[leftmargin=1.6em,itemsep=1pt]
\item If the firm knows the joint law, one fund can guarantee approval of the target without any historical observations. Every signer delivers at least $4.41$ log basis points.
\item If the firm also lacks a match and requires participation under every compatible match, the $15\%$ ceiling survives even for arbitrary payments depending on the private position. With the original common charges the ceiling holds even if the firm knows the match, under the fixed rule for resolving ties.
\end{enumerate}
\end{proposition}

Use the same two possible funds as before. The firm picks which to run when it signs. Keep the same subscriptions, rebate and gross trades. Under \eqref{eq:base}, a ten percent fund gain pays the firm 66 basis points before the rebate, a five percent gain pays 33, and other returns pay zero. At a five percent gain, pay 37 basis points when the investor holds the larger order and 29 when it holds the smaller one. The maximum payment and the required reserve do not change.

The new payment rewards the firm if more of the client's capital is exposed when the forecast is right. At the target the better of the two sides always pays enough. At any other law, agreeing to operate a side now certifies a combination of performance and overlap. The weights in this combination are close to those in the client's log gain. Appendix~\ref{app:incidence} proves the bound. The investor need not learn either input separately.

This alternative requires information on the seller's side. A seller extrapolating from an incorrect independence assumption might expect to make money on either side and take the wrong one. For example, with $u=\E[XS\mid R=0]=-.7$ and target accuracy, choosing the positive side leaves the firm $.462$ basis point below its reservation payoff and the client loses $4.674$ log basis points.

\paragraph{Paying solely on realized dollar profit.}
The same allocation can be purchased even if the settlement system quotes only a declining marginal performance fee with a dollar cap. The investor moves $.09jR$ per subscribed dollar from its own spread trade into the fund. The dollar exposure of the combined book is unchanged. The firm keeps twenty percent of the first $1.307\%$ of account value earned as fund profits, about eight percent of the rest and at most 66 basis points in total, before the same rebate. The exact schedule in Appendix~\ref{app:incidence} uses no client identifier, forecast, benchmark return or subscription category. A broker must still enforce the permitted positions. The shift increases the largest fund gain to nineteen percent and leaves the residual book positive.

A flat twenty percent of all positive profits up to the same cap can fail. On the original gross trades an unskilled manager with independent fair calls receives $1.807$ basis points on average after the rebate and signs. The investor loses $5.144$ log basis points. Paying on all units matters through the shape of the schedule.

\paragraph{Which forecast has to be verified?}
The profit schedule can dispense with registering the prediction rule. A seller may pick any method of choosing the sign of the permitted trade, including after seeing its information. The private alternative must still allow the firm to use that same method on its own capital. Participation then implies the same inequality for the law of the \emph{actual} trade. Target entry requires the original opportunity to remain profitable relative to the firm's best alternative. Giving the firm better information might increase that alternative too.

The contract using the archive is different. Suppose the firm can operate one of two desks, with $(\E[S\mid i],u)$ equal to $(.05,.7)$ or $(.051,-.7)$. A history from the first desk recommends the positive side with probability above $.999$. The second desk pays the firm more on that side, but switching to it leaves the client with a loss of $4.935$ log basis points. The expense of tying a mandate to the tested method belongs in the price of a historical comparison.

\subsection{The price of a shorter history}\label{sec:shorter}

The difference between the last two rows of Panel A in Table~\ref{tab:launch} can be priced exactly. Suppose a firm that turns down the mandate can earn at least $1+\rho\E S$ privately, with equality whenever $\E[S\mid i]=g\in[0,G]$. The two opportunities in the example have $\rho=1/2$ and $\rho=1$. For an intermediate case the firm could have additional permission to trade $1\pm\rho H$. All of the buyer's securities stay fixed.

Write any public charge as $T=t_i+\beta_i S$. Under a uniform score $g$ the firm earns $A+g l$ above its private alternative before service costs, where $A=\E_q t$ is the expected charge under fair calls and $l=\E_q\beta-\rho k$. A dollar of promised sensitivity may require a dollar to be tied up. The most sensitivity the buyer can obtain at a given price is
\[
                  s(A)=\max_{0\le k\le K}\{\min(D,A+k)-\rho k\}.
\]
The lowest price consistent with target entry solves $a+G s(a)=c_H$. Equivalently,
\[
 s(a)=\min\left\{D,\frac{\rho c_H+(1-\rho)D}{1+\rho G},
                      \frac{c_H+(1-\rho)K}{1+G}\right\}.
\]
The first limit applies if no capital need be posted. The second allows a reserve large enough to reach the cap. The third is the limit imposed by available capital even if charges can vary freely. For $\log(1-a)<v<d(G)+\log(1-a)$, define $\eta\in(0,G)$ by $d(\eta)+\log(1-a)=v$. Appendix~\ref{app:ceil} states the remaining parameter restrictions and proves the result. When $s(a)>0$, the buyer can approve every target without a record exactly when
\begin{equation}\label{eq:launchdisp}
                  c_H-c_L\le (G-\eta)s(a).
\end{equation}
Above this limit the best approval probability is the power of the size-$\alpha$ test of a hit rate $(1+\eta)/2$ against $(1+G)/2$. Two funds suffice in either case, and direct purchase with complete linkage cannot improve on them.

To see why a menu cannot do better, take any offer the target accepts. Its price is at least $a$. At $g$ just below $\eta$ a cheaper firm can earn at least $a+g s(a)$ before costs by taking that offer, since $A+g l$ interpolates between $A\ge a$ and $A+G l\ge c_H$. Above the dispersion limit it will enter. It cannot switch to an item with $A\!<\!a$. Such an item pays at most $A+g s(A)<a+g s(a)$ since $s$ is nondecreasing. Under one common match even the most favorable trade at that price falls short. The buyer has to distinguish the two skills using the archive.

The resulting discontinuity can be large. Under the restricted license, holding one term at its original value, the minimum pledge limit sufficient for approval without evidence is $5.95$ basis points, and the minimum half difference of the charge is $6.28$ basis points, to two decimals. With the full $17$ and $33$ basis points, increasing $\rho$ just beyond $.825035$ cuts approval from one to about $20.9\%$. The fair-call price $a$ changes continuously through $.335$ basis point. What changes abruptly is whether an inferior firm would sign. This is a consequence of requiring safety at each type.

A smaller permissible adjustment can therefore matter even on an account that expects to pay little. With $D=20/12$ basis points, the size of a single monthly adjustment examined below, even two funds with restricted private trading achieve only $20.47\%$ approval. That number grants the buyer freedom to place the payment on whichever outcomes it prefers. Applying an actual return formula could reduce the attainable probability.

\subsection{How much room does the buyer have to negotiate?}\label{sec:region}

A higher rebate discourages a less able firm from signing. It can drive the target away too. With the same base subscription, $B=16.5$ basis points and $s=.02$, the rebates satisfying both the five percent test and target participation have endpoints
\[
             k_{\min}=16.40627344,\qquad k_{\max}=16.41463415
                     \qquad\text{(basis points).}
\]
That leaves $.00836$ basis point, about \$84 per \$100 million. Below the minimum a cheaper firm signs on either side and leaves the client short too often. Above the upper endpoint the target declines. Appendix~\ref{app:sharp} constructs the adverse firm. This is the exact range for the specified contract and vote.

Negotiating the paid subscription changes what this narrow range means. Hold the rate at twenty percent. The least expensive award that keeps the target in the market rises with the rebate. Along that schedule the expected fee on a uniformly fair call falls and the ability revealed by signing increases. Varying the base from $30.12\%$ to $33\%$ of the account, up to rounding, supports rebates from $14.93759$ to $16.41463$ basis points. A buyer can move along this schedule but has little room to misprice a given order.

Within this family, a buyer that can inspect the full archive, vary exposure and offer competing terms still needs at least $14.76142$ basis points of collateral for certain approval. The simple vote requires at most $.177$ basis point more than the optimum. A cheaper firm's participation limits the rebate it can offer even if it chooses a different contract. Two possible matches then make the better side too hard to identify reliably from the archive. Appendix~\ref{app:region} proves the bound.

\begin{figure}[p]
\centering
\includegraphics[width=.97\linewidth]{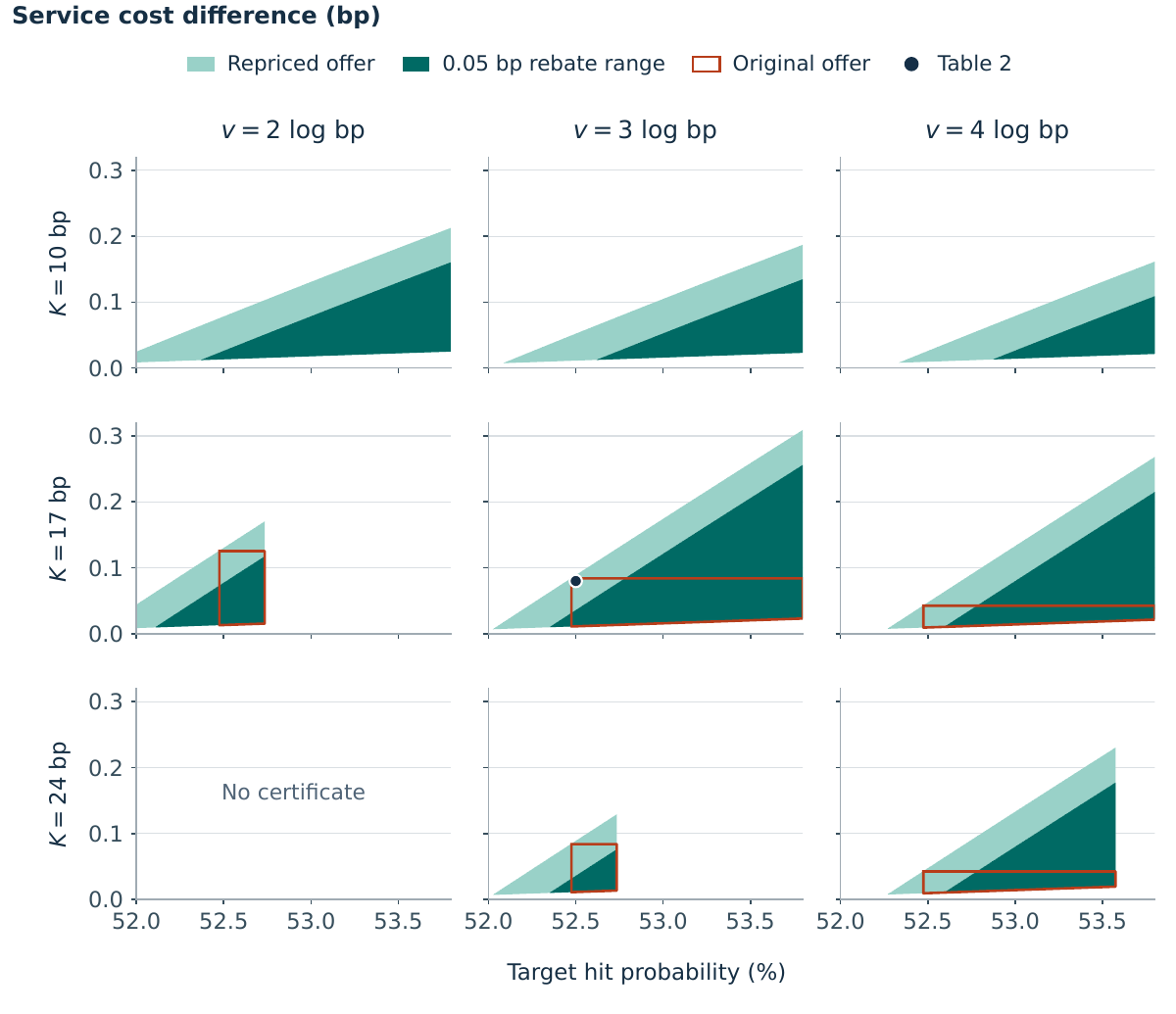}
\caption{Approval under alternative contract terms. The vertical axis is $c_H-c_L$ in basis points of account value. Rows vary the pledge limit and columns vary the net hurdle. Both colors allow repricing. The darker region requires an additional rebate range at the same base subscription. The outline uses the posted offer in Table~\ref{tab:launch}. Unshaded areas can reflect failure of a sufficient bound. With a high pledge limit the upper bound on what an unlinked offer can deliver becomes less restrictive. Appendix~\ref{app:region} gives the inequalities. The figure was plotted from the calculated grid using Python code developed with assistance from OpenAI Codex (GPT-6).}\label{fig:region}
\end{figure}

Figure~\ref{fig:region} separates the terms of the offer from the market in which it is made. Under review of the selected mandate, each shaded point gives the general $5\%$ and $20\%$ ceilings from Appendix~\ref{app:joint}, certain approval with a match or two funds, and a strict loss of approval under broader private trading. A smaller base can compensate for scarce collateral. The dark area allows every rebate in a range of $.05$ basis point at a single base. The outline holds the original contract fixed.

At the original accuracy and hurdle, with $K=17$, the largest cost difference our recalculated offer covers is $.08887$ basis point. Requiring the wider rebate range reduces it to $.03581$. Cutting the pledge limit to ten reduces the first figure to $.05214$. Conversely, too \emph{little} cost dispersion eliminates the need for evidence about ability even under the broader license. At the original accuracy and hurdle this happens below $.01125$ basis point. Only the broader license requires a skill test between these limits with two funds.

The comparison also holds without tailoring an offer to the buyer's precise inputs. Take any hit probability from $53$ to $53.25\%$, cost difference from $.045$ to $.09$ basis point, pledge limit from $16.5$ to $18$ basis points and hurdle from $2.8$ to $3.2$ log basis points. Every combination of $B$ from $16.48$ to $16.50$ and $k$ from $16.43$ to $16.47$ works throughout. The one-fund guarantee exceeds $3.36$ log basis points. Under broad private trading even the best direct purchase has approval between $30.5\%$ and $38.9\%$. This calculation allows all matches. The smaller uncertainty sets examined after Table~\ref{tab:launch} apply to the original parameters.

On the shaded grid, the best approval probability under the broader license ranges from $12.35\%$ to $58.45\%$. It crosses the general unlinked ceiling of $20\%$ as accuracy rises and stays below certain approval throughout.

\section{What else could a signature buy?}\label{sec:rivals}

A sponsor observing a rebate faces two competing explanations. The manager might be selling useful calls. It might also be paying for access to the client's capital. To distinguish the two, give the manager a dollar to trade on its own information, first starting from cash, then allowing a single exchange of cash for any equally priced opening asset before the call. Let the best expected proceeds be $m_0$ and $m_1$.

Under the common marginal pricing condition in Appendix~\ref{sec:capital}, a contract can protect the client against \emph{every} report, even a deliberately misleading one, exactly when the service cost per pledged dollar is below $m_1-m_0$. In that case the buyer can finance the opening position and keep no exposure to the call. Under the restricted license with $HR$ in Table~\ref{tab:launch}, the manager can earn at most $1+G$ starting from any opening asset, since the conditional likelihood of either report relative to a fair call never exceeds $1+G$. Its private return is $1+G/2$. The difference on the entire pledge limit is $.425$ basis point. The target costs $.50$. Financing alone cannot account for the purchase.

A second possibility is that the fee itself supplies the missing asset. Even with identical incentives for the seller, moving a reward for a correct call across spread outcomes can change the client's attainable portfolios. Appendix~\ref{sec:screen} prices that substitution. Appendix~\ref{sec:limits} bounds its value when the payment change is capped. In Section~\ref{sec:application} the buyer can choose the outcomes on which to pay an award.

Finally, a first-time manager with no pledge might put future fees at risk. A longer term helps if it exposes the firm to new calls. With nonnegative cumulative payments and independent calls, the least attractive award to a cheaper rival pays first on paths with the most successes. If even this award covers the rival's cost, a test of past calls is still necessary. Appendix~\ref{sec:horizon} gives the bound used below. Repeated assessments of the same return do not create new forecasts.

\section{How much can an investor pay for a match?}\label{sec:application}

How much can a buyer spend to link records? We compare a change in the fee contract with the purchase of a hedge and a matched recommendation. We price both choices using US equity returns, first taking the manager's conditional accuracy as given. We then ask how much evidence a public forecasting rule provides for that assumption.

\subsection{How much could the payment itself deliver?}

Use the 1,204 months from July 1926 to October 2026 in Kenneth French's (2026) US factors and ten industry portfolios. Discount by the gross bill return and center the series. Let $H$ be the market innovation and $R$ the difference between any two industry innovations after removing its linear projection on $H$. Keep the actual sizes of these moves. Set $b=.5$ and give the investor $W_x^0=1+xbR$ with conditional probability $W_x^0/2$. For technology against utilities the resulting private tilt has monthly standard deviation $2.63\%$. Benchmark prices equal empirical probabilities. Section~\ref{sec:repricing} changes the prices of options and reoptimizes the private books. The 45 industry pairs share dates.

Impose $\E[Y\mid i]=g\,\operatorname{sign}H_i$ with $g=.0005/\E|H|=.01341$ up to rounding. This gives an expected signed market return of five basis points per month. An accuracy of $52.5\%$, as in Section~\ref{sec:launch}, would imply $18.65$ basis points here and a positive gross guarantee from a common market sleeve for each pair. At the lower skill, 42 of the 45 pairs have zero guaranteed gross gain under direct execution in both linear markets, one with the market and spread and the other with the market and all ten industries. We report the 42 cases where a change in the payment could determine whether a purchase is worthwhile.

The fee schedules for Fidelity Contrafund and Fidelity Magellan provide a scale for a change in compensation. They specify an annual adjustment of two basis points per percentage point of relative performance, up to twenty basis points in either direction, divided by twelve for the monthly payment. Actual annual adjustments reported for December 2025 and March 2026, respectively, were $+15$ and $+4$ basis points. In the previous year a reduction of \$15.8 million at Magellan came off a \$213.3 million basic fee. We apply the fee terms to common market and industry exposures.

Allow a cash refund and the full monthly adjustment range, $D=20/12$ basis points, on constant assets. Within this range the buyer can set payments freely, including higher pay on errors. Before service costs the largest upper bound from Theorem~\ref{th:budget} in the two markets is $.01281$ log basis point, about \$128 per \$100 million. At a service cost of $.10$ basis point the payment cannot make the product worth purchasing. The cost here and below is an imposed price of providing a decision.

\paragraph{Whose trading rights change?}
For a payment increasing on a hit, expand trading from two risky assets to eleven for the client alone. The marginal value of fee flexibility rises for all 42 pairs, with median increase $3.89\%$. Give the seller the same expansion and it falls below the original level for all 42, with median decline $9.28\%$. These are changes in an attainable leading term. At the full monthly range, all 42 original markets support a positive gain with service cost $.005$ basis point. Add the industries and a market straddle on both sides and 38 can no longer cover even that amount, allowing either sign for the payment change. The other four lose the neutral law used for the upper bound. Appendix~\ref{sec:feevidence} gives the account arithmetic.

\Needspace{5\baselineskip}
\subsection{The hedge after execution costs}

At the same service cost, allow the custodian to compare calls with the desk's positions. The buyer still operates only one fund. Approximate the missing product $HR$ with a trade $C$ in two baskets. A difference of squares gives $4HR=(H+R)^2-(H-R)^2$. We approximate each square with a straddle and out-of-the-money calls and puts at seven strike distances from five to 35 percentage points. We charge separately for buying and selling each option. The spread on a leg is proportional to its model premium. The exercise assumes these contracts can be purchased.

One candidate fund trades $Y(H-bC)$ for both clients. The other trades $YC$ for the positive position alone. A comparison of the historical contribution of the second trade, weighted by the client book, suffices to choose between them. A weighted sum of their exposures approximates $(1+xbR)YH$. Appendix~\ref{sec:book} derives the score needed to create value. Appendix~\ref{app:execution} gives the exact first-dollar test including the spread and calculates a funded lower bound with the costs of both alternatives built into the custodian's question.

\begin{table}[htbp]\centering
\caption{Paying for options and a manager. The first two count columns use only a five-basis-point floor on the signed market return. They count positive gross guarantees after option trading costs with one comparison, out of 42. The median is a feasible grid guarantee in monthly log basis points. The last three columns count strict net wins over no purchase and the best upper bound for both linear markets with a public charge. For this comparison both sides receive the same detailed performance table.}\label{tab:execution}
\small
\begin{tabular}{rrrrrrr}
\toprule
Half & Single-asset & Basket & Median & \multicolumn{3}{c}{Net wins at $.10$ bp service cost}\\
\cmidrule(lr){5-7}
spread & straddles & grid & floor & Fixed & Hit reserve & Fixed vs.\ 36\\
\midrule
0     &20&42&.352&42&42&37\\
$3.1\%$&15&42&.242&42&37&0\\
$5.9\%$&7 &42&.158&40&1 &0\\
$10\%$ &4 &42&.068&3 &0 &0\\
$20\%$ &0 &42&.000&0 &0 &0\\
$30\%$ &0 &39&.000&0 &0 &0\\
\bottomrule
\end{tabular}
\end{table}

Two rows of Table~\ref{tab:execution} use the $3.1\%$ and $5.9\%$ effective half-spreads in Muravyev and Pearson (2020, October 2019 version, Table 10, Panel A, first portfolio), under their execution timing and conventional estimates. Their securities are straddles on US stocks. We use the percentages as scenarios for all legs. Midpoint premia, the existence of the baskets and the wedges on each strike are assumptions. The first count column instead allows a straddle on each of the eleven original assets. In the second, all strikes on the two baskets can be traded individually alongside the linear assets. A positive entry can represent very little surplus.

With verified skill the matched provider can be paid the fixed service cost. If it must instead be paid on a hit, reserve $2c/(1+g)$ before investing and pay this amount when correct. Unused cash benefits the investor, so deducting the full reserve gives a lower bound. At the $5.9\%$ spread, this financing choice reduces 40 certified wins to one. For technology against utilities at $3.1\%$ the funded gain before service is $.2300$ log basis point. After the fixed fee, at least \$1,300 per \$100 million remains to pay for matching and implementation. After the full reserve about \$327 remains.

\paragraph{What if one call affects years of payments?}
A single return enters up to 36 monthly comparisons. Let the linear-market seller collect the entire allowable swing on each of those dates, with the same payment technology and one service cost. At zero trading cost the fixed-fee design still beats this upper bound in 37 cases. At a $3.1\%$ spread the number falls to zero. The bound then leaves the ranking open.

The agreements give a second, narrower test. Propagate a single change in monthly portfolio return through the stated rolling performance formula, including rounding, with other months tracking the discounted market gross return. Hold benchmark paths and asset dollars fixed. For a common investment in the market and spread, even at a service cost of \$10 per \$100 million the resulting sensitivity cannot support a purchase in 40 of 42 cases. The same test excludes 39 with all eleven risky assets. This calculation allows free choice of levels and any smaller sensitivity. It excludes payments on a separate reference portfolio. Appendix~\ref{app:roll} gives the assumptions on compounding and missing assessments.

\subsection{A published choice between a license and execution}\label{sec:provider}

Strategas Asset Management's March 2024 brochure describes two ways of buying a selected model portfolio. A platform can license the updates and take responsibility for execution. Alternatively, the firm manages an account with discretion consistent with the selected model. The same distribution policy covers model updates for both sets of clients, delivered between the close and the next open. The firm reports about \$153 million in nondiscretionary assets under advisement as of December 2023.

Typical negotiable annual charges for model delivery on equity and balanced portfolios are 10 to 35 basis points. The brochure describes quarterly billing on assets invested in the selected model, including accounts held in cash. Typical discretionary management costs 50 basis points annually, also negotiable. The firm discloses no performance fee of the kind considered in Section~\ref{sec:launch}. We use these prices for a hypothetical forecast, hedge and matching service, varying the share of the account on which the fee is charged.

Consider a stand-alone mandate on the original 45 positions. Use the same public sign record in every comparison. Charge a quarter of the annual rate in arrears on a constant fraction of the account, with three independent monthly opportunities per quarter. First suppose the entire account must be entrusted to the provider. Even with direct access, every basket option, all single-asset straddles, the exact interaction, zero execution cost and knowledge of the match, no portfolio can guarantee enough to pay ten basis points annually. The largest upper bound across the 45 is below eight annual basis points. Appendix~\ref{app:license} prices all direct policies at a common adverse match for each position.

Next suppose the investor can restrict the mandate to five percent of capital and keep its spread outside. Bill the entire sleeve, including any unused cash. The fund now has to cover every loss and transaction charge within that allocation. We keep the eleven linear assets and the grid on the two baskets. For 41 of the 45 positions a single fund with the same standing subscription rule each month and no matched evidence cannot deliver even a positive gross guarantee. The bound covers every nonnegative subscription pair by checking whole intervals of subscription ratios at the given state-specific accuracy. All 41 also fail the direct gross test before adding the basket options.

\begin{table}[htbp]\centering
\caption{A comparison on a five percent sleeve. Entries count positions with a positive funded guarantee after the indicated annual rate and option costs, among the 41 with the fixed-fund obstruction. Charges occur quarterly. The rates are applied to the same service for comparison. The last row allows direct action on both inputs, with market exposure equal to 1.5 times sleeve capital.}\label{tab:license}
\small
\begin{tabular}{lrrr}
\toprule
& Annual & \multicolumn{2}{c}{Option half-spread}\\
\cmidrule(lr){3-4}
Delivery & rate (bp) & $3.1\%$ & $5.9\%$\\
\midrule
Fixed fund without linkage & 0 & 0 & 0\\
Fund with a matched recommendation & 10 & 41 & 41\\
Fund with a matched recommendation & 35 & 41 & 25\\
Fund with a matched recommendation & 50 & 28 & 0\\
Direct execution & 50 & 41 & 26\\
\bottomrule
\end{tabular}
\end{table}

Holding the hedge, the price and the performance table fixed, a single population comparison now makes all 41 purchases possible at ten basis points. At the lower spread the median net lower bound is $.1845$ log basis point per month, about \$1,845 per \$100 million of total assets to cover the remaining costs of using and verifying the match. At the higher spread the corresponding amount is \$1,119. A buyer needing discretionary execution at the fifty-point rate can still justify the service on a small sleeve in some cases where our matched prescription falls short. The counts for the purchases are constructive. A zero in the last four rows leaves room for a better design. Direct execution could also copy either matched mandate if given the comparison.

The amount that has to be billed can matter more than the rate. Direct execution here takes $.075$ units of the market per dollar of the entire book plus the interaction hedge. Reducing the market exposure to $.05$ with the same relative hedge leaves no positive certificate at the fifty-point rate at either spread. Dealers' margin requirements, additional platform fees and the ability to apply a model to existing holdings belong in the quote. Some providers earn revenue elsewhere. Newfound Research's March 2024 filing reports no management fee for its allocation models and indirect revenue when those models use proprietary products. A buyer already paying for these products may face a much lower incremental charge.

\subsection{What if options carry a variance premium?}\label{sec:repricing}

The client can trade the options without hiring the manager. A change in their prices therefore affects both the hedge and the alternative to buying it. To see the size of this second effect, hold the return observations, the performance table and the distribution of private news fixed. Find positive state prices as close to empirical frequencies as possible in relative entropy that preserve the eleven linear prices and raise the market second moment by a factor $r$. Reprice each strike at these prices and apply its spread to the new midpoint. Solve the client's private problem anew for each position and spread.

For scale, compare month-end squared VIX closes with annualized sums of squared daily S\&P 500 log returns over the following 30 calendar days. For 108 month-ends in 2017--2025 the ratio of means is $1.176$ rounded. For 2020 alone it is $.830$ and for 2021--2025 it is $1.418$. The index, horizon and return sampling differ from the monthly industry exercise. We use the index comparison to set the size of the price shocks. Pricing the baskets also requires assumptions about their joint returns.

\begin{table}[!htbp]\centering
\renewcommand{\baselinestretch}{1.15}\selectfont
\caption{Repricing 41 positions at $3.1\%$ / $5.9\%$ half-spreads. M and D denote matched and direct purchases at the stated annual sleeve fee. Both tests require M10 to pass and all funded unlinked standing orders to fail. The $1.176$ row uses the unrounded ratio and includes two extra exclusions from Section~\ref{sec:finiteprice}. Dashes mark untested bounds.}\label{tab:stress}
\small
\setlength{\tabcolsep}{10pt}
\begin{tabular}{rrrrrr}
\toprule
$r$ & M10 & Both tests & M35 & M50 & D50\\
\midrule
$.830$   &41 / 41& ---    &41 / 26&33 / 2&40 / 24\\
$1.000$  &41 / 41&41 / 41&41 / 26&31 / 0&41 / 27\\
$1.100$  &41 / 41&23 / 31&40 / 6 & 7 / 0&38 / 6\\
$1.176$  &41 / 41&22 / 30&18 / 0 & 0 / 0&20 / 0\\
$1.250$  &40 / 25&19 / 13& 0 / 0 & 0 / 0& 0 / 0\\
$1.418$  & 0 / 0 & ---   & 0 / 0 & 0 / 0& 0 / 0\\
\bottomrule
\end{tabular}
\end{table}

Table~\ref{tab:stress} uses exact log payoffs of the two proposed designs. The custodian recommends whichever has higher population value. The $r=1$ row uses this same rule, which can improve on the sufficient score bounds in Table~\ref{tab:license}. The direct policy uses the same public performance table. We trim the original sizes only as needed to fit the sleeve. A failure of one policy leaves the optimum open. The third column uses an upper bound for \emph{any} unlinked fund under funded subscriptions, including other sizes and other baskets assembled from the quoted legs. This column is a lower bound on the number of purchases for which the comparison itself is decisive.

At the full-sample index ratio, the sum of absolute option premia rises about $9.8\%$ at the median. At the lower spread the median gain from reoptimizing the private book alone is $9.38$ monthly log basis points. Against that improved alternative the matched policy clears the ten-point rate by only $.1004$ log basis point at the median. At the higher spread the median margin is $.0512$ and the smallest is $.0047$. All 41 clear the low rate at both spreads. We can also exclude every unlinked purchase at that rate in at least 22 and 30 cases, respectively. The higher count at the wider spread can reflect a tighter upper bound on the competing portfolios.

Driessen et al.\ (2009) document priced correlation risk in equity options. Here relative basket prices determine the cost of the interaction even at a fixed market premium. At the same index ratio, preserve both second moments and set the pricing correlation of $H$ and $R$ to $-.05$ or $+.05$. Of the 41 matched purchases at ten basis points, 36 or 41 survive at the lower spread and 19 or 21 at the higher spread. At absolute correlation $.10$ at most three survive. The ordering of industries defines the sign. A price for market variance alone cannot validate the purchase.

A separate allowance of 25 annual basis points on the entire sleeve for collateral funding reduces the 41 low-rate passes at the index ratio to 18 and zero. Using the low spread on the two straddles and the high spread on all other legs, without the extra funding charge, retains all 41 at ten and none at 35. The analysis prices terminal solvency on the sample support. Intramonth variation margin, the availability of quotes and the cost of opening these baskets remain inputs for an actual quote. Appendix~\ref{app:stress} gives the calculations.

\subsection{Paying for a decision from a finite file}\label{sec:finiteprice}
Suppose the custodian observes one hypothetical signal pair for each of the 1,204 dates, drawn independently conditional on returns. Keep the performance table fixed. At ten annual basis points on the five percent sleeve, require a further $.01$ monthly log basis point after fees. The probability of recommending a mandate below this target must be at most five percent for each purchase. At empirical prices the test in Appendix~\ref{app:license} certifies 17 of 41 purchases at the $3.1\%$ half-spread and four at $5.9\%$. Raising the target to $.05$ leaves five and zero. Raising the fee to 35 basis points at the original target leaves none.

At $r=1.176$ we reprice options, reoptimize private holdings and resize both funds for the ten-point fee and $.01$ target before matching (Appendix~\ref{app:stress}). With these trades a population comparison clears all 41 purchases at either spread. The finite test certifies three at the lower spread and none at the higher one, where its smallest error bound is $14.02\%$. The unrounded ratio behind Table~\ref{tab:stress} gives four and zero. Rounding raises the bound for manufacturing against technology from $4.979\%$ to $5.019\%$.

At the unrounded price ratio and the lower spread, the four pairs that pass the finite test fall outside the twenty for which the initial pricing bound rules out an unlinked purchase. A tighter bound that allows a different adverse match for each subscription ratio adds two exclusions. For technology against shops and nondurables against technology, respectively, the probabilities of an erroneous matched approval are bounded by $2.870\%$ and $4.184\%$. Every unlinked fund with funded standing orders has a guaranteed net gain of at most $-.006207$ and $-.006430$ monthly log basis point, respectively. Both comparisons survive rounding the price ratio to $1.176$. For the other two pairs that pass the finite test, the bound leaves unlinked purchases unresolved at full precision. These are per-purchase guarantees for specified pairs. Choosing the best result after opening all the files would require a separate error calculation.

The comparison covers internal draws with locked orders. Averaging gross payoffs remains feasible because proportional trading costs are convex and the license fee is fixed. A buyer authorized to change relative orders with a draw and evaluate the entire program faces a different alternative, as in Section~\ref{sec:program}. The calculation also takes skill as given. It asks when to pay to verify fit.

Return to empirical prices at the ten-point rate and $.01$ target. What if the buyer can certify only the five-basis-point score? With the original trades this restriction certifies three purchases at the lower spread and none at the higher one. Allowing the sponsor to omit distant strikes and choose which side of the industry position to serve adds one purchase at the lower spread. All these choices use only known payoffs and terms before any link is opened. External evidence about ability and evidence about the match have quite different effects on what a finite archive can buy.

\paragraph{Can a year of performance pay replace the evidence?}
Finally suppose the file must also establish ability. Take the independent match at the original performance table, with hit probability $.506703$ up to rounding. At a fixed license rate of ten basis points on the sleeve, assume signing supplies no evidence. Even a direct buyer with a complete market and no trading costs can approve this firm with probability at most $9.83\%$ up to rounding for the additional $.01$ monthly log basis point. The same upper bound calculation requires at least 59,511 independent historical observations to reach $80\%$ approval.

Allow any competing offers that leave the firm with nonnegative cumulative receipts. Set the ratio of service costs to $.84$ as in Table~\ref{tab:launch}, with no restriction on their common scale. Allow unlimited upside and a full year of monthly calls to determine pay. For the same net requirement, Proposition~\ref{prop:term} gives $R_{12}=.867$ up to rounding. The cheaper firm will sign whenever the target will. The approval ceiling is $10.96\%$, with at least 42,985 past decisions needed for $80\%$ approval. A cost ratio above $.867$ can escape this particular exclusion.

Consider the participation constraints alone. It takes at least 15 future calls to separate these two firms by signing. At that horizon a payment solely for a perfect streak would cost over 26,800 times the higher service cost if due. Cap total pay at ten times cost and the first separating horizon rises to 66 independent calls. At twice cost it rises to 284. At a 36-call horizon even a cap of ten times cost still gives the $10.96\%$ approval ceiling. These are limits on screening by a new mandate. A pledge that permits a net loss of the firm's own capital after fees, as in Section~\ref{sec:launch}, changes the result. A long contract with many assessments of a single return supplies only one observation of that call.

\subsection{Can the sponsor substantiate the inputs?}

With the exact hedge and a verified score floor, a selective test can secure half the direct ceiling with 484 paid links. Finding them takes 34,388 draws in expectation (Appendix~\ref{sec:select}). The 1,204 dates provide market returns. The paired decisions in the finite-file experiment are hypothetical.

Consider a public forecast using the sign of the previous twelve months' summed market excess returns. Its score over 1,192 months is $31.18$ basis points, with a nominal one-sided 95 percent lower endpoint of $5.19$ at twelve lags. Over the final 592 months these numbers fall to $17.55$ and $-10.62$ (Appendix~\ref{sec:evidence}). Even a stable mean would leave the conditional performance table unknown.

In Appendix~\ref{sec:measurement}, 29 of 199 block resamples in the public-signal exercise establish a higher premium for direct execution at the intermediate ambiguity radius than at both endpoints. Only seven support both contract switches at an extra cost of $.25$ log basis point. Over 592 forward months the direct strategy fitted to fully matched records trails the single fund by $17.72$ monthly log basis points after subtracting training means and $44.36$ on ordinary excess returns. In a separate exercise without the interaction hedge, the baseline accuracy interval in which direct access adds value while one fund delivers none is about $.00135$ percentage point wide. The purchase bounds therefore price a specified forecast. The public rule offers little evidence that a manager could sustain the required performance.

\Needspace{8\baselineskip}
\section{Conclusion}

A performance contract can establish that a manager makes profitable trades while leaving the investor uncertain about how those trades fit an existing portfolio. In the six-state market, a manager who knows the overlap can reveal it through a choice of funds when paid on client profits. A buyer with access to the interaction hedge can also operate two funds without matching records. With one fund active at a time, the decisive question is whether both parties can commit before the strategy is drawn and the buyer can adjust relative orders afterward.

The implication for due diligence is testable. Among buyers of the same forecast at a fixed base fee, matching should be most valuable when each mandate must qualify separately or the strategy notice arrives after orders close. The timing of notice should matter less where relative orders cannot change. Comparing the notice and order deadlines requires observing any contingent instructions already on file.

A buyer should also price the manager's alternative. Giving the buyer a new trade can make an award more effective. Giving the seller that trade can raise the return on pledged capital enough to defeat screening. The price of the hedge and the return on the manager's own capital determine how much of the surplus remains to pay for matching.

\Needspace{6\baselineskip}
\section*{Funding}
This research did not receive any specific grant from funding agencies in the public, commercial, or not-for-profit sectors.

\section*{Declaration of competing interests}
The authors have no competing interests to declare.

\section*{Data and code availability}
The ancillary files include the six-state calculations, the code for Figure~\ref{fig:region} and the results for joint sensitivity and overlapping purchases. The underlying market series come from the Kenneth R. French Data Library, Cboe and FRED. The analysis uses hypothetical manager calls and client positions as well as the public forecasting rules in Appendix~\ref{sec:measurement}. The Internet Appendix gives the proofs and computational methods.

\clearpage
\phantomsection\pdfbookmark[1]{References}{biblio}
\section*{References}
\setlength{\parskip}{2pt}
\entry{Admati, Anat R., and Paul Pfleiderer, 1990, \href{https://doi.org/10.2307/2938355}{Direct and indirect sale of information}, \emph{Econometrica} 58, 901--928.}
\entry{Admati, Anat R., and Paul Pfleiderer, 1997, \href{https://doi.org/10.1086/209721}{Does it all add up? Benchmarks and the compensation of active portfolio managers}, \emph{Journal of Business} 70, 323--350.}
\entry{Barry, Christopher B., and Laura T. Starks, 1984, \href{https://doi.org/10.1111/j.1540-6261.1984.tb02321.x}{Investment management and risk sharing with multiple managers}, \emph{Journal of Finance} 39, 477--491.}
\entry{Bates, Stephen, Michael I. Jordan, Michael Sklar, and Jake A. Soloff, 2026, \href{https://doi.org/10.1080/01621459.2026.2724031}{Principal-agent hypothesis testing}, \emph{Journal of the American Statistical Association}, advance online publication, 1--38. \href{https://arxiv.org/abs/2205.06812}{Working version}, April 2024.}
\entry{Becker, Connie, Wayne Ferson, David H. Myers, and Michael J. Schill, 1999, \href{https://doi.org/10.1016/S0304-405X(99)00006-9}{Conditional market timing with benchmark investors}, \emph{Journal of Financial Economics} 52, 119--148.}
\entry{Berk, Jonathan B., and Peter M. DeMarzo, 2026, \href{https://ssrn.com/abstract=5939314}{A unified theory of delegated capital management}, working paper, October 24, also NBER Working Paper 34628.}
\entry{Bertschinger, Nils, and Johannes Rauh, 2014, \href{https://doi.org/10.1109/ISIT.2014.6875280}{The Blackwell relation defines no lattice}, \emph{IEEE International Symposium on Information Theory}, 2479--2483.}
\entry{Bertschinger, Nils, Johannes Rauh, Eckehard Olbrich, J\"urgen Jost, and Nihat Ay, 2014, \href{https://doi.org/10.3390/e16042161}{Quantifying unique information}, \emph{Entropy} 16, 2161--2183.}
\entry{BlackRock, \href{https://www.blackrock.com/us/financial-professionals/investments/products/managed-accounts}{Separately managed accounts} and \href{https://www.blackrock.com/us/financial-professionals/investments/products/managed-accounts/option-overlays}{SpiderRock Advisors options solutions}, product descriptions, accessed 15 December 2026.}
\entry{Blackwell, David, 1953, \href{https://doi.org/10.1214/aoms/1177729032}{Equivalent comparisons of experiments}, \emph{Annals of Mathematical Statistics} 24, 265--272.}
\entry{Blake, David, Alberto Rossi, Allan Timmermann, Ian Tonks, and Russ Wermers, 2013, \href{https://doi.org/10.1111/jofi.12024}{Decentralized investment management: Evidence from the pension fund industry}, \emph{Journal of Finance} 68, 1133--1178.}
\entry{Bollerslev, Tim, and Hao Zhou, 2007, \href{https://www.federalreserve.gov/pubs/feds/2007/200711/200711pap.pdf}{Expected stock returns and variance risk premia}, Federal Reserve Board FEDS 2007-11.}
\entry{Brown, Donald J., and Stephen A. Ross, 1991, \href{https://doi.org/10.1007/BF01210570}{Spanning, valuation and options}, \emph{Economic Theory} 1, 3--12. \href{https://cowles.yale.edu/sites/default/files/2022-08/d0873.pdf}{Cowles Discussion Paper 873}, 1988.}
\entry{Catoni, Olivier, 2011, \href{https://arxiv.org/abs/1009.2048v2}{Challenging the empirical mean and empirical variance: A deviation study}, arXiv preprint, \href{https://doi.org/10.48550/arXiv.1009.2048}{doi:10.48550/arXiv.1009.2048}.}
\entry{Cboe Global Indices, \href{https://cdn.cboe.com/resources/indices/Volatility_Index_Methodology_Cboe_Volatility_Index.pdf}{Cboe Volatility Index methodology}, Sections 1--3, and \href{https://cdn.cboe.com/api/global/us_indices/daily_prices/VIX_History.csv}{daily VIX closes}, 2017--2025, accessed 15 December 2026.}
\entry{Chen, Kailin, 2026, \href{https://arxiv.org/abs/2502.06530v19}{Ranking statistical experiments via the linear convex order and the Lorenz zonoid: Economic applications}, arXiv preprint, \href{https://doi.org/10.48550/arXiv.2502.06530}{doi:10.48550/arXiv.2502.06530}.}
\entry{Cvitani\'c, Jak\v{s}a, and Julien Hugonnier, 2022, \href{https://doi.org/10.1111/mafi.12341}{Optimal fund menus}, \emph{Mathematical Finance} 32, 455--516.}
\entry{Czichowsky, Christoph, Johannes Muhle-Karbe, and Walter Schachermayer, 2013, \href{https://ssrn.com/abstract=2342201}{Transaction costs and shadow prices in discrete time}, June working paper. Published as \href{https://doi.org/10.1137/130925864}{Transaction costs, shadow prices, and duality in discrete time}, \emph{SIAM Journal on Financial Mathematics} 5, 258--277, 2014.}
\entry{Deb, Rahul, Mallesh M. Pai, and Maher Said, 2018, \href{https://doi.org/10.1257/aer.20170299}{Evaluating strategic forecasters}, \emph{American Economic Review} 108, 3057--3103.}
\entry{de Oliveira, Henrique, Yuhta Ishii, and Xiao Lin, 2026, \href{https://doi.org/10.1093/restud/rdag117}{Robust aggregation of correlated information}, \emph{Review of Economic Studies}, advance article rdag117.}
\entry{Detemple, J\'er\^ome B., and Piero Gottardi, 1998, \href{https://doi.org/10.1007/s001990050196}{Aggregation, efficiency and mutual fund separation in incomplete markets}, \emph{Economic Theory} 11, 443--455.}
\entry{Driessen, Joost, Pascal J. Maenhout, and Grigory Vilkov, 2009, \href{https://doi.org/10.1111/j.1540-6261.2009.01467.x}{The price of correlation risk: Evidence from equity options}, \emph{Journal of Finance} 64, 1377--1406.}
\entry{Dybvig, Philip H., and Fang Liu, 2018, \href{https://doi.org/10.1016/j.jet.2017.12.006}{On investor preferences and mutual fund separation}, \emph{Journal of Economic Theory} 174, 224--260.}
\entry{Eichberger, J\"urgen, Simon Grant, and David Kelsey, 2016, \href{https://doi.org/10.1007/s00199-015-0913-8}{Randomization and dynamic consistency}, \emph{Economic Theory} 62, 547--566.}
\entry{Elton, Edwin J., and Martin J. Gruber, 2004, \href{https://doi.org/10.1017/S0022109000003999}{Optimum centralized portfolio construction with decentralized portfolio management}, \emph{Journal of Financial and Quantitative Analysis} 39, 481--494.}
\entry{Epstein, Larry G., and Martin Schneider, 2003, \href{https://doi.org/10.1016/S0022-0531(03)00097-8}{Recursive multiple-priors}, \emph{Journal of Economic Theory} 113, 1--31.}
\entry{Fabretti, Annalisa, Stefano Herzel, and Mustafa Pinar, 2014, \href{https://doi.org/10.1016/j.orl.2014.02.002}{Delegated portfolio management under ambiguity aversion}, \emph{Operations Research Letters} 42, 190--195.}
\entry{Fidelity Contrafund, 2024, \href{https://www.sec.gov/Archives/edgar/data/24238/000002423825000018/d2.htm}{Amended and restated management contract}, March 1, Sections V.1 and V.4, Exhibit (d)(2).}
\entry{Fidelity Contrafund, 2026, \href{https://www.sec.gov/Archives/edgar/data/24238/000002423826000023/filing10969.htm}{Form N-CSR for December 31, 2025}, management contract and performance adjustment, filed February 20.}
\entry{Fidelity Magellan Fund, 2024, \href{https://www.sec.gov/Archives/edgar/data/61397/000008120524000106/d1.htm}{Amended and restated management contract}, July 17, Section V.1, Exhibit (d)(1).}
\entry{Fidelity Magellan Fund, 2025, \href{https://www.sec.gov/Archives/edgar/data/61397/000006139725000063/filing8701.htm}{Form N-CSR for March 31, 2025}, statement of operations.}
\entry{Fidelity Magellan Fund, 2026, \href{https://www.sec.gov/Archives/edgar/data/61397/000006139726000075/filing11819.htm}{Form N-CSR for March 31, 2026}, management contract and performance adjustment, filed May 21.}
\entry{Fidelity Series Opportunistic Insights Fund, 2026, \href{https://www.sec.gov/Archives/edgar/data/24238/000002423826000028/filing10952.htm}{Prospectus}, February 28, purchase of shares and disclosure of holdings.}
\entry{French, Kenneth R., 2026, \href{https://mba.tuck.dartmouth.edu/pages/faculty/ken.french/Data_Library/f-f_factors.html}{Fama/French factors} and \href{https://mba.tuck.dartmouth.edu/pages/faculty/ken.french/Data_Library/det_10_ind_port.html}{10 industry portfolios}, US monthly files, October vintage, accessed 15 December 2026.}
\entry{Garc\'ia, Diego, and Joel M. Vanden, 2009, \href{https://doi.org/10.1016/j.jet.2009.03.002}{Information acquisition and mutual funds}, \emph{Journal of Economic Theory} 144, 1965--1995.}
\entry{Gensbittel, Fabien, Ludovic Renou, and Tristan Tomala, 2015, \href{https://ssrn.com/abstract=2548502}{Comparisons of ambiguous experiments}, HEC Paris Research Paper ECO/SCD-2015-1074.}
\entry{Goldenshluger, Alexander, Anatoli Juditsky, and Arkadi Nemirovski, 2015, \href{https://doi.org/10.1214/15-EJS1054}{Hypothesis testing by convex optimization}, \emph{Electronic Journal of Statistics} 9, 1645--1712. \href{https://arxiv.org/abs/1311.6765v7}{February 2016 manuscript}, Theorem 2.1 and Section 2.4.}
\entry{He, Jie, 2016, \href{https://ssrn.com/abstract=1343294}{Information production, endogenous occupational choices, and delegated portfolio management}, working version, January.}
\entry{He, Xue Dong, Sang Hu, and Steven Kou, 2025, \href{https://ssrn.com/abstract=3856785}{Menuless and preference-free screening contracts for fund managers}, working paper, October 31.}
\entry{Henriksson, Roy D., and Robert C. Merton, 1981, \href{https://hdl.handle.net/1721.1/48688}{On market timing and investment performance II: Statistical procedures for evaluating forecasting skills}, \emph{Journal of Business} 54, 513--533.}
\entry{Jones, Howard, Jose Vicente Martinez, and Alexander Montag, 2025, \href{https://ssrn.com/abstract=3883499}{What twins tell us about the performance of separate accounts, mutual funds, and their investors}, working paper, May.}
\entry{Kossen, Jannik, Sebastian Farquhar, Yarin Gal, and Tom Rainforth, 2021, \href{https://arxiv.org/abs/2103.05331}{Active testing: Sample-efficient model evaluation}, \emph{Proceedings of Machine Learning Research} 139, 5753--5763.}
\entry{Li, Jiasun, 2023, \href{https://doi.org/10.1111/jofi.13205}{Information aggregation via contracting}, \emph{Journal of Finance} 78, 935--965.}
\entry{Makkeh, Abdullah, Dirk Oliver Theis, and Raul Vicente, 2017, \href{https://doi.org/10.3390/e19100530}{Bivariate partial information decomposition: The optimization perspective}, \emph{Entropy} 19, 530.}
\entry{Merton, Robert C., 1981, \href{https://doi.org/10.1086/296137}{On market timing and investment performance I: An equilibrium theory of value for market forecasts}, \emph{Journal of Business} 54, 363--406. \href{https://hdl.handle.net/1721.1/48721}{MIT working paper 1076-79}, 1979.}
\entry{Muravyev, Dmitriy, and Neil D. Pearson, 2020, \href{https://doi.org/10.1093/rfs/hhaa010}{Options trading costs are lower than you think}, \emph{Review of Financial Studies}. \href{https://ssrn.com/abstract=2580548}{October 2019 working version}, Table 10.}
\entry{Newfound Research LLC, 2024, \href{https://www.sec.gov/foia-services/frequently-requested-documents/form-adv-data}{Form ADV Part 2A}, March 14, Items 4 and 5. SEC March archive, part 5, CRD 159064, brochure 394120.}
\entry{Olszewski, Wojciech, and Marcin P\k{e}ski, 2011, \href{https://doi.org/10.1257/mic.3.2.89}{The principal-agent approach to testing experts}, \emph{American Economic Journal: Microeconomics} 3, 89--113.}
\entry{Orbis Investment Management (U.S.), L.P., 2024, \href{https://www.sec.gov/foia-services/frequently-requested-documents/form-adv-data}{Form ADV Part 2A brochure}, January 1, Items 4--6 and 11, pp.\ 3--5 and 11. SEC, March 2024 archive, part 5 of 10, firm 158511, brochure 381366, version 2.}
\entry{Rodr\'iguez Dom\'inguez, Alejandro, 2026, \href{https://arxiv.org/abs/2610.00158v1}{Causal price-of-risk mandates under overlapping information}, arXiv preprint, \href{https://doi.org/10.48550/arXiv.2610.00158}{doi:10.48550/arXiv.2610.00158}.}
\entry{Ross, Stephen A., 1976, \href{https://doi.org/10.2307/1886087}{Options and efficiency}, \emph{Quarterly Journal of Economics} 90, 75--89.}
\entry{S\&P Dow Jones Indices, \href{https://fred.stlouisfed.org/series/SP500}{S\&P 500 daily close}, via Federal Reserve Bank of St.\ Louis, FRED, 2017--2026, accessed 15 December 2026.}
\entry{Sharpe, William F., 1981, \href{https://doi.org/10.1111/j.1540-6261.1981.tb00436.x}{Decentralized investment management}, \emph{Journal of Finance} 36, 217--234.}
\entry{Sotes-Paladino, Juan, and Fernando Zapatero, 2022, \href{https://doi.org/10.1016/j.jfi.2022.100981}{Carrot and stick: A role for benchmark-adjusted compensation in active fund management}, \emph{Journal of Financial Intermediation} 52, 100981. \href{https://rednie.eco.unc.edu.ar/files/DT/133.pdf}{RedNIE 133}, April.}
\entry{Strategas Asset Management, LLC, 2024, \href{https://www.sec.gov/foia-services/frequently-requested-documents/form-adv-data}{Form ADV Part 2A}, March 28, Items 4--6 and 10. SEC March archive, part 6, CRD 172000, brochure 299028.}
\entry{Stremme, Alexander, 1999, \href{https://ssrn.com/abstract=1297109}{Optimal compensation for fund managers of uncertain type: Informational advantages of bonus schemes}, working version, October.}
\entry{Thomas, Philip S., Georgios Theocharous, and Mohammad Ghavamzadeh, 2015, \href{https://proceedings.mlr.press/v37/thomas15.pdf}{High confidence policy improvement}, \emph{Proceedings of Machine Learning Research} 37, 2380--2388.}
\entry{Torgersen, Erik N., 1970, \href{https://doi.org/10.1007/BF00534598}{Comparison of experiments when the parameter space is finite}, \emph{Zeitschrift f\"ur Wahrscheinlichkeitstheorie und verwandte Gebiete} 16, 219--249.}
\entry{U.S. Securities and Exchange Commission, 2016, \href{https://www.sec.gov/files/rules/final/2016/ia-4509.pdf}{Form ADV and Investment Advisers Act rules}, Release IA-4509.}
\entry{U.S. Securities and Exchange Commission, \href{https://www.sec.gov/files/formn-port.pdf}{Form N-PORT}, General Instructions, definitions of Fund and Series, accessed 15 December 2026.}
\entry{van Binsbergen, Jules H., Michael W. Brandt, and Ralph S. J. Koijen, 2008, \href{https://doi.org/10.1111/j.1540-6261.2008.01376.x}{Optimal decentralized investment management}, \emph{Journal of Finance} 63, 1849--1895.}
\entry{Vanguard Wellington Fund, 2026, \href{https://www.sec.gov/Archives/edgar/data/105563/000010556326000101/f44516d1.htm}{Form 485BPOS}, investment adviser, performance adjustment and disclosure of complete holdings to service providers, filed March 27.}
\entry{Wang, Zichang, 2024, \href{https://doi.org/10.1016/j.jet.2024.105937}{Informativeness orders over ambiguous experiments}, \emph{Journal of Economic Theory} 222, 105937.}

\clearpage
\setlength{\parskip}{0pt}
\appendix
\appendixheader
\pdfbookmark[1]{Internet Appendix}{appendixguide}
\begingroup
\renewcommand{\baselinestretch}{1.20}\selectfont
\setlength{\parindent}{0pt}
\newcommand{\routeheading}[1]{\par\vspace{12pt}{\sffamily\bfseries\color{ink}#1\par}\vspace{3pt}}
\newcommand{\route}[3]{\noindent\hyperref[#1]{\makebox[4.6em][l]{\sffamily\bfseries #2}#3}\nobreak\hspace{.35em}{\color{graytext}\dotfill}\nobreak\hspace{.45em}\pageref{#1}\par}
{\LARGE\bfseries\color{ink}Internet Appendix\par}
{\large Can a Fund Deliver a Forecast?\par}
{\small Yiming Ma and Xinyu Chen\par}
\vspace{5pt}
The proof of Theorem~\ref{th:launch} starts in Appendix~\ref{app:joint}. Theorem~\ref{th:main} uses Appendices~\ref{sec:proof} and~\ref{sec:value}. Section~\ref{sec:six} proves Theorem~\ref{th:six}.\par
\routeheading{Contracts and investment decisions}
\route{app:joint}{A.1--A.2}{Theorem~\ref*{th:launch}. Approval, binding programs and order timing}
\route{app:paidtv}{A.3--A.5}{Partial records, actual orders and direct trading}
\route{app:region}{A.6--A.8}{Collateral, contract length and related work}
\route{sec:screen}{B}{When performance pay supplies a missing trade}
\route{app:cap}{C}{Bounds on what a public payment can deliver}
\route{app:rate}{D}{Fees tied to the performance of the sleeve}
\route{sec:book}{E}{Matching a forecast to an existing portfolio}
\route{sec:binarytest}{I}{Choosing which client position to serve}
\route{app:public}{J}{Departures from a proportional performance curve}
\routeheading{Fund implementation and the timing of purchase}
\route{sec:proof}{G}{Theorem~\ref*{th:main}. The first profitable fund menu}
\route{sec:assets}{H}{The effect of opening sector markets}
\route{sec:value}{K}{Direct value, conditional mutual information and implementation}
\route{sec:timing}{L}{Buying after partial information about the client's position}
\routeheading{Economic calibration and numerical checks}
\route{sec:prices}{F.1--F.7}{US returns, fee schedules, historical links and the public forecast}
\route{app:execution}{F.8}{Trading costs on the option hedge}
\route{app:license}{F.9}{Account size and the test with 1,204 records}
\route{app:stress}{F.10}{Repricing and the two pairs that pass both tests}
\route{sec:measurement}{M.1}{Public signals and the premium for direct execution}
\route{sec:validation}{M.2}{Block resampling and the 592-month forward evaluation}
\route{sec:unbinned}{M.3}{Accuracy cutoffs without the interaction hedge}
\route{app:solver}{N}{Computing the bounds on a single fund and checking the cutoffs}
\endgroup
\clearpage

\section{Joint verification, matching and trade}\label{app:joint}

\subsection{A finite set of matches that defeats arbitrary offers}

The first two bounds have a common form. For $0<b\le1/3$ and $0<G\le b/(3+b)$ define
\[
                  U(w)=K-\frac{(1-w)(K+c_H)}{1+G}.
\]
Whenever $v>U(G)$, the worst target approval probability without the interaction trade is at most $\alpha$, even with full linkage. Whenever $v>U(7G/4)$, the worst target approval probability for one fund with the interaction but no linkage is at most $4\alpha$. The bounds use only the availability of cash to a declining seller. They do not require a cap on the upside charge.

\begin{proof}
At the target write $T=t_i+\beta_i S$ and $A=\E_q t$. Since $k+t_i\ge|\beta_i|$ and $A+G\E_q\beta\ge c_H$, we have $A\ge(c_H-GK)/(1+G)$. Put $z_{xr}=\E[S\mid X=x,R=r]=G+(x-br)u_r$, using a law independent of $H$ conditional on $x,r$ for $S$. Put $w_r=(z_{+r}+z_{-r})/2=G-br u_r$. The expected cost of $T$ at the tangent to log utility at $W^0$ is $A+\E_q w_R\beta$. Whenever $|w_r|\le w<1$, its negative is at most $-A+w(K+A)\le U(w)$. This permits charges of either sign in response to a hit.

Without $HR$, $u_r=3Gr/(2b)$ neutralizes every gross policy as in Theorem~\ref{th:six}. Here $|w_r|\le G$. Thus under that one match every acceptance is a shortfall, even if the buyer knows the match.

With $HR$ take the four pairs $V\in\{0,G/b\}$ and $L\in\{-G/(2b),G/(2b)\}$ and put
\[
 u_{-1}=3(L-V)/2,\quad u_0=-6L,\quad u_1=3(L+V)/2 .
\]
These are admissible since $|u_0|\le3G/b\le1-G$ and $(1+b)|u_{\pm1}|\le (1+b)9G/(4b)\le1-G$. Substitution gives $|w_r|\le 7G/4$. The four laws generate the same unlinked observations and seller payoffs for every offer.

Consider the subscriptions $a_+,a_-$ of the selected fund. Write $a=(a_++a_-)/2$ and $d=(a_+-a_-)/(2b)$. The derivatives on its two active trades $YH$ and $YHR$ form the row
\[
                   (a,d)\begin{pmatrix}
                      G-bV&-bL\\ -bL&bV
                    \end{pmatrix}.
\]
Indeed $\E[R u_R]=V$, $\E[R^2 u_R]=L$ and $\E u_R=-L$. The derivative on $YR$ vanishes by the fair sign, and the private book and average trades have zero derivatives by optimality. At $a^2+d^2>0$ the choices
\[
       V=\frac{G a^2}{b(a^2+d^2)},\qquad
       L=\frac{G a d}{b(a^2+d^2)}
\]
make the row zero. They are in the rectangle spanned by the four pairs. If both coefficients vanish every pair works. Thus a mixture of the four laws neutralizes all gross changes. Under that mixture, the net gain is at most $U(7G/4)$ by concavity. Expected log gain is linear in the law for a fixed offer and implementation, so one of the four laws must give a shortfall.

For any realized archive and public seed, hiring implies a shortfall for at least one of these \emph{same four} laws. The signing decision and selected item are identical across the laws because the seller observes no order, payments are public and its trading alternative uses only the manager margin. Integrating the indicator inequality gives the bound $4\alpha$. No union over possible funds, fee schedules or archive lengths is necessary. At the terms in the text, $U(G)$ and $U(7G/4)$ are respectively $1.167$ and $1.792$ log basis points rounded up.
\end{proof}

\paragraph{Tighter bounds at the terms of Table~\ref{tab:launch}.}
For the first row, make an offer with probability $\alpha$ and decline otherwise. Charge $c_H$ with no reserve and retain the initial portfolio before fees. The target signs at equality. Every error probability is at most $\alpha$ by construction.

For the second row replace the four pairs above by $(V,L)=(0,\pm3/20),(2/5,0)$. The respective maxima of $|z_{xr}|$ are $19/20,19/20,7/10$, and $|w_r|\le17/160$ throughout. In coordinates $(\xi,\zeta)=b(V,L)/G$ the neutralizing points lie on
\[
     (\xi-1/2)^2+\zeta^2=1/4.
\]
The triangle of feasible mixtures is $\xi\ge0$, $3\xi\pm8\zeta\le6$. It contains this circle since $3/2+\sqrt{73}/2<6$. The tangent bound $U(17/160)$ is $101/48$ log basis points. Each realized hiring decision therefore fails at one or more of the same three vertices. Integration gives $3\alpha$. The mixture used to show a shortfall may depend on the chosen subscriptions. The vertices do not.

\subsection{The worst distribution for the posted offer}\label{app:sharp}

For a selected side $j$ write $z_r=\E[S\mid R=r]$, $u=\E[XS\mid R=0]$. The record gives one Bernoulli sign with mean $u$ on each middle date. The law of $S$ at the tails may differ arbitrarily across private positions. Put
\begin{align*}
 C_s&=\frac{\log(1-4s^2)}6+
          \frac1{12}\sum_{\pm}\log(1-s^2(1\pm b)^2),\\
 a_s&=\tfrac12\operatorname{arctanh}(2s),\\
 e_s&=\tfrac12\{\operatorname{arctanh}(s(1+b))+\operatorname{arctanh}(s(1-b))\},\\
 d_s&=\tfrac12\{\operatorname{arctanh}(s(1+b))-\operatorname{arctanh}(s(1-b))\}.
\end{align*}
Evaluating \eqref{eq:paidsame} at all three spreads gives the exact log gain
\begin{equation}\label{eq:oneprice}
       \log(1-A)+C_s+a_s m_j+\{(e_s-a_s)z_0+d_s j u\}/3,
        \qquad m_j=(2z_j+z_0)/3.
\end{equation}
At $R=0$ the two conditional means are $z_0\pm u$. Consequently $|z_0|+|u|\le1$. With the exposure and private tilt used here, $0<a_s-e_s<d_s$. The lowest possible last term subject to $ju\ge-\delta$ occurs at $ju=-\delta$ and $z_0=1-\delta$. Treating the two means as independent bounds would understate the guarantee. If $Q=B-k/2>0$ and $m=(c_L-A)/Q$, any signer therefore delivers at least
\begin{equation}\label{eq:sharpfloor}
     \log(1-A)+C_s+a_s m
                    -\frac{(a_s-e_s)(1-\delta)+d_s\delta}{3}
\end{equation}
unless $ju<-\delta$. The probability of that event is at most $T_N(\delta)$ in Proposition~\ref{prop:center}, even with selective entry. At $\delta=.083$ the guarantee is $3.08667$ log basis points rounded down and $T_N=.04893$ up to rounding. Both recommendations induce strict entry at the target. Its best private return per dollar is $1+G/2$. This proves the third line of Table~\ref{tab:launch}.

\paragraph{Two uses of a draw.}
Write $C=\log(1-A)+C_s+a_s m$. With no links, offer side $+$ with probability $\alpha$, side $-$ with probability $\alpha$ and decline otherwise. By \eqref{eq:sharpfloor} a signer on a side with $ju\ge0$ gives at least $C-(a_s-e_s)/3$, or $4.4685$ log basis points rounded. Only the other side can cause an error. This proves the $2\alpha$ lower bound under review of the selected mandate.

For a binding program let $\pi$ be the probability of $+$ and $\bar m=\pi m_++(1-\pi)m_-$. Under \eqref{eq:base} the mean fee is $A+B\bar m$. The firm can mix its private trades in the same proportions, so signing implies $\bar m\ge m$. Averaging \eqref{eq:oneprice} and minimizing over $|z_0|+|u|\le1$ gives the exact floor
\begin{equation}\label{eq:program}
             C-\tfrac13\max\{a_s-e_s,|2\pi-1|d_s\}.
\end{equation}
To attain it use $(z_0,u)=(1,0)$ when the first term binds, or $(0,-\operatorname{sign}(2\pi-1))$ when the second binds strictly. Set the conditional mean of $S$ to $z_0+xu$ in the middle and to $(3m-z_0)/2$ on both tails, independently of $H$ given $X,R$. Both scores equal $m$. The fair $H$ makes $Y$ independent of $(S,X,R)$, so the best private return is $1+m/2$. At $c_L$ the firm signs at equality. The target signs strictly for every $\pi$. Hence the three-point hurdle holds for this offer precisely between $.45521246$ and $.54478754$ up to rounding, including the endpoints.

For the order calculation at $\pi=1/2$, replace $b$ by $t\in[0,b]$ only in $1+jbx$ in the subscription. The book retains the $BjR$ adjustment. The difference in orders across branches is $2(1-A)st/.05$. For any fixed $t$ minimize mean log gain over the 24 masses on $(H,R,X,S)$ with the known $(H,R,X)$ marginal. Require expected pay less $c_L$ to cover the return above cash on $k$ for each of the 25 private policies (five choices per call). These linear inequalities describe all signing populations since higher costs only restrict entry. The minimum is concave in $t$ because each law gives log utility of affine wealth in every cell. It exceeds three log basis points at $b$. The linear programs at $.23871$ and $.23873$ bracket three from below and above, respectively. This locates the cutoff for the stated response of orders.

The signature must bind. For instance take $c_H$, middle mean $-.7x$ and tail means $.075$ at $R=1$ and zero at $R=-1$, again independent of $H$ given $X,R$. The sides have scores $.05$ and zero. The seller earns $.00475$ and $-.82025$ basis point above its alternative. The client gains $-5.133$ and $8.204$ log basis points. With a fresh choice after the draw the seller accepts only the losing side.

Alternatively pay $T=A+BS$ regardless of the draw and remove $BjR$ from the personal position. The signing decision is now common to both branches. At a fair draw $\E S\ge m$ for every signer. Relative to \eqref{eq:paidsame} net wealth adds $BjRS$. For $|R|=1$ put $h=B/[(1-A)W_x^0]$. The product of the two wealth ratios to \eqref{eq:paidsame} is
\[
    (1+hS/(1+2sS))(1-hS)=1-(2sh+h^2)/(1+2sS).
\]
There is no change at $R=0$. Thus with $h_* = B/[(1-A)(1-b)]$ the fair floor in \eqref{eq:program} plus $\tfrac13\log[1-(2sh_*+h_*^2)/(1-2s)]$ gives a lower bound of $4.146$ log basis points. This second offer insulates participation from the realized side.

\paragraph{Why the matched voting bound is tight.}
Take $\delta$ solving $T_N(\delta)=\alpha$ and $0\le m\le G$. Fix a side $j$ and a number $t<\delta$ arbitrarily close to $\delta$. Generate $S$ independently of $H$ conditional on $(X,R)$, with
\[
  \E[S\mid X=x,R=r]=
  \begin{cases}
    1-t-jtx,& r=0,\\
    (3m-1+t)/2,& r=\pm1 .
  \end{cases}
\]
Set $Y=HS$. All these means are in $[-1,1]$ on the domain considered. Both sides have $m_j=m_{-j}=m$, while $ju=-t$. The fair market sign makes $Y$ independent of $(S,X,R)$. Hence even a seller choosing the best direction and spread after seeing $Y$ earns at most $1+m/2$ privately. A firm costing $c_L$ signs either recommendation at equality. The archive chooses $j$ with probability $T_N(t)>\alpha$. The gain on this side tends to \eqref{eq:sharpfloor}. Every strictly higher hurdle therefore violates the joint approval test for some admissible law. The limiting law alone would give only equality of error probabilities.

For smaller rebates with $A>c_L$, use the construction with score zero. Entry then holds strictly and the gain on the wrong side is negative. Thus for the posted $B,s$ and a positive hurdle, the lower rebate endpoint obtained from \eqref{eq:sharpfloor} is necessary. Larger rebates improve the guarantee up to the target's entry ceiling. This argument fixes the voting rule, the portfolio, the base order and the payment formula. It does not optimize over all single-fund contracts.

A second fund removes the need for any matching. Use $T=A+B S$ with the same $k$, and put $\eta=(c_L-A)/(B-k/2)$. A half-and-half private mixture of the two directions earns $1+\E S/2$. Hence signing requires $\E S\ge\eta$. Offer the two gross funds
\[
                (1-A)W_x^0(1+\eta S)+A+B S .
\]
Each has price one for each call, is positive and can be bought with the full initial dollar. The log gain is at least $\log(1-A)+d(\eta)=7.8255$ log basis points up to rounding. The target accepts. This comparison retains the bounds on public charges, but permits a public reward for a correct call even when it is not calculated on a base subscription.

\subsection{Bounds with partial information on dependence}\label{app:paidtv}

Let $P^0$ be the product of the two conditional signal margins in each state, multiplied by the state probabilities. Restrict each candidate law $P$ to $\operatorname{TV}(P,P^0)\le r$ with its \emph{own} margins. This restriction can leave ability completely unknown. Take the numerical terms in Table~\ref{tab:launch}.

For $r=.10$ the first obstruction already fits. Its distance is $.09375$. To establish the second, we need four closer laws. For $t=.61$ take the preceding construction with $(V,L)$ replaced by $(tV,tL)$ at the vertices
\[
              (.1\pm.245,0),\quad (.1,\pm.11).
\]
For each vertex the conditional means are in $[-1,1]$, and distance is
\[
         \frac{t}{6}\sum_{r'=-1}^1(1-b^2 r'^2)|u_{r'}|
                  \ \le\ .09865 .
\]
The convex hull before scaling contains the circle of radius $.1$ around $(.1,0)$ since $1/.245^2+1/.11^2<100$. The neutralizing pair for every subscription lies on that circle, except that any point works for the zero row.

Fix such a pair. Write $P$ for the corresponding mixture of target vertices. Let $Q$ have the same scaled $u$ but replace $G$ by $tG$ in the formula for $z_{xr'}$. This is a pricing device. The manager need only agree to the offer under $P$. The derivative row under $Q$ is $t$ times the original zero row. For $Z$ equal to the ratio of net client wealth to the original book, Jensen under $P$ gives
\[
            \E_P\log Z\le \KL(P\Vert Q)+\log \E_Q Z .
\]
The conditional means of $S$ differ by $(1-t)G$ and both have magnitude at most $.416$. Indeed along the circle $|u_0|\le.6$ and $|u_{\pm1}|\le.15(1+\sqrt{2})$. Binary relative entropy is the Taylor remainder of $d$ with $d''(z)=1/(1-z^2)$. The entropy term is therefore at most $[(1-t)G]^2/[2(1-.416^2)]$, below $2.300$ log basis points.

At the target the reserve could earn $1+G/2$, so $A\ge A_*=(c_H-KG/2)/(1+G)$. The absolute value of the pricing coefficient $w_{r'}$ under $Q$ is bounded by $\bar w=tG[1+3(\sqrt2-1)/4]$ using the same circle. Thus $\log \E_Q Z\le \bar w(K+A_*)-A_*<.612$ log basis point. Together these give a strict shortfall under the mixture and hence at one vertex. Applying the same four-indicator argument proves the bound. The last row uses independent conditional laws for its upper bound. All constructions attaining approval remain valid on the smaller class.

For the opposite result, $|u|=|\E_P[XS\mid R=0]|\le6r$ since the variable $XS\mathbf1_{\{R=0\}}$ has mean zero under $P^0$ and magnitude at most one. Thus for $r\le.014$ either fixed side works in the one-fund construction by the bound following \eqref{eq:oneprice} with $\delta=.084$. No sampling, vote or choice by the seller is needed. For the prescribed side and price we can be more precise. The boundary law for \eqref{eq:sharpfloor} with $|u|=t$ has total variation $t/6$ from conditional independence at its own margins. It changes dependence only in the middle. Solving \eqref{eq:sharpfloor} at three log basis points with $6r$ in place of $\delta$ gives $r=.01470105$ rounded. Above this radius that fixed side can fall short. At the original voting boundary the adverse distance is only $.01374607$. A narrow quotation interval can thus coexist with a small amount of uncertainty about the match. The sharp calculation permits the firm's accuracy to differ across spread levels. The interval between this fixed-policy cutoff and the obstruction at $.10$ remains open for unrestricted offers.

\subsection{Proof of Proposition~\ref{prop:order}}\label{app:incidence}

For a five percent gain we have $R=0$ and $S=1$. The order exceeds $.4$ if and only if $jx=1$. The change to the payment is therefore $\epsilon jX(1+S)\mathbf1_{\{R=0\}}$ with $\epsilon=.0002$. Let $u=\E[XS\mid R=0]$ and $q_B=B-k/2$. Since $\E[X\mid R=0]=0$, the firm can cover its cost only if
\[
                 q_B m_j+\epsilon j u/3\ \ge\ c_L-A .
\]
At target accuracy the expected change averages to zero over the two sides, so the preferred side still gives the target a strict reason to sign. To establish safety under any forecast law, set
\[
 l_\pm=(1-A)[1-s(1\pm b)],\qquad
 h_\pm=(1-A)[1+s(1\pm b)]\mp2\epsilon,\qquad
 d_\pm=\tfrac12\log(h_\pm/l_\pm).
\]
These are middle-spread miss and hit wealths for $jx=\pm1$ and the associated log coefficients. Put $e=(d_++d_-)/2$, $d=(d_+-d_-)/2$ and
\[
 C=\tfrac23\log(1-A)+\tfrac16\log(1-4s^2)+
                         \tfrac1{12}\sum_{\pm}\log(h_\pm l_\pm).
\]
As in \eqref{eq:oneprice} the log gain equals
$C+a_s m_j+(e-a_s)z_0/3+d j u/3$. Using the seller's inequality and $|u|,|z_0|\le1$ bounds it below by
\[
 C+a_s\frac{c_L-A}{q_B}-
     \frac{|e-a_s|+|d-a_s\epsilon/q_B|}{3}>.000441 .
\]
Here $d=.0048060$ and $a_s\epsilon/q_B=.0048248$ up to rounding. The same calculation gives more than $3.57$ log basis points at each of $\epsilon=.00019$ and $.00021$. At the target either order is verifiable from the units held. Entry at other laws is evaluated by the firm that knows the law, whether or not it prefers this particular side.

For an uninformed firm requiring robust participation, the signed offer and the gross subscription rule are common across the three benchmark laws in Appendix~\ref{app:joint}. For one of those laws the expected gross change at the tangent is nonpositive. Under that very law $\E[k+T]\ge k(1+G/2)+c_H$ by participation. Even a payment conditioned on the entire client record must obey $k+T\ge0$. Since $W_x^0\le1+b$ and $\E[1/W_x^0]=1$, Jensen bounds the client's log gain by
\[
             \log\left(1+k-\frac{k(1+G/2)+c_H}{1+b}\right).
\]
Its maximum at $K$ is below $2.66$ log basis points. The same three-indicator inequality applies. Common charges require no robust participation assumption because all three laws give the firm exactly the same menu of payoffs.

For the implementation based only on dollar profits, let $p_\pm=(1-A)s(1\pm b)+B$ be profits on the two orders at a middle-spread hit. In client dollars set
\[
 r=\frac{.0008}{p_+-p_-},\qquad p_*=\frac{.0029-rp_-}{.20-r}.
\]
For dollar profit $P$ on all subscribed units pay, before the rebate,
\[
       \min\{.0066,\ .20\min(P_+,p_*)+r(P-p_*)_+\}.
\]
Here $P_+=\max(P,0)$. This gives $.0029$ and $.0037$ exactly. Move the static spread indicated in the text into the fund. Its net return before charges becomes $.05(1+jR)S+.09jR$. The tail hit earns at least $3.8p_->.06326$, beyond the cap at $.06290$ up to rounding. All other profits are nonpositive. The residual book is the previous one less $.09n_x jR$ and is above $.26$ in every state. Hence each state, position and trade produces the earlier allocation. Without the static shift the increase from the larger middle profit to the smaller tail profit would require an increase in the marginal award. A single declining rate schedule on dollar profits could not match the payments.

The proof uses only the inequality for the chosen sign rule, including if that rule is privately selected. A discrepancy of $z$ dollars in the inequality, as could result from mistaken seller beliefs, reduces the certified log gain by $a_s z/q_B$. At $\epsilon=.0002$ the tolerance above the three-point requirement is about $.0585$ basis point in this inequality. Target entry must be checked separately.

\subsection{A direct benchmark with two limits on pay}\label{app:ceil}

The last line of Panel A has a general form. Suppose the best private gross payoff is at least $1+\rho\E S$ for every law and is exactly $1+\rho g$ under a uniform score $\E[S\mid i]=g\in[0,G]$, where $0\le\rho\le1$. Both licenses satisfy this condition. Keep $HR$ and allow even direct trading. Let
\begin{equation}\label{eq:bestincentive}
 s(A)=\max_{0\le k\le K}\{\min(D,A+k)-\rho k\},\quad
                 a+G s(a)=c_H .
\end{equation}
Here $s(A)$ is the largest sensitivity of profit net of the private alternative for a given average charge at a uniform score. The equation has a unique solution $a>-K$ for $c_H>0$, by continuity and strict increase of the left side. Take $0\le K\le .10$, $0\le c_L\le c_H\le .10$, $c_H>0$, $D\ge0$, $0<\alpha<1$, $0<G\le.5$ and
\[
       \log(1-a)<v<d(G)+\log(1-a),\qquad d(\eta)+\log(1-a)=v .
\]
The exact probability of hiring at the target equals one for $s(a)>0$ and $c_H-c_L\le (G-\eta)s(a)$. Otherwise it equals the power of the randomized size-$\alpha$ upper-tail test at $(1+\eta)/2$ against $(1+G)/2$. This is the optimum guaranteed over target matches even with all historical messages. Two portfolios suffice, with no private messages needed from the archive.

\begin{proof}
The maximum in \eqref{eq:bestincentive} is attained at $k=\min(K,(D-A)_+)$ for $A\ge-K$. At $A=a$ we may therefore post $k=\min\{K,[(1+G)D-c_H]_+/(1+\rho G)\}$. Substitution for the three cases gives the minimum in Section~\ref{sec:shorter}. The function $s(A)$ is nondecreasing. For any charge of mean $A$ at fair calls the profit slope $l=\E_q\beta-\rho k$ satisfies $l\le s(A)$. A contract accepted by the target therefore has $A\ge a$. At a lower uniform skill $g$, its expected revenue above the private alternative, before service cost, is at least
\[
       A+g l=(1-g/G)A+(g/G)(A+G l)\ \ge\ a+g s(a).
\]
Any other contract the lower type prefers must itself have fair-call charge at least $a$, since $A+g s(A)$ is strictly increasing. Under conditional independence of $X$ and $Y$ given the state the mean wealth ratio to $W_x^0(1+gS)$ is $1-A$ as in Appendix~\ref{app:cap}. Hence every such choice gives the client at most $d(g)+\log(1-a)$.

Above the dispersion threshold, take $c=c_L$ and $g$ just below $\eta$. On every archive and seed inducing target entry this type strictly enters and cannot deliver the target. Safety bounds the probability of the target's hiring event under that lower law by $\alpha$. Pass to the boundary by continuity on the finite archive. At $s(a)=0$ and equal costs, the same argument uses weak entry and the convention that ties sign. At the conditionally independent target the likelihood ratio depends only on hits, yielding the power bound.

To attain both cases use the maximizing reserve at $a$, $B'=\min(D,a+k)$ and $T=a+B'S$. This respects limited liability and gives the target exactly $c_H$ above the private alternative. Use $(1-a)W_x^0(1+\eta S)+T$ for the two gross funds. They have price one and are positive since $a\le c_H$, $k\le.10$, $b\le.5$ and $\eta\le.5$. The client's gain is $\log(1-a)+L(\eta,\E S)$. If $s(a)>0$ and the dispersion condition holds, a signer must have $\E S\ge\eta$ by the private opportunity bound. In the remaining cases use the passing test alone to decide when to offer. The probability of passing is at most $\alpha$ whenever $\E S<\eta$. The target accepts whenever offered. If $s(a)=0$, hiring without evidence cannot separate any types, so the power expression applies even at zero dispersion.
\end{proof}

With the broader license $s(a)=a=c_H/(1+G)$ when $D\ge a$. The same is true without a refundable pledge, $K=0$, even under restricted trading. Here $\eta=.026366$, the largest tolerable cost difference is $.01125$ basis point and the actual difference is $.08$. The power is $.203562$. The first sample size attaining $.80$ is $11{,}053$. With restricted private trading and $K=17$ basis points but $D$ reduced to $20/12$ basis points, the slope in \eqref{eq:bestincentive} falls. Both a cap on the size of the payment and a shortage of collateral can thus make an archive indispensable.

One rival is a common third-party charge $w\ge0$ paid by every hired firm, fixed before the experiment. It raises both service costs. With the broader license the most dispersion even the unrestricted payment can absorb at a cutoff $t\le G$ is
\[
                   (G-t)\{1-\exp(v-d(t))\}.
\]
Indeed participation requires a fair-call price at least $(c_H+w)/(1+G)$, while delivering $v$ at $t$ requires a price no larger than the expression in braces. The product is below $.051$ basis point throughout the relevant interval $[\eta,G]$. One can bound each factor at its favorable endpoint on 1,000 equal subintervals. The archive is still necessary. More directly, for $t$ the new utility cutoff the mimic argument applies, and the test power decreases as that cutoff increases. If even the target cannot deliver $v$, its hiring probability is at most $\alpha$ under the independent match. This check concerns one common expense. A menu of different expenses, a payment for walking away and an opportunity to post a stake before history is collected change the incentive constraints.

\Needspace{6\baselineskip}
\subsection{Checking the offer across markets}\label{app:region}

Use fractions of wealth in the formulas. Keep $c_H=.50$ basis point, $D=33$ basis points, $b=.25$, $s=.02$, $N=1{,}191$ and $\alpha=.05$. Put $Q=B-k/2$ and $A=B-k$. With the gain rate fixed, the base order in \eqref{eq:base} is $B/.005$. The seller's excess receipts at the target are $A+GQ-c_H$. At $B_{\max}=D/2$ its participation condition determines the largest rebate. For the repriced offer set
\[
   \bar k=\min\{K,[(1+G)B_{\max}-c_H]/(1+G/2)\},\qquad
   B=\frac{c_H+(1+G/2)\bar k}{1+G}.
\]
Use $k=\bar k$ or require the same $B$ to work on $[\bar k-h,\bar k]$ for $h=.05$ basis point. At the upper endpoint the firm signs by the tie rule. Every interior rebate gives strict entry. Throughout the plotted domain $10<B\,10^4\le16.5$, $|A|<.0001$ and $Q>0$. The minimum units in \eqref{eq:paidsame} exceed the base because $(1-A)s(1-b)>9B$. The residual personal book exceeds $.21$. Both fees satisfy the cap and limited liability.

Use the constants in \eqref{eq:oneprice} and solve $T_N(\delta)=.05$, giving $\delta=.0824764343$. Write
\[
  J=C_s-\{(a_s-e_s)(1-\delta)+d_s\delta\}/3,\qquad t=v-\log(1-A).
\]
For either fee, a signer has the relevant score at least $m=(c_L-A)/Q$. For the one-fund offer the score is $m_j$ and for the two funds it is $\E S$. Both constructions meet the hurdle provided
\begin{equation}\label{eq:room}
   \Delta=c_H-c_L \ \le\
   c_H-A-Q\max\left\{(t-J)/a_s,\ d^{-1}(t)\right\}.
\end{equation}
Here $d^{-1}$ is the nonnegative inverse. All plotted feasible points have $0<m\le G$. At fixed $B$ and $c_L$, increasing $k$ increases $m$ as $(1+m/2)/Q$ and raises $\log(1-A)$. Thus the lower rebate endpoint suffices for safety. At fixed $k$ the two guarantees decrease with $B$, while the target's surplus increases. The two-fund portfolios in Appendix~\ref{app:joint} use their own common hit award. This comparison allows a change of fee formula across products.

Intersect \eqref{eq:room} with $v>U(7G/4)$ and $\Delta>(G-\eta)c_H/(1+G)$, taking $\eta$ from Appendix~\ref{app:ceil} at the broad license. The second inequality is strict because equality permits approval with no evidence. These conditions deliver the two upper bounds and the decline from certain approval. They need not order the broad-license probability relative to the $20\%$ ceiling. The nine panels each evaluate 361 equally spaced scores $G\in[.04,.076]$, below $1/13$. The remaining axis follows directly from the inequalities. The outline additionally requires $k\le K$ and target participation at the original terms.

For the fixed intervals in Section~\ref{sec:region}, surplus is smallest at the lowest $B,G$ and highest $k$, giving $.0047$ basis point. The opposite corner in $B,k$, at the lowest cost floor, gives one- and two-fund guarantees of $3.36653$ and $8.35296$ log basis points rounded down. The ceiling $U(7G/4)$ increases with $G,K$ and is below $2.606$ throughout. The broad-license tolerance is at most $.065(.50)/1.06<.031$ basis point. Test power rises with the alternative hit probability and falls with the null probability by monotonicity of binomial tails and boundary randomization. Since $\eta$ increases with $v$ and decreases with $G$, the endpoint powers are $.305363$ and $.388399$. This proves the comparison over the full intervals. The computation also minimizes expected log payoffs over the 24 state and message cells, imposing all 25 private trading policies at both recommendations, as a check on the lower bounds.

\paragraph{Trading off the rebate and the paid base.}
Return to the terms of Table~\ref{tab:launch}. For a given rebate $k$ the smallest award the target accepts is
\[
 B_*(k)=\frac{c_H+(1+G/2)k}{1+G}.
\]
A higher award raises $A$ and reduces the score certified by signing as long as that score is positive. A nonpositive floor already permits a zero-score signer. On the entry boundary,
\[
 Q_*(k)=\frac{c_H+k/2}{1+G},\quad
 A_*(k)=c_H-GQ_*(k),\quad m_*(k)=G-\frac{\Delta}{Q_*(k)}.
\]
Increasing the pledge now lowers $A_*$ and raises $m_*$. The best hurdle in \eqref{eq:sharpfloor} for a fixed $k$ therefore increases along this boundary. Its root at three log basis points is $k=14.93758512$ basis points. At the top $B_*=D/2$, giving $k=16.41463415$. The required base orders range from $.3011624$ to $.33$ and fit the subscriptions. Interior rebates support strict participation by raising $B$ slightly. This is the projection onto $k$ of the feasible pairs for a fixed quote, exposure and majority rule.

\paragraph{How much could a better use of the file save?}
Keep the return, payment and wealth formulas \eqref{eq:base}--\eqref{eq:paidsame}, with variable paid base. Allow any menu of sides, rebates and awards in this family after seeing all $N$ rows, and any feasible common $s$ for the chosen item. Under review of the selected mandate even an arbitrary use of the observations cannot guarantee certain target approval with a pledge limit below $14.76142$ basis points.

To prove this, take a limit $K$ near the claimed cutoff, write $m=m_*(K)>0$, and consider two laws indexed by $j=\pm1$. Under law $j$ set the conditional mean of $S$ to $-jtx$ on the middle spread and $3m/2$ on both tails, with $0<t<\delta$ close to $\delta$. Generate $Y$ as in the sharpness argument above. Both arms have score $m$ at both laws, and private trading earns $1+m/2$. A firm costing $c_L$ accepts every item the target accepts. Indeed its surplus before costs is at least
\[
 B_*(k)(1+m)-k(1+m/2)
       = c_H-(G-m)Q_*(k)\ge c_L.
\]
The independent target puts positive mass on every archive. Certain approval therefore requires a target-acceptable offer at every archive, almost surely in the public seed. The cheaper firm signs. Even if it prefers a different item, participation gives
\[
       A\ge \frac{c_L-mk/2}{1+m}\ge A_*(K).
\]
All seller preferences and the tie rule coincide across the two laws for any given menu.

The only difference between the likelihoods is the sign of $\E[XS\mid R=0]$. Conditional on the count of middle observations, majority minimizes the equally weighted error even with the full file. Thus for at least one law the chosen side is $j$ with probability at least $T_N(t)>\alpha$. On that side the gain is at most
\[
    \log(1-A_*(K))+
    \max_{0\le s<1/2}\{C_s+a_s m-d_s t/3\}.
\]
This relaxes the subscription constraint. The maximand is a strictly concave average of log returns on that side. At $t=\delta$ its first derivative in $s$ vanishes at $.01924578$ at the capital cutoff. Equating the display to the hurdle gives $14.76142652$ basis points. The display rises strictly with $K$ near the root. Just below it one can choose $t<\delta$ sufficiently close to preserve strict shortfall. Smaller limits are excluded by nesting. For example $K=14.75$ basis points and $t=\delta-10^{-6}$ give at most $2.99826$ log basis points and error at least $.050002$. Allowing both prices and trading size to respond to a full archive thus saves at most $.177$ basis point of pledge relative to the simple vote. The comparison leaves open contracts with different payoffs or fees assessed on the actual order.

\subsection{How many future calls can stand in for past calls?}\label{sec:horizon}

The preceding contracts settle after one investment. A manager that cannot post a bond today can still put years of future fees at risk. Consider a new relationship. The firm can lose its service cost but can never end up paying the client on balance. How long a contract would release the buyer from the need to examine the manager's record?

Give the parties $M$ new independent decisions after one irrevocable hiring decision. The outside book reinvests at each date in $W^0_X$. Let $\Pr(i,X=x)=\mu_x q_i W^0_{xi}$, as in the spread market, and let $\sigma_i$ denote the direction of the market. Consider two possible firms. At either firm $S=Y\sigma_i$ is independent of $(i,X)$, with mean $g$ equal to $G$ or $\eta$, where $0<\eta<G<1$. Put $p_g=(1+g)/2$. The historical and future rows are independent with the same law. The calls are verifiable at settlement. The more accurate firm costs $c_H$ to operate for the term and the other costs $0<c_L\le c_H$. No capital is encumbered. There is no other cost of signing or payment for declining.

A signed contract pays the risk-neutral firm between zero and $B c_H$ in discounted dollars over the whole term, with $1\le B\le\infty$. All amounts are in units of initial wealth. Any interim net payments to date must be nonnegative in total. Settlement may use the entire path, including client orders. There are no other sources of evidence about type. Both firms can follow the same instructions. The probability of hiring a firm whose mandate falls short of the required net gain must be at most $\alpha$, even when the sponsor has direct access. The requirement is $v=d(\eta)$ in average expected log units per decision. Proving a bound with just these two firms also bounds any procedure required to work for a larger class containing both.

Write $U_m(p,q;t)$ for the probability under $\operatorname{Bin}(m,q)$ of passing the randomized upper-tail test of size $t$ under $\operatorname{Bin}(m,p)$. Define
\[
 R_M=\begin{cases}
        B U_M(p_G,p_\eta;1/B),& B<\infty,\\
        (p_\eta/p_G)^M,& B=\infty .
     \end{cases}
\]

\begin{proposition}[Putting future fees at risk]\label{prop:term}
If $R_M\ge c_L/c_H$, the probability of hiring the accurate firm after $N$ independent historical observations is at most $U_N(p_\eta,p_G;\alpha)$. This holds for every menu, even with full linkage, adaptive trading and settlement on the realized orders. For the two participation constraints alone, ignoring client funding and utility, $R_M<c_L/c_H$ suffices to induce only the accurate firm to sign.
\end{proposition}

\begin{proof}
Fix any history and public draw that induce target entry. Under the target's choice the expected payment must cover $c_H$. For the cheaper firm following that same choice the expected payment is at least $c_H R_M$. Indeed, the likelihood ratio between the two future paths depends only on the hit count. Pay first on paths with most hits, using a partial award at the boundary, as in Bates et al.\ (2026, Proposition 4). With no cap, pay $c_H/p_G^M$ only when every call succeeds. These payments attain the lower bound on imitation revenue. At the target cost the firm signs by the entry convention.

When $R_M\ge c_L/c_H$ the cheaper firm signs, possibly on different terms. Whatever its choice, it receives a strictly positive expected payment. Before fees even an investor who knows the true law can gain at most $M d(\eta)$. At each date use an independent fair call as the reference. For each dollar of gross wealth let $V_{xy}$ be its next payoff conditional on the past. Self-financing gives
\[
 \E_{\rm fair}\frac{V_{XY}}{W_X^0}
           =\sum_{x,y}\frac{\mu_x}{2}\E_q V_{xy}\le1 .
\]
Multiplication over dates bounds the expected gross ratio under fair calls by one. Changing measure to the cheaper firm adds $M d(\eta)$ in relative entropy, giving the log bound by Jensen's inequality. A positive payment on some paths makes the net inequality strict. One can accumulate interim fees in cash until settlement in this comparison, so refunds of earlier payments are allowed if cumulative discounted fees stay nonnegative.

Hence the old histories inducing target entry have probability at most $\alpha$ at the cheaper firm. The likelihood ratio for the old records gives the stated ceiling, now with the roles of the two distributions reversed.
\end{proof}

The two tests answer different questions. Future payments determine whether the wrong firm would take the job. Past calls determine how often a buyer can offer it if both would take it. The converse concerns entry alone. An award concentrated on a long streak of hits may cost the client more than the entire value of trading. Section~\ref{sec:provider} prices the distinction at monthly frequency.

\subsection{Closest comparisons and technical antecedents}\label{app:related}

Randomization can help when actions are indivisible under dependence uncertainty (de Oliveira et al., 2026, Appendix B.3). Eichberger et al.\ (2016) study dynamic consistency and the timing of randomization. We fix one law across the branches and enforce the original approval decision. In Section~\ref{sec:program} the time at which orders close determines whether averaging the payoffs is feasible despite the common return and the seller's participation constraint.

Merton (1979, Proposition IV.7, published in 1981) already asks what happens when one timer issues several funds. In the proof the forecast component $C(t)$ is common. Investors who can undo the leverage can replace one exposure with another, and aggregate fees are invariant. The same redundancy holds here for proportional contingent payoffs. A second strategy can matter when the client needs an independently chosen interaction with existing positions. Henriksson and Merton (1981) evaluate conditional timing performance. Our first procurement test grants the manager an entire performance table. The second asks whether a lower bound on just one performance score can suffice when a custodian can inspect a different record.

Admati and Pfleiderer (1990) compare direct and indirect sales of information. Their \href{https://www.gsb.stanford.edu/faculty-research/working-papers/direct-indirect-sale-information}{working paper} considers private information and multiple assets. Garc\'ia and Vanden's \href{https://ssrn.com/abstract=1107339}{2008 manuscript}, Proposition 5 and note 16, exhibits an affine fee that implements the direct payoff for symmetric households in their economy. Garc\'ia and Vanden's equation (28) and notes 6 and 14 also relate profit shares and fixed account charges to Admati and Pfleiderer. Our model allows both pricing instruments. A common linear deduction from fund profits rescales the subscribed exposure. Charging on the client order at a nonlinear rate can also change which fund the firm chooses to sell. The gross comparison here allows joint design at zero fees. We then let firms choose between serving clients and investing for themselves, a choice also central to Garc\'ia and Vanden and to He (2016). With a known joint law a single fund can always deliver a strict gain if research has one. With only one risky direction the fund can implement every direct policy for a binary forecast. Section~\ref{sec:benchmark} gives both arguments with subscriptions chosen before the forecast.

Admati and Pfleiderer (1997) examine benchmarking, risk sharing and screening. Sotes-Paladino and Zapatero (2022) characterize optimal linear benchmarking under a preference conflict and explicitly price contractible information. Fabretti et al.\ (2014) optimize a sharing rate under uncertain return means. Our public fee can vary across states even conditional on the same forecast success. Two such charges can induce identical entry and give the client different spanning opportunities. The performance adjustment terms we use for scale come from actual filings. Our state-dependent awards and collateral commitments are hypothetical private terms.

Stremme (1999) studies the possibility of separating manager types through bonuses and outside options. He et al.\ (2025) propose a first-loss deposit and a liquidation boundary to screen managers with opportunity costs. Our comparison gives the buyer the benefit of successful selection and asks what a common return can deliver to different private books. Olszewski and P\k{e}ski (2011) study performance attainable without learning an expert's type. Deb et al.\ (2018, pp.\ 3079--3080) separate two forecasters by scaling a bet on the first prediction until a weaker type declines. In our market the size of the negative payment is limited by cash. Scaling a bet also raises the return the firm forgoes privately. Even an accurately screened forecaster can leave the buyer without a profitable trade. Bates et al.\ (2026) characterize incentive-compatible statistical licenses using e-values and derive a likelihood-ratio reward under a cap. Here both sides see the old observations before contracting. A different investment bears the payment. Its net utility determines the null boundary of the test. The critical step is to bound what a low-skill seller can deliver even when allowed to select a different contract from the high-skill seller.

Sharpe (1981), Elton and Gruber (2004) and van Binsbergen et al.\ (2008) study decentralized investments. Central coordination, managerial information and the portfolios available to the center figure prominently in this literature. The record in Blake et al.\ (2013) documents the growth of specialist mandates. Jones et al.\ (2025) compare related separate accounts and mutual funds. The object here is the number of independent returns available within a mandate. A separately managed account can act on both signals. A model portfolio delivered to a custodian may serve the same purpose if the custodian can act against existing holdings. Providers describe account customization and overlays (BlackRock, product descriptions). The ability to join historical forecasts and preapprove alternative policies is a contractual assumption.

Li (2023) implements an additively separable efficient decision by profit sharing. Berk and DeMarzo (2026, Proposition 3) link efficient capital management to informed participation, fundraising limits and performance compensation. Here information production is fixed. The seller can turn down the mandate before the next pair of signals arrives. Even when incentives are aligned, the implementable changes in positions across clients must factor through the capital committed to each independently managed return. The distinction from ordinary fund separation (Dybvig and Liu, 2018) is that the first strict gain can require as many funds as full implementation. See also Detemple and Gottardi (1998), Barry and Starks (1984), Cvitani\'c and Hugonnier (2022) and Rodr\'iguez Dom\'inguez (2026).

Blackwell (1953) compares experiments by garbling. Torgersen (1970, pp.\ 235--236) distinguishes comparisons on pairs of states and on pairs of mixtures. See also Gensbittel et al.\ (2015), Bertschinger and Rauh (2014), Wang (2024) and Chen (2026). Bertschinger et al.\ (2014) define unique information by minimizing conditional mutual information over laws with fixed pairwise margins. Proposition~\ref{prop:upper} identifies that minimum with the value of direct access. Makkeh et al.\ (2017) give the associated optimality conditions. De Oliveira et al.\ (2026) characterize the robust aggregation of experiments. Allowing arbitrary actions separately at each signal pair gives our direct benchmark. The additional restriction here connects actions \emph{across} pairs through the same fund returns. It determines how many original states must witness a profitable trade.

\section{When a payment supplies a missing trade}\label{sec:screen}

\subsection{What does a performance fee buy?}\label{sec:capital}

Could a signed fund succeed even if the client wanted no part of the forecast? A rebate can compensate the client for financing an informed trader. We derive the largest gain from this arrangement and check whether it could account for Table~\ref{tab:launch}.

\subsubsection{Selling a forecast or financing the forecaster?}

Take a finite market with zero-price trades $\mathcal L$ and strictly positive normalized state prices $q$. Before the next investment, a client with log utility and unit wealth signs a mandate. Its initial portfolio given private news $x$ is $W_x^0\in1+\mathcal L$, strictly positive. Assume
\begin{equation}\label{eq:bookpricing}
           \Pr(i,X=x)=\mu_x q_i W^0_{xi},\qquad \mu_x=\Pr(X=x)>0 .
\end{equation}
All private books then price traded risks at the same margin. This condition holds in complete markets and in the spread example. The buyer now wants a positive expected log gain for \emph{every} conditional law of the report $Y$ given $(i,X)$. Even a deliberately misleading report is admissible. This is a stronger test than varying the match at a fixed level of skill.

A risk-neutral firm knows its own experiment $P(i,y)$, with the given state marginal and any finite set of reports. It sees $Y$ alone before trading. Outside the mandate the firm can invest its own capital using its information. Compare two ways to invest one dollar. Write $\E_P U_Y=\sum_{i,y}P(i,y)U_y(i)$ and define
\begin{align}
 m_0&=\max\{\E_P U_Y:\ U_y\in1+\mathcal L,\ U_y\ge0\},\label{eq:prop}\\
 m_1&=\max\{\E_P U_Y:\ U_y=a+f_y\ge0,\ a\ge0,\ \E_q a=1,\
                                          f_y\in\mathcal L\}.\label{eq:open}
\end{align}
In the first problem capital starts in cash. In the second the firm can exchange cash once, \emph{before} seeing the report, for any asset $a$ of the same price. All subsequent trades are identical in scope. Both problems are compact in terminal payoffs since each nonnegative position costs one and $q>0$. In particular $1\le m_0\le m_1$.

The firm segregates $k>0$ per client dollar and incurs a service cost $c=\kappa k\ge0$ if hired. Here $k$ measures cash, independently of the number of funds. Unpledged wealth earns its outside return in either case. The client can use even a direct trading policy $G_{xy}=W_x^0+\ell_{xy}$ with $\ell_{xy}\in\mathcal L$. A public transfer $T_y(i)$ to the firm can depend on the report and outcome but must be common across private books. The firm receives $D_y=k+T_y\ge0$ and signs if $\E_P D_Y\ge k(m_0+\kappa)$. The client keeps $G_{xy}-T_y>0$. Only the firm's participation decision uses its actual forecasting ability. If the stand-alone opportunity is restricted further than in \eqref{eq:prop}, the proof uses its actual gross return in place of $m_0$.

\begin{theorem}[What the client finances]\label{th:opening}
Every signed mandate has protected log gain at most
\begin{equation}\label{eq:openinggain}
                   \log\left(1+k\left[1-\frac{m_0+\kappa}{m_1}\right]\right).
\end{equation}
One unlevered fund attains the bound to first order as $k\downarrow0$. A positive gain at some scale is possible exactly when $\kappa<m_1-m_0$. For each such firm a common price quote can induce strict entry while protecting the client against every other signer at a sufficiently small scale. In this implementation the client's final position is independent of the report.
\end{theorem}

\begin{proof}
For an arbitrary accepted mandate let the report minimize the client's terminal wealth separately at each $(i,x)$. By Jensen's inequality and \eqref{eq:bookpricing} the log gain is at most the log of
\[
 1+k-\sum_{i,x}q_i\mu_x\max_y\{D_y(i)-\ell_{xy}(i)\}
       \ \le\ 1+k-\E_q C,\qquad
 C(i)=\max_y\{D_y(i)-\bar\ell_y(i)\},
\]
where $\bar\ell_y=\sum_x\mu_x\ell_{xy}$. The cost $d=\E_q C$ is strictly positive since $C+\bar\ell_y\ge D_y\ge0$ and some receipt is positive. All $(C+\bar\ell_y)/d$ are nonnegative, have price one and differ only by traded payoffs. Choosing any one of them as the opening position makes the whole list feasible in \eqref{eq:open}. Thus $d m_1\ge \E_P D_Y\ge k(m_0+\kappa)$. This proves the bound, including for customized trading after the client sees the call.

Take an optimizer $a,f_y$ in \eqref{eq:open}, let $r=(m_0+\kappa)/m_1$, and set
\begin{equation}\label{eq:openimpl}
          G_{xy}=W_x^0+rk f_y,\qquad T_y=rk(a+f_y)-k.
\end{equation}
The firm breaks even and the client keeps $W_x^0+k-rk a$. A fixed subscription $e\in(0,\min_{x,i} W^0_{xi})$ to $1+rk f_y/e$ implements the gross trade. Both the fund and its value net of the transfer are positive for small $k$. By \eqref{eq:bookpricing}, the log gain is $k(1-r)+O(k^2)$.

For a common offer, post any price ratio $r_0\in(0,1)$ in place of $r$. Permit a firm to choose its opening position at signing and trade against it subject to \eqref{eq:open}. Its best expected receipt is $r_0 k m_1$. It enters exactly when $(m_0+\kappa)/m_1\le r_0$, with ties entering. The remainder in the client's expansion is uniform over all such choices because $a(i)$ and $U_y(i)$ are bounded by $1/q_i$. Every type satisfying the strict inequality in the theorem can therefore be attracted by some common quote, with strict entry and protection for the client.
\end{proof}

The firm can retain every dollar of realized trading profit. The client need only observe that profit and enforce the opening position and the collateral constraint. The client could equally sell the firm $rk a$ for $k$ and let it trade for itself against this asset. The best possible first-order surplus from an arbitrary mandate is available in this simple financing transaction. A dealer already willing to supply any such opening asset at its state price would raise the firm's outside return to $m_1$, eliminating the premium. This is an opportunity cost of the firm's capital, even when no report is disclosed to the buyer.

This test excludes a financing explanation for the one-fund purchase in Table~\ref{tab:launch}. There $H$ is a sign. Even with unrestricted endowment choice the best expected gross receipt is $1+G$, since the conditional probability of any call in any state is at most $(1+G)/2$. The firm can already earn $1+G/2$. With $K=17$ basis points, this leaves at most $.425$ basis point to cover the target cost of $.50$. The client's exposure to the call matters.

How demanding is the failure of self-financing? Group states that have identical payoffs for every traded security. These are the finest events that market prices and realized returns can distinguish.

\begin{corollary}[Which markets admit a premium?]\label{cor:open}
Suppose state probabilities equal prices. The equality $m_1=m_0$ holds for every finite experiment if and only if the marketed space $\mathcal A=\operatorname{span}\{\1,\mathcal L\}$ contains all payoffs constant within those groups. Otherwise there is a balanced binary experiment with $m_1>m_0$ arbitrarily close to an independent fair coin.
\end{corollary}

\begin{proof}
If all group claims trade, replace $a$ by its conditional mean within each group. Nonnegativity is preserved since $f_y$ is constant there. The expected receipt is unchanged because $a$ is common across reports. The new opening asset trades.

Conversely, write binary terminal positions as $a\pm b$, $b\in\mathcal L$, with $a$ their midpoint, and put $u_i=\E[Y\mid i]$. The two excess returns $m_j-1$ maximize $\E_q ub$ over
\[
 B_1=\{b\in\mathcal L:\E_q|b|\le1\},\qquad
 B_0=\{b\in\mathcal L:\exists a\in1+\mathcal L,\ a\ge|b|\},
\]
respectively for $j=1,0$. For $B_1$ one can pad $|b|$ with cash. These sets are compact and convex. A separating functional can be centered and scaled to have $\E_q u=0$ and arbitrarily small $\|u\|_\infty$, since $\E_q b=0$. Thus equality for all such experiments requires $B_0=B_1$. Normalizing any nonzero $b\in\mathcal L$ to $\E_q|b|=1$ then forces $a=|b|$, by strict positivity of prices.

It follows that $(v-\E_q v)_+\in\mathcal A$ for every $v\in\mathcal A$. Starting at $t_0=\min v$, iterate $t_{j+1}=t_j+\E_q(v-t_j)_+$. Each $(v-t_j)_+$ belongs to $\mathcal A$. For nonconstant $v$ the thresholds approach $\max v$ strictly from below, eventually isolating its top level. The indicator of that level therefore trades. Subtract a multiple of this indicator to move that level below all others and repeat to isolate each remaining level. A generic linear combination of traded securities separates all distinct groups, since there are only finitely many pairs. This proves the claim.
\end{proof}

With a bond and one risky asset, three distinct returns suffice for the premium to exist for some experiment. The option-spanning fact is familiar from Ross (1976) and Brown and Ross (1991). Here the economic restriction is that the seller can change its opening position only once. The equivalence uses the firm's informed trading opportunity on both sides of that exchange. The gain can be arbitrarily small, so a fixed positive service cost need not be covered by a weak forecast.

\subsubsection{How much performance pay is required?}

Take $q$ equal to state probabilities. Consider a market trade $H\in\mathcal L$ with no zeros. Write $s=\operatorname{sign}H$, $h=|H|$ and $S=Ys$. A binary timer of skill $g\in[0,1)$ has $\E[Y\mid i]=gs_i$. A rule filed before trading determines the portfolio and the charge. The custodian can verify the report after trading. Define
\begin{equation}\label{eq:rho}
 \rho=\frac12\sum_{y=\pm1}\max_{f\in1+\mathcal L,\ f\ge0}\E_q[ys f].
\end{equation}
The best gross expected payoff is $1+\rho g$, by summing the two conditional trading problems with their probabilities. Cash implies $\rho\ge0$, while $|s|=1$ implies $\rho\le1$. The firm cannot pledge outside income. A dollar invested in a position that pays only on correct calls attains $\rho=1$ if such a position exists for each call.

The financed return $m_1$ equals $1+g$. The opening asset $h/\E_q h$ supports the positions $(h+yH)/\E_q h$ concentrated on hits. No nonnegative unit-price portfolio for either report earns more in the corresponding term of \eqref{eq:open}. Hence Theorem~\ref{th:opening} gives the exact cost limit $\kappa<g(1-\rho)$.

For an arbitrary service cost $c$ and reserve $k\ge0$ the firm signs if
\begin{equation}\label{eq:signer}
  A+g\bar\beta\ \ge\ c+\rho gk,\qquad
  T_y(i)=t_i+\beta_i ys_i,\quad A=\E_q t,\quad \bar\beta=\E_q\beta .
\end{equation}
The inequality follows from the manager's margin alone. In particular, $A$ is the price of the charge averaged over equally likely calls. It can differ sharply from the expected payment. Since $k+t_i\ge|\beta_i|$,
\begin{equation}\label{eq:outside}
             -A\ \le\ \frac{g(1-\rho)k-c}{1+g}.
\end{equation}
Escrow finances the negative payments. An unsecured promise would change this calculation.

\begin{proposition}[A limit on the sharing rate]\label{th:escrow}
Take $k>0$ and $c=\kappa k$.
If the gross active trade is $uYH$, $u>0$, and the charge may absorb at most a fraction $\xi\in(0,1]$ of its change across calls, $0\le\beta_i\le\xi u h_i$, the exact condition at some scale becomes
\begin{equation}\label{eq:insuredslope}
                  \xi>\frac{1+\rho g+\kappa}{1+g}.
\end{equation}
Trading a straddle $h$ at its state price eliminates the protected gain even with unrestricted transfers.
\end{proposition}

\begin{proof}
For the rate restriction let $Y=-s$. Applying \eqref{eq:bookpricing} bounds the mean wealth ratio by $1-A-u\E h+\bar\beta$. To exceed one requires $\bar\beta>0$ and $A+(1/\xi-1)\bar\beta<0$. Combining $A\ge\bar\beta-k$ and \eqref{eq:signer} gives $\bar\beta<\xi k$ and $(1+g-1/\xi)\bar\beta>c+\rho gk$, which imply \eqref{eq:insuredslope}.

For sufficiency choose
\begin{equation}\label{eq:shortvol}
   \xi u\E h=\frac{(1+\rho g)k+c}{1+g},\qquad
   G_{xy}=W^0_x+u yH,\qquad T_y=-k+\xi u(h+yH).
\end{equation}
The firm breaks even. For every call the client's wealth is at least $W_x^0+k-u h$, with equality for an incorrect call. For small $k$ both the gross trade and the transfer fit a funded sleeve of fixed size below $\min_{x,i}W^0_{xi}$. Taylor expansion gives worst log gain $k-u\E h+O(k^2)$. This is positive under \eqref{eq:insuredslope}. At $\xi=1$ it reaches the first-order bound. Finally, $(h+yH)/\E h$ is a nonnegative unit-price portfolio concentrated on hits when $h$ trades. This gives $\rho=1$.
\end{proof}

At full sensitivity the client keeps exactly $k-u|H|$ on top of the initial book. The fund trades on the call, yet the client's net position is a short straddle. The manager acquires a claim paying only on correct calls. A client willing to write that same option privately at the same premium can replicate the transaction. The contract finances the informed party. Observing a profitable manager and a satisfied client would be insufficient to infer that the client traded on the forecast.

For example, let the sign and magnitude of the market move be independent, with a fair sign and nonconstant magnitude. Let a symmetric spread trade independently. In the absence of options a nonnegative market position can have slope at most $1/\max h$ in either direction, since a spread position cannot raise wealth in both spread extremes. Thus $\rho=\E h/\max h$. With $H$ uniform on $\{-2,-1,1,2\}$ the cost limit is $g/4$. Adding the straddle leaves $1+xbR$ optimal for the client and changes the firm's alternative. Even an ask above the state price can matter. An ask $(1+\phi)\E h$ lets the firm earn $(1+g)/(1+\phi)$ on its own. The proof of \eqref{eq:outside} then rules out a protected gain whenever $\kappa\ge (1+g)\phi/(1+\phi)$. This is a sufficient exclusion at that quote.

The rate is measured against the variation in dollars in the actual sleeve. In \eqref{eq:shortvol} the award above the refund is $2\xi$ times positive trading profits. A rate quoted on a larger reference portfolio would be a different restriction. The cash also has to be available at inception. An adjustment that merely reduces a positive management charge can screen sellers but cannot by itself make an unprofitable gross rule profitable.

\subsection{What a payment can span}

Here we impose the entire state-by-state skill table and allow an unrestricted payment change to value a missing trading right. Return to the market and spread in Section~\ref{sec:six}. The firm can take $1+YH$ on its own, so $\rho=1$. A contract immune to forecast quality is now impossible. We compare two ways to make the mandate valuable at a specified quality. One grants access to the interaction $HR$. The other varies the payment for a hit across spread outcomes. The comparison will give the minimum accuracy the buyer must verify, net of what the seller charges.

\Needspace{4\baselineskip}
\subsection{Pricing two contracts with the same seller incentives}

Allow the probability of the middle spread to be $p\in(0,1)$, with $t=1-p$ divided equally between the two tails. The market sign remains independent and fair. The firm can pledge up to $K$ per dollar of the whole account. Use $g$ for the skill to be guaranteed and write
\[
       a=\frac{c}{1+g},\quad
       z=\min\left\{\frac{(1-a)g}{2-p},\,\frac{K+a}{t}\right\},
       \qquad m=1-a-pz,\quad \pi=\frac{p(1+g)}2.
\]
To isolate the range in which even direct execution fails without a hedge, take $0<g\le tb/(1+pb)$ and $0<a<1/10$. The original example has $p=1/3$ and this bound equals $g_2$.

\begin{theorem}[The price of a refundable mandate]\label{th:refund}
Require the seller to receive at least its reservation payoff at skill $g$. Maximize the client's guaranteed log gain conditional on hiring over every direct trading policy and every charge in \eqref{eq:signer}, without access to a matched history.
\begin{enumerate}[leftmargin=1.6em,itemsep=1pt]
\item With $HR$ the optimum is $J_D(g,a)=d(g)+\log(1-a)$. Two unlevered portfolios attain it.
\item With only $H,R$ the optimum is
\begin{equation}\label{eq:refund}
        J_F(g,a)=(1-\pi)\log m+\pi\log(m+2z).
\end{equation}
One unlevered fund with a common subscription attains it. A charge based only on success or failure cannot give a positive guarantee in this market.
\end{enumerate}
In either case the attaining contract gives the seller an expected excess payoff of $(1+g')a-c'$ at \emph{every} skill $g'$ and service cost $c'$. Both guarantees increase in true skill when the chosen rule is held fixed.
\end{theorem}

The seller faces exactly the same entry incentives in the two arrangements. Let $S=YH$. The first pays $T=a(1+S)$ without collateral. The gross portfolios are $(1-a)W_x^0(1+gS)+T$, each of price one. The investor purchases the appropriate one in full.

For the second put $k=\max(0,tz-a)$, $\beta_1=k+a+pz$ and $\beta_0=k+a-tz$. The gross payoff and the payment are
\begin{equation}\label{eq:contract}
        G_{xy}=1+mbxR+\beta_1 S,\qquad
        T=-k+\beta_{|R|}(1+S).
\end{equation}
The investor subscribes one half of wealth to $1+2\beta_1 S$ and retains $1/2+mbxR$. Since $g\le tb/(1+pb)$, $z\le b/2$ and $\beta_1\le a+z<1/2$. Even the sleeve net of the transfer stays positive. Across both tails the entire change in the market position goes to the manager. At the middle spread, both private books are worth one and the client keeps a position. Indeed
\[
             \frac{G_{xy}-T}{W^0_x}
                 = m+2z\,\mathbf 1_{\{R=0,\ S=1\}} .
\]
The buyer earns the same gain under every possible match. The fee creates a nontraded claim on the conjunction of a correct forecast and a flat spread. A sponsor that rules out this contingency cannot count the value in \eqref{eq:refund}.

Appendix~\ref{app:cap} proves optimality using one adverse match that supports every direct portfolio and every possible public charge at the stated price. At unconstrained capital the gain simplifies to
\[
     J_F=\log(1-a)+D_{\rm KL}\!\left(\operatorname{Bern}(\pi)
                          \,\|\,\operatorname{Bern}(p/2)\right).
\]
The first term is common to both technologies. The second is the value of the event on which the client retains market exposure. With small $g$ it is a fraction $p/(2-p)$ of $d(g)$.

At $p=1/3$, $b=.25$, $g=.05$ and a service cost of one basis point, the hedge permits $11.553$ log basis points per decision. The refundable contract reaches $1.515$ and requires a reserve of $1.9903\%$ of the mandate to attain it. The firm receives $4.0091\%$ on a tail hit and pays $1.9903\%$ otherwise. Its expected receipt is $10.95$ basis points, of which $9.95$ compensate the private use of the reserve. A positive net gain requires a pledge above $41.89$ basis points up to rounding. One log basis point requires $107.02$. The payment to the manager and the gain to the client measure different quantities.

A cheaper instrument would defeat this arrangement. With a traded $H\mathbf1_{\{R=0\}}$, one portfolio can deliver $(1-a)(W_x^0+gS\mathbf1_{\{R=0\}})$ net of the success charge by adding that charge to the gross plan. Its gain is $\log(1-a)+p d(g)$, about $1.70$ log basis points more than the best refund at the stated parameters. This gives the sponsor an explicit price at which to stop designing the payment and buy the trade.

\subsection{Cost dispersion and the chance of approval}

In this subsection $G$ denotes the target skill. The target has cost $c_H>0$. All skills in $[0,1)$ and costs in $[c_L,c_H]$ are possible. Fix $a=c_H/(1+G)$. A buyer sees $N\ge1$ independent historical market outcomes and calls from the same experiment. These are the manager's own records. The buyer can use public randomization, decline or offer a menu of mandates. The seller knows its type, sees the offer, and chooses the most profitable mandate if the surplus is nonnegative. Ties at entry favor hiring. Signing commits both sides for the next decision. There are no paid rejections or stakes placed on historical observations before they are drawn.

As in Proposition~\ref{prop:power}, require at every type and match that the probability of hiring with a population gain below $v>0$ be at most $\alpha\in(0,1)$. Write $J$ for the applicable function in Theorem~\ref{th:refund}. For $J_F$ fix $K$ and require $G\le tb/(1+pb)$. Let $0<a<1/10$, $0<v<J(G,a)$ and solve
\begin{equation}\label{eq:eta}
                      J(\eta,a)=v,\qquad 0<\eta<G .
\end{equation}
The root is unique. In \eqref{eq:refund}, maximizing over the feasible $z$ gives a strictly increasing function of skill, since every positive exposure has strictly increasing value.

\begin{theorem}[What an acceptance reveals]\label{th:power}
Let $\Delta=c_H-c_L$. The largest probability of hiring the target manager among all safe menus is
\begin{equation}\label{eq:power}
 \begin{cases}
      1, & \Delta\le a(G-\eta),\\
      \Pr_G\{\text{upper-tail test passes}\}, & \Delta>a(G-\eta).
 \end{cases}
\end{equation}
The test counts hits in $N$ calls and randomizes at the boundary to have size $\alpha$ at success probability $(1+\eta)/2$. One offer attains each bound, with the number of portfolios in Theorem~\ref{th:refund}. With $HR$ this bound also holds for the target law of Proposition~\ref{prop:power} if the buyer observes all historical private positions.
\end{theorem}

\begin{proof}
Use the attaining plan at $(\eta,a)$, which has seller surplus $(1+g)a-c$ at any $(g,c)$. The client meets the target exactly when $g\ge\eta$, under every match. In the first region even the cheapest firm below $\eta$ declines. In the second region offer the contract only after a passing test. The lower tail of skill has passing probability at most $\alpha$, proving safety.

For the converse, take any offer selected by the target, conditional on the entire record and the buyer's random seed. Write $r=k+A-\bar\beta\ge0$ for the mean balance left to the firm on a miss. Expected receipts net of the capital opportunity at skill $g$ are $(1+g)A-gr$. Hence
\[
 A\ge a+\frac{G}{1+G}r,\qquad
 (1+g)A-gr\ \ge\ (1+g)a+\frac{G-g}{1+G}r\quad(g<G).
\]
If $\Delta>a(G-\eta)$, a firm costing $c_L$ and of skill $g$ just below $\eta$ strictly wants to enter on every such history. Its own best choice, possibly a different contract, yields at least $(1+g)a$ before service cost. Apply Theorem~\ref{th:refund} at skill $g$ with reservation cost $(1+g)a$. The \emph{same} adverse law for every offer bounds the value by $J(g,a)<v$. All histories on which the target signs therefore induce a false approval under this law.

The record has finite support. Let $g$ approach $\eta$ from below. The probability of the target's hiring event under the boundary experiment is at most $\alpha$. The likelihood ratio for $G$ depends only on the number of hits, giving \eqref{eq:power} by the Neyman--Pearson lemma. With $HR$ the adverse law makes the call and private position conditionally independent, as at the target benchmark. Including the position does not alter this likelihood ratio.
\end{proof}

\begin{table}[htbp]\centering
\caption{Implementing the same approval standard. The target has $52.5\%$ accuracy and a one-basis-point service cost. Failure tolerance is $5\%$. The last two columns apply above the cost dispersion in column four. Below it no observations are needed.}\label{tab:powerplus}
\small
\begin{tabular}{lrrrrr}
\toprule
Trading or reserve & $v$ (log bp) & $\eta$ & $\Delta/c_H$ limit & $N=1{,}191$ & $N$ for $80\%$\\
\midrule
$HR$ & 5 & .03450 & 1.476\% & 13.35\% & 25,689\\
$HR$ & 1 & .01976 & 2.880\% & 27.39\% & 6,754\\
Refund, $K=.020$ & 1 & .04444 & .529\% & 7.31\% & 199,871\\
Refund, $K=.015$ & 1 & .04503 & .473\% & 7.03\% & 249,732\\
\bottomrule
\end{tabular}
\end{table}

At five log basis points the switch in Table~\ref{tab:powerplus} occurs at a cost difference of roughly \$148 per \$100 million. For a one-log-basis-point requirement, a two percent relative dispersion permits immediate entry with the hedge, while a two percent reserve without the hedge leaves the buyer dependent on a long record. These are independent observations from a maintained distribution. The table describes how demanding a statistical guarantee would be for a short-lived product.

The discontinuity comes from requiring safety separately for every possible cost and match. It is sensitive to the timing and the opportunity to decline. A fixed cash fee cannot separate skill because a less skilled seller forgoes less private trading profit. Conversely, a verifiable common expense can help. If every hired firm must spend a further $w$ on an outside service, replace both costs by $c_j+w$ in the theorem. The dispersion in dollars stays fixed, but $a$ rises and so does $\eta$. With the hedge, a two percent dispersion and the five-point target, $w=2.5$ basis points raises the lowest entering skill to $.044$ and guarantees $6.35$ log basis points there. This outlay changes the conclusion despite using up surplus. A payment returned to the buyer belongs in $T$ and has no such effect. A public payment for declining that is the same across all offers also raises the reservation cost. It has to be financed on the rejection branch.

The target just breaks even on the displayed contract. Away from the boundary, a small premium ensures strict entry with arbitrarily close performance, adjusting the test to the new break-even skill. An uninformed firm facing a different cost of producing a spurious record, or committing to a series of future tests before seeing the archive, faces a different participation decision. The theorem treats the old file as already available and charges against a single new decision.

\section{Pricing a public payment against every gross portfolio}\label{app:cap}

\Needspace{5\baselineskip}
\subsection{How large a payment can matter?}\label{sec:limits}

A payment can itself supply a missing trade. Appendix~\ref{sec:screen} solves for its value in the six states when the firm has the broader private license and no cap on payment changes. Two fees give the firm identical incentives at every skill. A payment for a correct forecast alone cannot rescue the market without $HR$. Redistributing that payment across spread outcomes lets one fund reach the best guarantee available even under direct trading. At $52.5\%$ accuracy and a one-basis-point service cost the client gets $1.515$ log basis points, against $11.553$ with the hedge. The first contract requires nearly two percent of the account as collateral. The second uses none.

The size of the payment therefore matters. A small adjustment to a base fee may signal confidence and still be too small to change the buyer's portfolio. We derive a bound that permits the buyer to redesign every trade, including how it uses its private information.

Use the finite market of Appendix~\ref{sec:capital}. Here the manager's state-by-state sign accuracy $(1+g)/2$ is given. The client knows the separate records and cannot buy a match. Let $D$ bound the half difference of the two charges in each state. The level may vary freely across states subject to collateral and participation. To start, higher pay follows a hit, $0\le\beta_i\le D$. Write
\[
 z_{xi}=\E[S\mid x,i],\qquad w_i=\sum_x\mu_x z_{xi},\qquad
 \lambda=\frac{g(1-\rho)}{1+\rho g}.
\]
The report table fixes $\sum_x\mu_x W^0_{xi}z_{xi}=g$. By contrast, $w_i$ weights positions by marginal utility, which cancels the initial wealth in the conditional frequencies. This difference determines the cost of paying on hits.

Let $\mathcal N$ be the set of tables $|z_{xi}|\le1$ satisfying the report table and
\begin{equation}\label{eq:neutral}
       \E_q[s z_x f]=0\qquad\text{for every }f\in\mathcal L
                            \text{ and every }x .
\end{equation}
These matches leave no profitable direct trade at the initial book. If $\mathcal N$ is empty, separation gives a profitable gross rule already. If it is nonempty, define
\[
               M_\rho=\min_{z\in\mathcal N}\E_q(\lambda-w)_+ .
\]

\begin{theorem}[The value of changing the charge]\label{th:budget}
If $\mathcal N$ is nonempty, every signed mandate with an increasing charge, including one with full direct execution, has guaranteed log gain at most
\begin{equation}\label{eq:bud}
                      D M_\rho-\frac{c}{1+\rho g}.
\end{equation}
For $c=\chi D$ with $0\le\chi<(1+\rho g)M_\rho$ this bound is attainable to first order as $D\downarrow0$. One portfolio per client message and cash collateral of order $D$ suffice. If even the direction of the fee change is unrestricted, $|\beta_i|\le D$, an upper bound follows by replacing $M_\rho$ with
\[
      M_\rho^{\pm}=\min_{z\in\mathcal N}
            \E_q\left[(\lambda-w)_++\left(w-\frac{g(1+\rho)}{1+\rho g}\right)_+\right].
\]
\end{theorem}

\begin{proof}
At $W^0$, every gross trade has derivative zero under any law in $\mathcal N$. The transfer costs $A+\E_q w\beta$ at that tangent. Using $k\ge\E_q|\beta|-A$ in \eqref{eq:signer} gives
\[
    (1+\rho g)A\ge c-g\E_q\beta+\rho g\E_q|\beta|.
\]
Maximizing the resulting bound on the gain over each admissible $\beta_i$ and then minimizing over neutral laws gives both upper bounds by concavity.

For attainment, let $\mathcal Z$ contain all admissible tables before imposing \eqref{eq:neutral}. Consider a gross increment $D Y f_x$ and let $\beta=Dv$ with $0\le v_i\le1$. Linear programming duality gives
\begin{equation}\label{eq:feeprimal}
 \max_{f_x\in\mathcal L,\,0\le v\le1}\min_{z\in\mathcal Z}
      \E_q\left[\sum_x\mu_x s z_x f_x+(\lambda-w)v\right]=M_\rho .
\end{equation}
Indeed the inner minimum needs only the vertices of the compact polytope. Dual weights on these vertices sum to one. Their average must satisfy \eqref{eq:neutral} because the trades are unrestricted, and maximizing over the $v_i$ gives the positive part. Both programs attain finite optima.

At an optimum set
\[
         k=D\frac{(1+g)\E_q v-\chi}{1+\rho g},\qquad
         T=-k+Dv(1+S).
\]
This collateral is positive because evaluating \eqref{eq:feeprimal} at any neutral table gives $M_\rho\le (1+\lambda)\E_q v$. The firm breaks even. For small $D$ each gross portfolio $W_x^0+D Y f_x$ and its after-fee wealth are positive. The uniform log remainder is $O(D^2)$ on this finite space. Substituting the transfer into the tangent and using \eqref{eq:feeprimal} gives \eqref{eq:bud} to first order.
\end{proof}

There are two opposing effects of expanding the asset menu. Holding the manager's alternative fixed, the client can do weakly better, since fewer matches satisfy \eqref{eq:neutral}. Letting the manager trade the new asset on its own account also raises $\rho$, lowering $\lambda$. The charge must now compete with a better use of the seller's capital. The two effects are separately measurable. Section~\ref{sec:application} compares the two effects on the same observations.

\subsection{Proofs of the price bounds}

\begin{proof}[Proof of Theorem~\ref{th:refund}]
Write $r_-=k+A-\bar\beta\ge0$. Participation at $g$ gives
\begin{equation}\label{eq:res}
                   A\ge a+\frac{g}{1+g}r_- .
\end{equation}
With the hedge, use conditional independence of the two signals given the state. Their unconditional joint distribution is uniform. The log-optimal unit-price benchmark with both signals in a complete market is $W_x^0(1+gS)$. Under this law the mean ratio of the client's net payoff to this benchmark is $1-A$. Jensen's inequality gives $d(g)+\log(1-A)$, and the grossed-up portfolios in the text reach the bound.

For the original assets, first maximize the right side of \eqref{eq:refund} over the proposed designs. Differentiation with respect to $z$ gives a derivative of sign $(1-a)g-(2-p)z$. Nonnegative awards require $tz\le K+a$. Thus the stated $z$ maximizes the expression. The two transfers in the text have mean account balance zero on misses and $2(k+a)$ on hits, where the first uses $k=0$. The participation and utility claims follow directly.

To bound all other contracts fix the attaining wealth $W^*$ from \eqref{eq:contract}. Define
\[
 j=\frac12\left[(1+g)\frac{m}{m+2z}-(1-g)\right],\qquad
 w=-pj/t,\qquad \ell=(g-w)/b.
\]
At $z=0$, $j=g$. At the unconstrained maximum $j=tg/(2-p)$, and $j$ decreases in $z$. Use
\[
              \E[Y\mid x,H,R]=H\{g+(x-bR)\ell R\}.
\]
In the tails the score is $w+x\ell R$. Since $\ell\le g/(tb)$ and $|w|\le pg/t$, the assumed skill bound ensures feasibility. All report margins are preserved. At $W^*$ the derivatives for $H$ and $YR$ vanish by symmetry in $H$, and that for $R$ by symmetry between the tails after cancellation of $W_x^0$. For $YH$ at each $x$ the derivative is proportional to $tw+pj=0$. These four directions span all gross changes of price zero across the two calls for each $x$. It remains to price the transfer.

Multiply the derivative price $\E[T/W^*]$ by $m$. Relative to the product of the state prices and a fair call, the four resulting densities are
\[
\begin{array}{c|cc}
          &\text{hit}&\text{miss}\\ \hline
 |R|=1    & 1-pj/t &1+pj/t\\
 R=0      & 1-g+2j &1-g .
\end{array}
\]
They apply separately at either sign of $H$ and in either tail, so the bound permits nonsymmetric charges. The minimum hit price is $v_+=1-pj/t$ by $j\ge tg/(2-p)$. The minimum miss price is $1-g$. The price of cash is $\bar v=1-p(g-j)$. Since $k+T$ is nonnegative and has mean $2(k+A)-r_-$ on hits and $r_-$ on misses, \eqref{eq:res} implies
\begin{align*}
 m\,\E[T/W^*]
 &\ge (k+A-r_-/2)v_+ +(1-g)r_-/2-k\bar v\\
 &\ge a v_++k(v_+-\bar v)
            +\frac{r_-}{2}(1-g)\left(1-\frac{v_+}{1+g}\right).
\end{align*}
The coefficient of $r_-$ is nonnegative. The coefficient $v_+-\bar v=p\{g-(1+1/t)j\}$ is nonpositive. If strictly negative the cap binds and the attaining design sets $k=K$, allocating all hit payments to the tails. Otherwise all hits have identical price and the choice of $k$ is immaterial subject to feasibility. The proposed payment attains the lower bound. By concavity of log, no other gross strategy and payment can improve under this one law.

Finally set $z=0$ in the supporting law. At $W^0$ it prices all gross changes at zero and prices any transfer depending only on $S$ at $A$, since $tw+pg=0$. By \eqref{eq:res} this cannot yield a positive gain. The entropy formula follows by substituting the unconstrained optimum, for which $(m+2z)/(1-a)=1+g$ and $m/(1-a)=(1-\pi)/(1-p/2)$.
\end{proof}

\subsection{Which fees can be assessed per dollar subscribed?}

The acceptance comparison concerns a charge on an initial account independent of the later private order. In \eqref{eq:contract} the subscribed fraction is constant, so the charge can also be assessed on each subscribed dollar by rescaling. The two direct funds also take a fixed total dollar. For one fund, suppose instead that revenue is $a_x T_y(i)$ with unequal orders and the seller must accept just above a given interior cutoff and reject just below it for every match. Costs and alternative returns can depend on the order and state separately from the call. At the cutoff, by continuity, profits must vanish under every match. Perturb the $2$-by-$2$ table of messages in any state, adding mass on the diagonal and subtracting it off the diagonal. The effect is proportional to $(a_+-a_-)(T_+(i)-T_-(i))$. Hence the charge cannot vary with the call. With a fixed service cost and a weakly increasing outside return it cannot induce strict selection of higher skills. A seller that observes orders and revises its trading rule would be providing a different service.

\section{Sensitivity to the performance of the actual sleeve}\label{app:rate}

A contract may face a bound on its variation \emph{relative to} a gross trade instead of a fixed dollar budget. Use the environment of Theorem~\ref{th:budget} with $W^0_x=1+xbR$, equally likely $x=\pm1$, $|bR|<1$. The gross active trade is $uYH$ for all investors, in addition to any personal position chosen before $Y$. Suppose $0\le\beta_i\le\xi u h_i$, $0<\xi\le1$. Here accuracy is given, so the buyer guards against every match, a weaker requirement than in Proposition~\ref{th:escrow}. Write $d_i=|bR_i|$ and
\[
 l_i=\begin{cases}(g-d_i)/(1-d_i),&g\ge d_i,\\
                   (g-d_i)/(1+d_i),&g<d_i .\end{cases}
 \quad L=\E_q[h l],\qquad B=\E_q[h(\lambda-l)_+].
\]
The minimum feasible $w_i$ is $l_i$. To see this, move probability of a hit toward the higher initial wealth until that message always succeeds or the other always fails. The two cases give the two denominators. Since $u h_i-\beta_i\ge0$, minimizing separately in every state gives the exact least favorable derivative. By the participation calculation in Theorem~\ref{th:budget}, log value is bounded by
\[
                     u(L+\xi B)-c/(1+\rho g).
\]
For $L\le0$ a strict gain at sufficiently small positive costs is possible exactly when $L+\xi B>0$. Use $\beta=\xi u h\mathbf1_{\{l<\lambda\}}$, $T=-k+\beta(1+S)$ and $k=((1+g)\E_q\beta-c)/(1+\rho g)$. Choose $c/u>0$ sufficiently small, then $u$ small. The tangent is strictly positive uniformly and wealth remains positive. At $L>0$ the gross market position already works. The test holds the gross trading rule fixed.

In the six states with $p=1/3$, $b=.25$, $g=.05$, $\rho=1$, one obtains $L=.05/3-2(.16)/3$ and $B=2(.16)/3$. The investor needs a sensitivity strictly above $84.375\%$ to get even a positive net gain at some service cost. In contrast, if the distribution of the private tilt puts more mass near zero, the required rate can be lower. In the absence of a middle state, $g\le |bR|$ everywhere implies $L+B\le0$ at $\rho=1$.

If a manager can flip or discard the registered call, replace $B$ in the construction by
\[
 B_0=\max_{0\le v\le h,\,\E_q[sv]=0}\E_q[(\lambda-l)v].
\]
With $\beta=\xi u v$, a constant report earns only $A$, a flipped call earns $A-g\bar\beta$, and the call earns $A+g\bar\beta$. These are all deterministic transformations of a binary input, so randomizing cannot improve. The balanced design gives a sufficient condition. The unconstrained rate test remains a necessary one for a mandate that implements the given call truthfully. In the data we sort the two signs separately by $\lambda-l$, retain equal total weight, and maximize at a breakpoint of the resulting piecewise linear objective.

\subsection{Computing the fee bounds}\label{app:computefee}

For each spread put $d=bR$ with its sign retained. Write $z_{xi}=g+(x-d_i)u_i$. At each observation the allowed range of $u_i$ is the intersection of the two intervals given by $|g+(x-d_i)u_i|\le1$. With asset matrix $F$ the two neutral conditions are
\[
 F^\top(s\odot u)=0,\qquad
 F^\top(s\odot d\odot u)=g F^\top s .
\]
Minimize the sample mean of nonnegative slacks above $\lambda-g+d_i u_i$ for increasing payments. For unrestricted payments the same slack must also exceed $g-d_i u_i-g(1+\rho)/(1+\rho g)$. The two expressions cannot both be positive. For the private opportunity, maximize the signed moment separately for each report subject to $1+F\theta\ge0$. The two signs need not produce opposite asset positions. Columns are centered under the empirical weights.

For Table~\ref{tab:costgrid}, the dual multipliers supply the fee variation and the two portfolios in \eqref{eq:feeprimal}. We evaluate the minimum at each of the two endpoints of every observation's feasible interval, checking the support calculation as well as the \emph{exact} log gain at the chosen scale. The adverse endpoint can switch with the scale. In the 42 two-asset and eleven-asset cases with neutral laws, including the outside digital opportunity, the largest absolute disagreement in the normalized first-order objectives was below $5\cdot 10^{-12}$. Each call is registered mechanically. Some dollar-optimal payments would require a different design if the firm could substitute a constant report.

\begin{table}[htbp]\centering
\caption{A common service cost across the 42 initial positions. The first row counts strictly positive exact guarantees for the constructed two-asset strategies. The other rows count how many of those positions have nonpositive upper bounds with broader access for both parties. Both fee signs are allowed for the upper bounds.}\label{tab:costgrid}
\small
\begin{tabular}{lrrrrrrrrrr}
\toprule
Cost in $.001$ bp &1&2&3&4&5&6&7&8&9&10\\
\midrule
Two assets, feasible&42&42&42&42&42&40&31&16&11&4\\
Eleven, ruled out&0&0&0&0&0&2&5&2&4&2\\
Plus straddle, ruled out&5&30&38&38&38&36&27&12&7&2\\
\bottomrule
\end{tabular}
\end{table}

With common access, the critical sensitivities for the HiTec minus Utils market sleeve lie between $42.1828\%$ and $42.1847\%$ using $B$ and $B_0$ respectively. With an outside sign trade the corresponding interval is $74.9031\%$ to $74.9073\%$. In contrast, protection against \emph{any} calls under \eqref{eq:insuredslope} requires more than $98.83\%$ at zero service cost for the common-access pair. With $u=(.002/12)/\max h$ and service cost set at half of $u\E h\,g(1-\rho)$, the actual protected gain of \eqref{eq:shortvol} at full sensitivity is only $.000958$ log basis point. Adding a fairly priced straddle eliminates that guarantee. This calculation retains the client's entire liability on the option it writes.
\subsection{What changes if the manager invests the reserve?}

Permit an independent proprietary account of price $k$ to fund the payment. If it must be nonnegative before the transfer, its expected payoff is at most $k(1+\rho g)$. Participation then implies $A+g\bar\beta\ge c$. For every neutral law the upper bound on gain becomes
\[
                D\E_q|g-w|-c
\]
even for either sign of the payment change. In the spread calibration $w=g-bR u$. The absolute value of $u$ is at most one because it is half the difference between two conditional means of signs. Thus the looser bound $D\E_q|bR|-c$ requires no optimization over the neutral laws.

Even if only the \emph{combined} seller account must stay nonnegative, the direct upper bounds in Theorems~\ref{th:opening}, \ref{th:refund} and \ref{th:power} without rate or swing restrictions survive. For an investment $P_y$ of price $k$, replace $T_y$ by $T_y+P_y-k$ and $G_{xy}$ by $G_{xy}+P_y-k$. This keeps the client's net payoff, the seller's receipts and the price of the gross portfolio unchanged. The proofs use positivity only for final client wealth and for the seller's combined account. The adjustment can change the range of the transfer, so the same reduction would not justify a cap on the original fee.

\subsection{Rolling assessments on an arbitrary common trade}\label{app:roll}

Take $G_{xy}=B_x+y f$, with $f\in\mathcal L$ and personal book $B_x$ of price one, and assess the change in pay on this common active return. For a higher gross return the fee can only rise. Holding everything else fixed, the difference in cumulative investment performance in a window covering date $i$ is $2 f_i C_{ij}$, where $C_{ij}$ is the product of the other 35 monthly gross returns for assessment $j$. Clipping cannot increase the difference and rounding the two versions of fund performance adds at most $.0001$ to it. The benchmark term is identical. Thus $\beta_i$ has the sign of $v_i=s_i f_i$ or is zero, and
\[
      |\beta_i|\le \xi_i |v_i|+\varepsilon,\qquad
      \xi_i=\frac{.02}{12}\sum_{j=1}^{36} C_{ij},\qquad
      \varepsilon=\frac{.02}{12}\frac{36\cdot.0001}{2}=.000003.
\]
The largest $C_{ij}$ is $3.34685$ up to rounding across all 1,169 complete windows and all possible omissions. Thus even the uniform bound on $\xi_i$ is below $.201$. With no benchmark clipping, three years of payments against a one-percentage-point change with all $C_{ij}=1$ total six basis points, giving a useful units check.

Let $l_i$ and $u_i$ be the two endpoints for $w_i$, found from the same two conditional probability boxes as before. Put
\[
 P_i=(\lambda-l_i)_+,\quad
 Q_i=\left(u_i-\frac{g(1+\rho)}{1+\rho g}\right)_+,\qquad
 I_i=[l_i+\xi_i P_i,\ u_i-\xi_i Q_i].
\]
The interval contains $g$. At $v_i\ge0$ evaluate the derivative at $w_i=l_i$ and bound the fee contribution by $(\xi_i|v_i|+\varepsilon)P_i$ using Theorem~\ref{th:budget}. At $v_i<0$ use $w_i=u_i$ and $Q_i$. Summing, the gain cannot exceed
\[
    \E_q\min_{a\in I_i}(a v_i)
                +\varepsilon\,\E_q\max(P_i,Q_i)-\frac{c}{1+\rho g}.
\]
If the box admits $a_i\in I_i$ with $F^\top(s\odot a)=0$, the first term is nonpositive for every common trade. The service cost sufficient to offset the rounding allowance is below $.000654$ basis point in all 42 cases under either asset list. The bound for the simple sleeve $f=uH$ needs only the lower endpoints. At $.001$ basis point that sleeve fails in 41 cases with the dated multipliers and 37 with the uniform bound. For the remaining cases the bound is inconclusive.

Realized compounding factors give a separate upper bound for each dated state. The calculation holds account size and other returns fixed and allows no feedback from redemptions.

\section{The value of matching a forecast to a book}\label{sec:book}

The fee calculations in Appendix~\ref{sec:limits} use an entire performance table. We now drop it. We return to gross portfolio values and ask what an institution could accomplish with a floor on one market timing score. Does the institution need the missing performance table, a better hedge, or the right to match records? We separate the three purchases. The key statistic will be the contribution of a benchmark interaction in just one of two private positions.

\subsection{A performance floor}

Let the common zero-cost trade space be $\mathcal L$, priced by $q>0$. The initial book $W_x^0$ is optimal in $\1+\mathcal L$ given $x$. Keep the probabilities of $(i,X)$ fixed. Replace the manager table by a binary report and the single restriction
\begin{equation}\label{eq:floor}
                 \E_P[Y H_i]\ge\gamma>0,\qquad Y\in\{-1,1\}.
\end{equation}
Here $H$ is a return or a direction indicator. With a sign it is enough to know that accuracy exceeds or equals $(1+\gamma)/2$. With an excess return the score is in dollars per unit exposure and weights large moves more. We assume feasibility. This ambiguity set allows bias and arbitrary performance differences across states. Once the record is specified the investor and manager have the same assets.

\begin{lemma}[The trade implied by a performance claim]\label{lem:pooled}
Write $R^u_{xi}=1/U'(W^0_{xi})$. With signed subscriptions the exact first-dollar cutoff is
\begin{equation}\label{eq:pooledcut}
 V_k>0\quad\Longleftrightarrow\quad \gamma>\Gamma_k,\qquad
 \Gamma_k=\min_{\substack{D_{x\cdot}\in\mathcal L\\\rank D\le k}}
       \sum_{i,x}p_iw_{ix}\left|H_i-D_{xi}/R^u_{xi}\right|.
\end{equation}
Dropping the rank constraint gives the direct cutoff $\Gamma_D$.
\end{lemma}
\begin{proof}
The half difference of the two terminal portfolios has the stated rank and row constraints. Conversely any such matrix can be used in a small trade by factoring it and scaling each fund's directions to keep its two payoffs positive. The change in the average book has zero derivative. Put $z_{xi}=\E[Y\mid x,i]$. The worst derivative of the half difference is the minimum of $\E[zD/R^u]$ with $|z|\le1$ and $\E[zH]\ge\gamma$. Its linear program dual is
\[
            \max_{\lambda\ge0}\{\lambda\gamma-\E|D/R^u-\lambda H|\}.
\]
Strict profit requires $\lambda>0$. Rescale $D$ by $1/\lambda$. A minimizing matrix exists since the feasible set is closed and the positive weights make sublevel sets bounded. A positive worst derivative gives a gain by taking a sufficiently small trade. The tangent inequality gives the converse.
\end{proof}

The weight in this approximation is economic. With log utility and $q=p$, if $W^0_{xi}=w_{ix}/\mu_x$, the objective is $\sum_{i,x}p_i\mu_x|W^0_{xi}H_i-D_{xi}|$. The trade to approximate is the manager's benchmark multiplied by each account's existing payoff. A costless relabeling of fund shares cannot improve the approximation.

\subsection{One additional asset and one question}

Use log utility, $p=q$, and two centered returns $H,R\in\mathcal L$ with $\E HR=0$ and $\nu=\E H^2>0$. Let $X=\pm1$ with
\[
 \Pr(X=x\mid i)=(1+xbR_i)/2,\qquad W_x^0=1+xbR,\qquad b\|R\|_\infty<1,\quad b>0.
\]
These books are optimal even in the complete market, so the outside option will not change when new trades become available. Think of $H$ as the market and $R$ as a market-neutral industry spread. A manager able to time the market wants to buy $H$ for both accounts and take opposite positions in $HR$. Define
\begin{align}
 e(\mathcal L)&=\min_{\ell\in\mathcal L}\E|HR-\ell|,\label{eq:tracking}\\
 m(b)&=\tfrac12\min_{\epsilon=\pm1,\ |t|\le1}
             \E |H|\,|1-\epsilon bR-t(1+\epsilon bR)| .\label{eq:median}
\end{align}
The first quantity is an attainable tracking error. The second depends only on the private books and the benchmark.

\begin{theorem}[When a hedge and a matched record are complements]\label{th:joint}
The direct cutoff is $b e(\mathcal L)$. Every single fund has cutoff at least $m(b)$, with equality when $HR$ trades. If
\begin{equation}\label{eq:strip}
               b e(\mathcal L')<\gamma\le
                 \min\{b e(\mathcal L),m(b)\},\qquad\mathcal L\subset\mathcal L',
\end{equation}
the following procurement comparison holds.
\begin{enumerate}[leftmargin=1.7em,itemsep=1pt]
\item In the original market even direct delivery has zero guaranteed value. No history can restore a uniform gain there.
\item With the additional assets a fixed fund still has zero guaranteed value. One yes/no comparison of matched records and one fund at launch together have positive value. They can be implemented without short subscriptions or borrowing.
\item Suppose $HR\in\mathcal L'$, set $\gamma=bg$ and hold $g>0$ fixed below both $e(\mathcal L)$ and $\min_c\E|H||R-c|$. As $b\downarrow0$, \eqref{eq:strip} holds and the one-comparison guarantee and direct value in the enlarged market both equal
\[
                           \frac{b^2g^2}{2\nu}+O(b^3).
\]
\end{enumerate}
\end{theorem}

Both purchases alone are worth zero in the first two comparisons. Jointly they can deliver essentially all the available surplus. The small-position result concerns a share of a surplus that itself goes to zero. We price finite positions in Appendix~\ref{sec:prices}.

\begin{proof}
In \eqref{eq:pooledcut} the target rows are $H\pm bHR$, each with weight one half. Free choice by row gives the direct cutoff. Normalize the larger absolute subscription to one, for row $\epsilon$. The other is $t$. At every state, the two absolute errors sum to at least the discrepancy between the second target and $t$ times the first. Matching the first row attains the bound when $HR$ trades. Interchanging the choice of row and taking $t=(1-bc)/(1+bc)$ for $c\ge0$ shows that
\[
                m(b)/b=\min_{c\in\R}
                        \frac{\E |H|\,|R-c|}{1+b|c|}.
\]
Here the endpoint $t=-1$ corresponds to $|c|=\infty$ and cannot improve on the bounded interval $|c|\le\|R\|_\infty$, by monotonicity outside it. Thus the limit is the indicated weighted median error.

For the original market, let $u(a,P)$ be the expected gain of a direct trade plan $a$ under a feasible match $P$. The strictly solvent plans form a convex set. The gain is continuous and concave in the plan and affine in $P$. Since the set of matches is compact and convex, minimax gives $\min_P\sup_a u(a,P)=\sup_a\min_P u(a,P)=0$. Even a buyer who learns the entire match before choosing the plan therefore has zero uniform gain.

In the new market choose any $C\in\mathcal L'$ with $b\E|HR-C|<\gamma$. A direct trade in $H+xbC$ has strictly positive worst derivative. Split its two rows, subscribe only at the relevant message and use a small common scale. The mean of the two gains is strictly positive uniformly, so a comparison suffices. Each row trade can be funded from its positive initial book.

To obtain the stronger share in part 3, use the following two designs, each with a common payoff per dollar,
\begin{equation}\label{eq:design}
             A_x=H-bC,\qquad D_x=(1+x)C,\qquad C=HR .
\end{equation}
The first trades for both types. The second trades twice the interaction for the positive type alone. Use $\lambda=bg/\nu$. Take trade $Y\lambda A_x/(1-b)$ in the first design and $Y\lambda D_x$ in the second. The notional lottery with weights $1-b,b$ has average increment $Y\lambda W_x^0 H$. Both trades are uniformly $O(b)$ and have nonnegative subscription factors. For small $b$ they can be funded out of the private book. The weighted mean of the squared relative increments is $\lambda^2\nu+O(b^3)$ in expectation, uniformly in the match. Taylor expansion of log wealth gives the lower bound. A comparison of the realized \emph{population gains} of the two policies implements at least that bound.

For an upper bound choose a feasible manager independent of $X$ given $i$, with signed mean $\tanh(\lambda_*H_i)$, where $\E[H\tanh(\lambda_* H)]=\gamma$. For $\gamma<\E|H|$ there is a unique finite solution. Even a complete-market direct buyer's gain under this law is at most
\begin{equation}\label{eq:ceiling}
       U_*(\gamma)=\lambda_*\gamma-\E\log\cosh(\lambda_* H)
                     =\gamma^2/(2\nu)+O(\gamma^4).
\end{equation}
Indeed the expected posterior log gain is conditional mutual information, bounded by the expected relative entropy of the conditional sign law against a fair coin. Alternatively, use the fair coin as a reference under which every direct portfolio has mean wealth relative to $W_x^0$ equal to one and apply Jensen after a change of law. This same law bounds a buyer who can see the entire history.
\end{proof}

\Needspace{4\baselineskip}
\subsection{Can more detail about the manager replace the match?}\label{sec:public}

Give the sponsor the entire vector of success probabilities by return state. This can reveal much more about the manager than \eqref{eq:floor}. Let $\mathcal L'$ include the additional trades, and define
\begin{equation}\label{eq:blind}
       d_*=\inf_{a\in\R,\ \ell\in\mathcal L':\ \E H\ell=\nu}
                                  \E|\ell|\,|R-a|.
\end{equation}
Even perfect measurement of that vector can be useless.

\begin{proposition}[Performance evidence alone]\label{prop:public}
Suppose $\gamma\|H\|_\infty/\nu<1$. If
\begin{equation}\label{eq:perform}
           \gamma\le b\,d_*\,\frac{1-\gamma\|H\|_\infty/\nu}
                                       {1+b\|R\|_\infty},
\end{equation}
the entire state-by-state manager record $G_i=\gamma H_i/\nu$ still gives $V_1=0$ in $\mathcal L'$. Thus under \eqref{eq:floor} even an unrestricted audit of the manager's distribution with returns alone has zero uniform one-fund value. If $HR$ trades, one bit based on the joint record suffices for strictly positive value.
\end{proposition}
\begin{proof}
For each proposed subscription pair $a_+,a_-$ construct a compatible law with conditional signed means
\[
         z_{xi}=G_i+(x-bR_i)u_i,\qquad
         |u_i|\le c_*=\frac{1-\gamma\|H\|_\infty/\nu}{1+b\|R\|_\infty}.
\]
The state means are unchanged and the box holds. If $a_++a_-=0$, set $u=0$. Otherwise put $\theta=(a_+-a_-)/(a_++a_-)$. The condition that every direction of this fund have zero derivative is
\[
              \E\{\ell[G+(\theta-bR)u]\}=0\quad (\ell\in\mathcal L').
\]
By separation of the linear image of the box, such a common $u$ exists exactly if $|\E[\ell G]|\le c_*\E|\ell|\,|\theta-bR|$ for every $\ell$. Rescale directions with nonzero $\E H\ell$ and use \eqref{eq:blind} at $a=\theta/b$. The tangent bound proves the claim. The minimum in $a$ for a given $\ell$ can always be taken at a realized $R_i$, a weighted median. Hence only finitely many linear programs are needed.
\end{proof}

At the public record in Proposition~\ref{prop:public}, the matched recommendation still works. A sponsor able to accept average performance before a draw can also choose between the two row trades in the proof of Theorem~\ref{th:joint} with equal probability. Their mean gain is strictly positive under every common match. The comparison matters when the selected trade must qualify on its own.

\section{Pricing a limited release on equity returns}\label{sec:prices}

We bound the price of the comparison from below by the gain on a funded trade and from above by the value of direct access. The gap limits what the client would pay for a second fund.

\subsection{Two designs the sponsor can approve in advance}

Take any attainable centered hedge $C$, possibly an imperfect approximation to $HR$. Use the two designs in \eqref{eq:design} with this $C$. For the initial book $W=W_X^0$ define
\begin{align}
   t&=\E_P[YD_X/W],\quad
   \gamma_C=\gamma-b\E|HR-C|,\qquad
   \E_P[YA_X/W]\ge\gamma_C-bt .\label{eq:target}
\end{align}
The inequality follows from $A_X+bD_X=WH+Xb(C-HR)$ and the cancellation of $W$ against the conditional probabilities of $X$. All dependence on the unobserved match can be limited to the contribution $t$ of one trade for the client in the positive position. For $F=A,D$, set
\[
   C_F(s)=\E[-\log(1-s|F_X|/W)-s|F_X|/W],
   \qquad
   c_F(v)=\inf_s\{v+C_F(s)\}/s .
\]
Here $s>0$ and $s\max_i|F_{xi}|\le (1-10^{-8})\min_i W^0_{xi}$ for each active row in the calculations. A common fund return can be scaled so the subscription covers the maximal loss and the investor retains a nonnegative book. The numerical slack keeps wealth strictly positive. Since $\log(1+z)\ge z+\log(1-|z|)+|z|$ when $|z|<1$, the first design with the minimizing size delivers at least $v>0$ if $t\le t_0$ and the second if $t\ge t_1$, where
\begin{equation}\label{eq:two}
       t_0=(\gamma_C-c_A(v))/b,\qquad t_1=c_D(v).
\end{equation}
For bounded nonzero designs the minima are attained. If $t_1\le t_0$, any cutoff in the overlap works. The client receives one bit before launch. The manager of the selected fund observes only $Y$. The sponsor's desk handles the subscription contingent on $X$.

This construction also explains how to price errors. A wider discrepancy between $HR$ and the available hedge consumes $b$ times its mean absolute size from the performance floor. Both costs $C_F$ use the actual hedge. If the custodian's estimate of $t$ is within $e$ of its population value, the midpoint rule is safe for $2e\le t_0-t_1$. Narrowing this interval by demanding the maximum certifiable gain increases the evidence required to choose the right fund.

\subsection{A benchmark with real returns and imposed forecasting ability}

Use all 1,204 monthly observations from July 1926 to October 2026 in French's US factors and value-weighted ten-industry series. Discount excess returns by the monthly gross bill return and remove sample means. The market innovation is $H$. The HiTec minus Utils innovation, less its linear projection on $H$, is $R$. Its standard deviation is $5.26\%$. The original market also includes the discounted, centered Enrgy minus NoDur spread. Prices equal empirical probabilities. The additional contract initially pays $HR$. Thin option menus and errors in this payoff are examined below.

In Table~\ref{tab:price} hold the ratio $\gamma/b$ at ten basis points and vary the private loading $b$. The score is the minimum \emph{expected signed market return}. It differs from the log gain an investor can realize. We specify the investor probabilities from the private positions and impose the score, leaving everything else about the forecast open. This experiment uses payoff variation in the data. It makes no estimate of the skill of an actual manager.

\begin{table}[htbp]\centering
\caption{The value of a single comparison. The first four numerical columns after $b$ give monthly timing scores in basis points. The last three give monthly log gains in basis points. The performance-only column is a sufficient cutoff for zero value even with the detailed public record in Proposition~\ref{prop:public}.}
\label{tab:price}\small
\begin{tabular}{rrrrrrrr}
\toprule
& & \multicolumn{3}{c}{Zero-value cutoffs} & \multicolumn{3}{c}{With the hedge}\\
\cmidrule(lr){3-5}\cmidrule(lr){6-8}
$b$ & $\gamma$ & Original direct & Fixed & Public & One bit & Direct floor & Ceiling\\
\midrule
.1 &1 &1.678&1.686&1.516&.01749&.01784&.01791\\
.5 &5 &8.391&8.426&6.386&.39854&.44010&.44764\\
1  &10&16.782&16.827&10.669&1.41000&1.72869&1.79139\\
\bottomrule
\end{tabular}
\end{table}

The original direct cutoff uses an absolute-deviation regression on the three payoffs. Dropping the energy spread changes $e(\mathcal L)$ from 16.78216 to 16.78233 basis points. The public cutoff uses $d_*=.00159089$, from 1,204 linear programs, one at each spread realization. Appendix~\ref{app:public} allows the whole performance curve to depart from proportionality. The one-bit column is a lower bound from \eqref{eq:two}. The direct floor takes $Y(\gamma/\nu)WH$ and the same log inequality. The ceiling is \eqref{eq:ceiling}. Gains are rounded outwards.

At $b=.5$, the private tilt has monthly standard deviation $2.63\%$. A five-basis-point score buys nothing for a direct client in the original market. The hedge alone leaves one fund worthless. With the hedge, the complete manager record in Proposition~\ref{prop:public} still fails. Yet a custodian comparing $t$ with approximately $.0000485$ can secure at least 89 percent of the enlarged market's direct value. The first fund trades $.16624$ times $Y(H-.5HR)$ per unit of initial wealth. The second trades about $3.194$ times $YHR$ only at $X=+1$. Allowing short subscriptions and using $H$ and $XHR$ instead raises the constructive floor to $.41050$ log basis point. As an independent check, minimize the two funded policies' exact log gains over the joint probabilities subject to the score, the private margin and the appropriate side of the cutoff. At the unrounded sizes the two minima are $.39930$ and $.39903$ log basis point, just above the analytical floor.

For a sponsor facing a common hedge charge, the extra monthly willingness to pay for a second simultaneous fund or direct execution over the comparison is at most $.04910$ log basis point. For example, let $c$ be all costs of the hedge, one launch and the comparison, including review of the alternative. Let $a$ be all costs of direct execution with the hedge. Measured in the same log basis points, $c<.39854$ and $a-c>.04910$ suffice for a positive net gain and a strict preference for the audited fund over direct execution. The same comparison applies if the competing quote is for two portfolios, since one portfolio for each private message implements the direct rule. If authorizing the alternative already requires paying the full cost of two funds, the advantage can disappear. The relevant ceiling on a fee is low even when the recovered fraction is high.

For scale, on a \$100 million mandate, $.39854$ log basis point corresponds to about \$3,985 for one month. Twelve identical monthly charges at the $.04910$ incremental ceiling sum to $.5892$ log basis point. This comparison assumes a fresh identical opportunity each month. Jones et al.\ (2025, Tables 7 and 9) report a 60-basis-point annual headline fee advantage for a \$100 million separate account relative to its mutual fund twin. They also show why scale and the scope of expenses matter. Their estimate prices a much broader bundle. Even a small part of that difference could outweigh the delivery margin, and in their data the separate account is cheaper. A pooled cost advantage must be established for a given service.

\subsection{How special is the hedge?}\label{sec:panel}

We expand the linear market to all ten industry innovations and the market. Table~\ref{tab:pairs} uses every unordered pair of industries to form the market-neutral spread $R$, retaining $b=.5$. These are 45 overlapping positions on the same dates. For each we compute $be(\mathcal L)$ in three markets. First use the linear assets. Then add a centered absolute return on each of the eleven underliers, the payoff shape of an at-the-money straddle on an innovation. Next add each centered squared return. The fourth menu also permits options on two baskets. For $\Delta=.05$ write
\[
  S(z)=\Delta\left[|z|+2\sum_{j=1}^{7}(|z|-j\Delta)_+\right].
\]
Take $C$ equal to $[S(H+R)-S(H-R)]/4$ less its mean. The identity for the difference of two squares motivates this finite grid. Each absolute value or tail payoff can be built from calls, puts and linear positions. We use the same pricing convention in all markets. We assume access to these contracts at model prices. A return series alone cannot establish their availability, bid--ask spreads or risk premia.

\begin{table}[htbp]\centering
\caption{When do the new trades and one comparison work only together? Counts out of 45 positions. A switch requires zero direct value with linear assets, zero fixed one-fund value with the added trades, and positive value with both the trades and the comparison. For baskets we use the displayed hedge.}
\label{tab:pairs}\small
\begin{tabular}{rrrrrr}
\toprule
Score & Linear direct & \multicolumn{3}{c}{Joint switches certified} & Fixed zero\\
\cmidrule(lr){3-5}
(bp)& zero & Straddles & Plus squares & Plus baskets & via $m(b)$\\
\midrule
1   &45&0&0&45&45\\
2.5 &45&0&10&45&45\\
5   &42&20&41&42&43\\
7.5 &20&20&20&20&20\\
10  &2&2&2&2&2\\
15  &0&0&0&0&0\\
\bottomrule
\end{tabular}
\end{table}

At five basis points, the median single-asset hedge among the 41 switches certifies only $.039$ log basis point per month, using the absolute-error minimizing payoff. It is possible to pass the first-dollar test with very little surplus. The basket prescription certifies a median $.352$ across the 42 originally blocked positions. For HiTec minus Utils, two basket straddles alone with $\Delta=.10$ and no tail options certify $.0128$. The stated grid raises this to $.3555$. Halving its spacing and using fifteen tail strikes on each side raises it to $.3851$. These lower bounds are for feasible policies. Differences between lower bounds need not be differences in values.

To determine whether the improved hedge can actually be worth paying for, we also bound the \emph{best direct contract} in the market with all single-underlier straddles and squares. Choose a dual witness $u$ to the minimal absolute tracking error with $|u|\le1$, $\E[\ell u]=0$ on that market and $\E[HRu]=e(\mathcal L)$. Under the reference law $N$ with conditional manager mean $\tau xu_i$, $0\le\tau<1$, any direct portfolio has $\E_N[W_{XY}/W_X^0]=1$ by orthogonality. This law need not meet the performance floor. Tilt its conditional distribution of $Y$ by $\exp(\lambda YH)$, keeping $(i,X)$ fixed, to attain the floor. Under this feasible law Jensen bounds any log gain by the relative entropy against $N$, or
\[
   \lambda\gamma-\E\log\{\cosh(\lambda H)+\tau Xu\sinh(\lambda H)\}.
\]
If the floor already allows a neutralizing law use zero. Otherwise choose $\tau$ to tighten the bound.

For HiTec minus Utils the resulting direct ceiling is $.19470$ log basis point. Adding the basket terms and procuring the matched comparison therefore beats any direct implementation in the prior menu by at least $.1608$ log basis point before costs. Across the 45 positions, 37 basket floors exceed the respective direct ceilings, including 36 of the 42 with zero initial direct value. In the other cases these bounds leave the ranking open. The comparison changes both assets and delivery. With the same assets a direct client can always copy the fund. This distinction matters when an execution platform bundles data with access to trades.

\Needspace{4\baselineskip}
\subsection{Can a change in compensation replace the hedge?}\label{sec:feevidence}

The contracts and annual reports of Fidelity Contrafund (2024, 2026) and Fidelity Magellan Fund (2024, 2026) specify a monthly adjustment relative to the S\&P 500 over the latest 36 months. Both specify a maximum annualized adjustment of $20$ basis points in either direction, divided by twelve and applied to average assets over the performance period. Reported annual adjustments were $+15$ and $+4$ basis points, respectively. These are adjustments to a basic fee. A reduction need not involve a cash payment to investors. Vanguard Wellington's March 2026 prospectus instead describes a quarterly adjustment against a composite benchmark over 36 months.

Consider a monthly decision with constant assets. Give the buyer the full difference between the two extremes of one monthly adjustment and allow a cash refund. This means $D=20/12$ basis points on the whole account. Permit arbitrary dependence on terminal outcomes and a freely chosen level. This comparison fixes the size of a single payment. Actual formulas link adjacent assessments, use rolling asset bases and rely on relative returns. Treating all 36 possible effects of one call as a single simultaneous charge at their extreme differences would multiply the upper bound before service costs by 36. We use both amounts as upper bounds on the payment change.

Use the same observations, prices, $b=.5$ and industry pairs as before. To give the fee contract precise information, impose $\E[Y\mid i]=g\,\operatorname{sign}H_i$, with $g=.0005/\E|H|=.013407$ up to rounding. This implies the previous five-basis-point score. It is a much stronger statement about its distribution across market moves. Keep the actual signs and magnitudes of the market and spread. We compare the market and the relevant spread with an expanded list comprising the market and all ten industries. Each side can use its authorized securities, and $1+xbR$ remains optimal for the client in both. The pledged amount earns its best alternative return \eqref{eq:rho} if the firm declines. The execution rule can use a registered call without revealing it before subscriptions.

For 42 of the 45 pairs a neutral law \eqref{eq:neutral} exists under both lists. The others already admit a profitable gross direct rule. We focus on the 42 in which compensation could make the difference between a viable and an unviable mandate.

\begin{table}[htbp]
\centering
\caption{Value of the full monthly adjustment budget, in log basis points. Entries are upper bounds before service costs for any gross trading rule. The first two lines use the same securities for both parties. The last two allow the seller to earn $1+g$ privately in both markets. The final column allows either sign of the adjustment across calls.}\label{tab:capacity}
\small
\begin{tabular}{lrrrr}
\toprule
 &\multicolumn{3}{c}{Higher payment on a hit} &Either sign\\
\cmidrule(lr){2-4}
Trading rights & Minimum & Median & Maximum & Maximum\\
\midrule
Two, common access & .00563 & .00770 & .01277 & .01281\\
Eleven, common access & .00526 & .00706 & .01159 & .01195\\
Two, $\rho=1$ & .00047 & .00118 & .00333 & .00336\\
Eleven, $\rho=1$ & .00054 & .00133 & .00378 & .00398\\
\bottomrule
\end{tabular}
\end{table}

The direction of the change depends on whose opportunity improves. First expand only the client's list, keeping the seller at the two-asset alternative for each pair. The value per dollar of fee variation, $M_\rho$, rises in all 42 cases, by a median $3.89\%$. Give the seller the same expanded opportunity and it falls below the original value in all 42 cases, by a median $9.28\%$. When the payment can also be higher on a miss, the corresponding upper bound falls in 40 cases. At HiTec minus Utils, the seller's $\rho$ rises from $.1222$ to $.2102$. The bound for a payment increasing on a hit goes from $.00750$ to $.00784$ with the first change and to $.00682$ with the second.

A reversal in a ceiling alone would not show that a client loses. Recover the gross trades and the hit payments from \eqref{eq:feeprimal}. At the full monthly budget and half the cost ceiling for each pair, all 42 designs deliver a strictly positive worst log gain in the original market. Compare at a common service cost of $.005$ basis point. All 42 original designs still work. Add all the industries and a centered straddle $|H|-\E|H|$, giving the seller $\rho=1$. For 38 of those pairs even the bound allowing either sign is then below cost. The other four no longer have a neutral law. Without the straddle, at $.007$ basis point, 31 original designs work and the signed bound rules out five of these after expansion. Appendix~\ref{app:computefee} reports the cost grid and the checks on attainment.

These are small amounts. A service cost of $.005$ basis point is \$50 per \$100 million. Even the largest signed ceiling in the first line of Table~\ref{tab:capacity} is about \$128 per \$100 million. Giving a single call 36 times the payment range raises the latter ceiling to about $.461$ log basis point. Duration can therefore decide the comparison. The one-period result cannot be applied unchanged to a long, overlapping fee arrangement.

For a direct procurement comparison, keep HiTec minus Utils and allow a service cost of $.10$ basis point. Neither of the first two asset lists can cover it from the one-payment budget, even under direct execution. Now permit $HR$ and buy the matched comparison in \eqref{eq:two}. The two trading instructions used there need only $H$, $R$ and $HR$. Pay $a(1+S)$ with $a=c/(1+g)$, reserve $2a$ from the initial dollar and invest the balance. This covers every payment and the seller participates without collateral. The signal restriction implies the score required by that design. Thus the client can afford at least $.39854+10^4\log(1-2a)=.20118$ additional log basis point in total hedge and matching costs, about \$2,012 per \$100 million. A quote above that amount would exhaust this sufficient budget. A separate account, a different security or a longer settlement period may cost less.

The comparison survives two changes in financing, with different margins. First, if the seller can trade the reserve in a separately solvent account, Appendix~\ref{app:computefee} gives a looser bound. At the one-payment budget, even its maximum over the affected positions is below $.0404$ log basis point before service cost. Second, restore cash collateral but allow 36 times the one-payment range. For each position take the highest of zero and the signed upper bounds for the two initial markets, net of the same service cost. The matched $HR$ plan after reserving the full hit payment beats this alternative for 27 of the 42 positions. The basket design does so for seven. At HiTec minus Utils the certified differences are $+.0306$ and $-.0123$ log basis point, respectively. A negative difference leaves the ordering open.

When ability is already documented a fixed fee $c$ is sufficient. Relative to the same 36-payment alternative the number of strict comparisons rises to 40 for the exact hedge and 37 for the basket implementation. The median sufficient extra budget for the basket is $.0691$ log basis point, about \$691 per \$100 million. Requiring payment only on a hit had imposed a potentially costly reserve. These comparisons change the hedge and matching permissions together. They do not establish a market price for the rights or a ranking when a seller can invest against future receipts.

Appendix~\ref{app:rate} also limits the payment relative to actual exposure in a common market-timing sleeve. At the same five-point score and common trading access a $20\%$ sensitivity cannot rescue 37 of the 42 cases at any positive cost. At a $50\%$ sensitivity all but four admit a construction for sufficiently small costs. At the much stronger $52.5\%$ sign accuracy of the six states the market score on these returns is already $18.65$ basis points. All 45 gross sleeves then earn a positive guarantee. The six-state accuracy and the historical five-point score describe materially different opportunities.

\subsection{A rolling performance formula}

A manager cannot necessarily move between the extremes of a recorded fee range by changing one trade. Section V.1(c)--(d) of the management agreements for Contrafund and Magellan specifies two annual basis points of adjustment per percentage point of relative performance, up to twenty annual basis points. The current month and previous 35 enter the comparison. Both performance numbers are rounded to the nearest $.01\%$. One twelfth of the resulting rate enters the monthly payment. In Magellan's March 2025 accounts a negative adjustment of \$15.8 million reduced a basic fee of \$213.3 million. The negative adjustment was a discount on the basic fee.

We apply the formula to a single change in portfolio return. Let all other months earn the discounted gross US market return. Hold asset dollars and the benchmark path fixed across the two calls, settle the adjustments separately and sum the dollar differences without discounting. This isolates the direct effect through performance. Flows, the effect of fee debits on later returns and new decisions in response to a call are excluded. The simulated portfolios are distinct from the two funds that supply the formula.

The maximum effective sensitivity over the 1,134 interior dates is $12.31\%$ of the change in the month's return before a rounding allowance. The median is $7.58\%$. Give each of the 70 dates near the ends of the sample the largest observed compounding factor for every missing assessment. Use a service cost of just $.001$ basis point, or \$10 per \$100 million. Even allowing any single common position in the market and spread, this schedule cannot deliver a positive gain in 40 of the 42 cases. With all eleven risky assets it fails in 39. Giving all 36 assessments the most favorable compounding factor anywhere in the sample still rules out 36 and 35 cases, respectively. This test permits any level of the payment, a refund, and any assignment of slopes within the bound. It holds the subscribed fraction fixed. A payment on an unrelated reference notional can evade it. Appendix~\ref{app:roll} derives the bounds.

\subsection{How many links must be purchased?}\label{sec:select}

There are two sample costs. The provider must support a score floor. Conditional on that floor the custodian must decide which policy to launch. To separate them, take the floor as known for now. In \eqref{eq:design} with $C=HR$, let $Z=YD_X/W$, $m_1=\E|Z|=\E|HR|$, and $\sigma^2=\E Z^2$. Both moments of the magnitude are known from positions and prices. Fix a target $v$ such that $0<t_1<t_0<m_1$ and set $a_0=t_0-t_1$.

For ordinary independent links take the influence function in Catoni (2011, eq.\ 2.2),
\[
                  \psi(u)=\operatorname{sign}(u)\log(1+|u|+u^2/2).
\] Launch the second design when the sample average of $\psi(\eta Z)/\eta$ exceeds $(t_0+t_1)/2$, where $\eta=a_0/(2\sigma^2)$. The chance of missing the target is at most $\exp[-Na_0^2/(8\sigma^2)]$. Indeed $e^{\pm\psi(u)}\le 1\pm u+u^2/2$. Use the exponential Markov inequality in the adverse direction. At most one error direction matters at any law. If $t$ lies in the overlap, both designs meet the target.

Selective testing can economize on costly labels (Kossen et al., 2021). Suppose the custodian can screen $(i,X)$ before paying to link $Y$. Draw independently with weights proportional to $|D_X|/W$ relative to the initial distribution. On each paid match observe only whether $YD_X>0$. The success probability is exactly $(1+t/m_1)/2$. Thus the failure probability is bounded by two binomial tails at $p_j=(1+t_j/m_1)/2$. Only their maximum matters. The selective design buys links to the positive account, favoring large absolute products of the market and the spread. Under this sampling rule each paid observation contributes the same magnitude.

\begin{table}[htbp]\centering
\caption{Evidence for half the direct ceiling. Sufficient independent sample sizes for at most five percent probability of missing the population target, conditional on the score. Select $D$ at or above the count in column five.}
\label{tab:sample}\small
\begin{tabular}{rrrrrr}
\toprule
$b$& Target (log bp)& Ordinary & Selective & Count & Expected screens\\
\midrule
.1&.00895&8,072&379&207&25,266\\
.5&.22382&10,511&484&266&34,388\\
1&.89569&16,255&717&397&55,507\\
\bottomrule
\end{tabular}
\end{table}

At the middle loading in Table~\ref{tab:sample} the relevant worst-case success probabilities are $.51070$ and $.58551$. The two error probabilities for 484 links are $.0478$ and $.0498$. The ordinary count is a sufficient exponential bound. The selective count is the smallest under the displayed deterministic binomial threshold test. Their ratio is not an efficiency bound. Rejection sampling from an ordinary stream uses $\max |D_X/W|/m_1$ screened observations in expectation per purchase. This gives the last column. The calculation requires independent trials. Reusing dates or assigning one call to several accounts leaves the underlying number of calls unchanged.

For any fixed fraction $0<f<1$ of the direct ceiling, the number of ordinary links sufficient at a fixed error probability stays bounded as $b$ falls in Theorem~\ref{th:joint}. Indeed take $v=fU_*(bg)$. From $C_F(s)=s^2\E[(F_X/W)^2]/2+O(s^3)$, optimizing at order $b$ yields $t_0\to g(1-\sqrt f)$ and $t_1=O(b)$. The second moment stays bounded. In contrast, learning whether timing ability exists can require order $b^{-2}$ observations. Test a fair coin against the independent conditional sign law in \eqref{eq:ceiling}. The entropy per observation is $O(b^2)$, so Pinsker's inequality precludes uniformly low error with $o(b^{-2})$ trials. For bounded $H$ a sample mean separates these two scores with $O(b^{-2})$ trials. Distinguishing an exact boundary from arbitrarily close alternatives would require a margin. The case for selective linkage is strongest when substantiating performance and joining records incur different costs.

\subsection{Can the underlying score be substantiated?}\label{sec:evidence}

We use the same public manager rule as in the separate-record experiment of Appendix~\ref{sec:measurement}. Forecast the market using the sign of the preceding twelve raw excess returns summed through the prior month. The first twelve months are lost. Compute the covariance of that forecast with the discounted market return, centering within each evaluation window. For the sampling check use the product of the two demeaned variables and a Bartlett long-run variance estimate. No industry position enters this check.

Becker et al.\ (1999) distinguish public predictors from private timing ability. The rule here is public throughout. The score over 1,192 months is 31.18 basis points with a twelve-lag standard error of 15.80. The nominal one-sided 95 percent lower endpoint is 5.19. At six lags the endpoint is 3.00 and at 24 it is 6.39. The first 600 observations give 44.06 with a twelve-lag standard error of 25.50. The remaining 592 give 17.55 with a standard error of 17.13 and a lower endpoint of $-10.62$. The point estimate over the whole period also exceeds the range used to illustrate the joint purchase. A buyer using a lower confidence bound admits laws with higher performance as well. The boundary need not equal the true skill.

These results give little basis for underwriting a persistent five-basis-point floor for this particular signal. Even a valid 95 percent performance guarantee and a separate 95 percent selection guarantee would in general allow ten percent total error by a union bound. For a common 95 percent objective one can split the budget or construct a joint decision bound, as in Section~\ref{sec:power}. The independent-link calculation is conditional on the performance restriction.

In the public two-signal experiment, accuracy alone is also misleading. The market rule gets 59.48 percent of signs right. Always forecasting an up market gets 60.49 percent. On the 592 later observations a fitted direct strategy fails to show a stable advantage over one fund. In a separate calibration with precise state-by-state timing records, three linear risky assets and a fixed spread tilt, the direct-only accuracy window is about .00135 percentage point wide and the computed direct gain there is below .00003 log basis point. Appendix~\ref{sec:measurement} reports the return construction, financing limits and forward results.

\subsection{Paying the bid and ask on every option}\label{app:execution}

The cost of a hedge depends on what changes hands to create it. Keep all eleven linear assets, the two initial positions $1+xbR$ and the score restriction $\E[YH]\ge\gamma$. Let $O_j$ be a nonnegative option paying $\pi_j>0$ in expectation. Buy at $(1+\tau)\pi_j$ and sell at $(1-\tau)\pi_j$, $0\le\tau<1$. Write $o_j=O_j-\pi_j$. A position opened after the call costs the half-spread once and runs to maturity. An account can choose purchases and sales separately for either call. Funds use nonnegative subscriptions here, so each dollar of trading incurs its own cost. The original book remains optimal given $X$ since all midpoint prices lie inside these quotes.

Here is a test for any strict gain. For $z$ indexed by state let
\[
 \mathcal Z_\tau=\big\{z:\ |z|\le1,\
 \E z\ell=0\quad(\ell\in\mathcal L),\quad
 |\E z o_j|\le \tau\pi_j(1-|\E z|)\quad(\text{all }j)\big\}
\]
where $\mathcal L$ contains only the linear trades. Both the best direct policy and one fund with one comparison of population records have positive value exactly when
\begin{equation}\label{eq:costcut}
                   \gamma>b\max_{z\in\mathcal Z_\tau}\E[HRz].
\end{equation}
Here values are gross of service fees but net of execution. This is a static application of marginal pricing within a spread. For supporting prices along optimal trading strategies see Czichowsky et al.\ (2013, Proposition 4.6).

\begin{proof}
At a candidate neutral law put $z_x(i)=\E[Y\mid i,x]$. At the log tangent, probabilities of $x$ cancel the initial wealth. For each call $y$, trades in the account have weights proportional to $1+yz_x$ against $q$. Thus both signs of each linear trade have zero derivative exactly when $\E z_x\ell=0$. Buying and selling option $j$ have nonpositive derivatives exactly when
\[
             |\E z_x o_j|\le \tau\pi_j(1+y\E z_x).
\]
Both calls must satisfy this inequality. This yields $\mathcal Z_\tau$ separately at each message. The restriction $1-|\E z|$ matters for a biased call. Counting costs only on positions of opposite signs and equal magnitude across calls would miss it.

Since $H$ trades linearly, the highest attainable score at any such law is the maximum of $\frac b2\E[HR(z_+-z_-)]$. The set is symmetric, giving \eqref{eq:costcut}. At equality or below, the maximizing law eliminates the gain from every direct mandate, even after its disclosure. Above the cutoff the compact convex set of derivative vectors under the score restriction misses the negative orthant. The coordinates are the separate purchases and sales at each message and call. Strict separation gives nonnegative quantities whose combined derivative is uniformly positive. At small scale the client can fund the trades. If purchases and sales overlap, netting only improves wealth. Decompose the resulting direct rule by client message. Each piece can be run as a single fund subscribed to only in that message. The custodian can recommend the better of the two gains using one bit. Their sum is the direct gain, proving sufficiency.
\end{proof}

For the finite comparison take $\Delta=.05$ and construct $C$ from the two baskets in Appendix~\ref{sec:panel}. On each basket $H\pm R$ take an at-the-money straddle and seven out-of-the-money calls above the center and seven puts below, at distances $j\Delta$, $1\le j\le7$. The straddle has absolute weight $\Delta/4$ and each other leg $\Delta/2$. Positions in the second basket have the opposite sign. Let $\Pi$ be the sum of midpoint premiums times absolute weights. A unit of the hedge costs $\tau\Pi$ in either direction. Each leg is priced separately. We omit zero-payoff legs and make no allowance for saving the spread by internal crossing.

For a size $s$ the two designs in \eqref{eq:design} incur dollar charges $s\omega_A=s b\tau\Pi$ and $s\omega_D=s(1+X)\tau\Pi$. Replace $|F_X|$ by $|F_X|+\omega_F$ inside $C_F(s)$ and in the financing limit of Appendix~\ref{sec:prices}. This bounds the absolute increment after costs. The two expected linear deductions per unit size are $b\tau\Pi$ and $\tau\Pi$ because $\E[\omega_F/W]=\E\omega_F$. Hence the modified cutoffs in \eqref{eq:two} are
\[
        t_0=\frac{\gamma_C-b\tau\Pi-c_A(v)}{b},
             \qquad t_1=c_D(v)+\tau\Pi .
\]
We find the largest $v$ with $t_0\ge t_1$ under this sufficient condition. If none is positive we report a floor of zero. As a separate verification for each positive floor, minimize the two exact net log gains over the conditional means of the report given $(i,x)$, imposing the original score and the corresponding side of the comparison. Both minimizations are linear programs. They allow the manager's hit rates to differ across states. For the fee comparison we give the seller the same state-by-state accuracy in both markets. That stronger restriction implies the required score. The service deduction is applied to the account before sizing the trades, as in Appendix~\ref{sec:feevidence}.

\subsection{Fees on the whole account or a sleeve}\label{app:license}

We use three independent monthly decisions per quarter with a common conditional law. The fee is $f/4$ times a constant fraction $z$ of terminal account value before fees, paid quarterly in arrears. Here $f$ is a nominal annual fraction. The account resets to that fraction on the measurement dates, with idle cash included. Thus the log deduction per month is $-\log(1-zf/4)/3$. The test separates the price of the entire service from the marginal cost of adding a forecast to a service already purchased. We compare stand-alone purchases and make no additional service deduction. The dollar rebates of Section~\ref{sec:launch} are unavailable.

For each industry pair, include the eleven linear payoffs, the eleven single-asset straddles, the entire two-basket grid and $HR$, all centered and free of transaction costs. Write $M$ for this matrix of columns, $G_i=g\,\operatorname{sign} H_i$ for the stipulated mean of $Y$, and $u=G-\operatorname{Proj}_M G$ for the least-squares residual with no intercept. The maximum absolute residual is below $.04$ in all cases. Using the true conditionally independent match as $P$, take $Q$ with the same $(i,X)$ and conditional mean of $Y$ equal to $u_i$, independent of $X$ in the state. Each traded column is orthogonal to both $1$ and $u$ under $q$. After the cancellation in \eqref{eq:bookpricing}, any direct portfolio has $\E_Q[W/W_X^0]=1$ at these prices. Trading at a spread only weakens this to an inequality. Consequently
\[
   \E_P\log(W/W_X^0)\ \le\ \KL(P\Vert Q)=
   \E_q\sum_{\epsilon=\pm1}\frac{1+\epsilon G_i}2
          \log\frac{1+\epsilon G_i}{1+\epsilon u_i}\equiv J.
\]
The reference need not be a feasible forecast experiment. This argument holds conditional on each preceding history under the independent draws, including after the true match is learned. The three-month upper bound yields a nominal annual fee ceiling $4(1-\exp(-3J))$ at $z=1$. The weaker five-point score restriction also admits the independent match, and has the sharper bound \eqref{eq:ceiling}.

For the matched purchase we take only the eleven linear assets and the quoted basket grid. In the two designs of Appendix~\ref{app:execution} impose the additional bound
\[
            s\max_{x,i}(|F_{xi}|+\omega_F)\le (1-10^{-8})z .
\]
The account sets aside the entire sleeve even in the design that trades only for one type. Inactive units stay in cash in the investor's account. The remaining private book $W_x^0-z$ is strictly positive. For the direct trade use $F_x=H+xbC$ and $\omega=b\tau\Pi$. Its funded log gain before the quarterly deduction is at least
\[
        s(\gamma_C-\omega)-\E\big[-\log(1-L)-L\big],
            \qquad L=s(|F_X|+\omega)/W_X^0 .
\]
The cancellation that gives \eqref{eq:target} gives this bound. We also minimize both direct and matched log gains separately over the conditional sign means under the score restriction as in Appendix~\ref{app:execution}. For $z=.05$, $s=.075$ and either quoted spread, the largest required initial funding of the direct sleeve is less than $.033$ of wealth. Terminal losses are bounded on the empirical state space. Variation margin during a month, underlying shorting costs and tail events outside the sample would require a separate funding calculation.

\paragraph{A test over every subscription.}
The pricing test for the fixed fund uses the stronger public sign record $G$ as well. Restrict subscriptions to be nonnegative. For a nonzero pair write their ratio as $(1+\theta):(1-\theta)$, $-1\le\theta\le1$. Put $d_i=bR_i$. With $\E[Y\mid i,x]=G_i+(x-d_i)v_i$, the weighted mean relevant at the tangent is $w_i=G_i+(\theta-d_i)v_i$. The derivative of each direction of the fund is weighted by $1+yw_i$ on call $y$. Personal trades made before $Y$ are already optimal. Any $w\in\mathcal Z_\tau$ of this form therefore leaves no profitable deviation.

A single vector $w$ covers a whole interval $I$ of ratios if
\[
          w\in\mathcal Z_\tau,\qquad
          |w_i-G_i|\le
             \frac{1-|G_i|}{1+|d_i|}\operatorname{dist}(d_i,I).
\]
Indeed take $v_i=(w_i-G_i)/(\theta-d_i)$ if $d_i$ is outside the interval and zero otherwise. Both conditional means are feasible. This proves the result simultaneously for a continuum of weights. The feasible match can vary across ratios. It is fixed over dates for a standing subscription rule. If both orders vanish the result follows immediately.

For the 41 reported pairs the saved 338 intervals cover $[-1,1]$ at $\tau=.031$. We reserve $.0001$ slack in normalized option prices and solve inside $.998$ of the stated distance bound. Each returned vector is checked separately on the uncentered bid and ask. To assess numerical errors in the eleven linear pricing conditions, select eleven columns with spare capacity by pivoted QR. For that square matrix $D$ and numerical inverse $B_0$ the exact correction to the vector is bounded in maximum norm by $\|B_0\|_\infty$ times the residual divided by $1-\|I-DB_0\|_\infty$. The corrections fit within the distance and option slacks. A larger spread preserves all the inequalities. The four incomplete covers are for NoDur against Manuf, Shops and Other, and Manuf against Other. We draw no conclusion on these four from failure to find an interval cover. The calculation tests one product with a standing policy. A right to learn the match from customer returns and switch the policy between months could replace the historical comparison.

\paragraph{A finite test after fees.}
Keep the two arms, the five percent funding cap and the known conditional sign table. The population objective is expected monthly log gain less the monthly equivalent of the quarterly charge. Add that charge to the desired net target to obtain $v$. At this $v$, choose the size of each arm minimizing the corresponding cost ratio $c_F(v)$ modified for spreads and the funding cap. All choices below use known inputs before seeing a link.

Write $m_i=\E[XY\mid i]$. Each conditional cell has probability $(1+xd_i+yG_i+xy m_i)/4$. Thus $m_i$ lies in $I_i=[-1+|d_i+G_i|,1-|d_i-G_i|]$. For each branch $F=A,D$ take its four realized log gains, subtract $v$ and average with those probabilities. Write the result as $a_{Fi}+b_{Fi}m_i$. A branch fails if the state average of this expression is negative. Here an overbar denotes the empirical average across states.

We use an exponential-moment test as in Goldenshluger et al.\ (2015, Theorem 2.1 and Section 2.4 of the February 2016 manuscript). Put $l_D=1/s_D$, $l_A=1/(b s_A)$ and let $p_i$ be the point closest to zero between $l_D b_{Di}$ and $-l_A b_{Ai}$. For $\lambda\ge0$ write $h_i=(1+\lambda^2p_i^2)^{1/2}$ and
\begin{align*}
 M_D&=\bar h+\lambda\,\overline{\max_{m\in I_i}
           \{(p_i-l_D b_{Di})m-l_D a_{Di}\}},\\
 M_A&=\bar h+\lambda\,\overline{\max_{m\in I_i}
           \{(-p_i-l_A b_{Ai})m-l_A a_{Ai}\}} .
\end{align*}
We minimize $M_A+M_D$ on $[0,250]$ and verify both positive. No optimality of this test is needed. On a matched draw use $Z=XY\operatorname{arsinh}(\lambda p_i)$. When $D$ fails, $\E e^Z=\bar h+\lambda\overline{pm}\le M_D$, by subtracting a nonpositive average. When $A$ fails, $\E e^{-Z}\le M_A$ by the same argument.

On $N$ independent rows take $T=\sum Z-(N/2)\log(M_D/M_A)$. Recommend $D$ with probability $e^T/(e^T+e^{-T})$ and $A$ otherwise. The custodian sends one answer. Each probability is at most half its numerator. At any law where the selected branch could fail, the error for either direction is at most
\[
                          \tfrac12(M_D M_A)^{N/2}.
\]
If both branches fail, Cauchy--Schwarz gives $M_DM_A\ge1$, so no such law is possible for a certificate below five percent. The bound holds for independent draws from the stated distribution. It also holds for one independently drawn signal pair conditional on each of the $N=1{,}204$ fixed states, since the product of the conditional exponential moments is at most the power of their average. Neither argument validates serially dependent records.

\paragraph{When only the timing score is certified.}
Now remove the entire table $G_i$. Assume just $\E[YH]\ge\gamma=.0005$. Keep the private book probabilities, funded sizes, prices and net target. Index a cell by $(i,x)$ with weight $W_x^0(i)/(2n)$. Expectations below use these weights. The conditional mean $z=\E[Y\mid i,x]$ lies in $[-1,1]$ with $\E[Hz]\ge\gamma$. Write the exact log change of arm $F$ less $v$ as $a_F+b_FY$ cell by cell. Let $p$ be the point nearest zero between $b_D/s_D$ and $(H-b_A/s_A)/b$. Set $h=(1+\lambda^2p^2)^{1/2}$ and
\begin{align*}
 M_D&=\E h+\lambda\E\left[\left|p-b_D/s_D\right|-a_D/s_D\right],\\
 M_A&=\E h+\lambda\E\left[\left|(H-b_A/s_A)/b-p\right|-a_A/(bs_A)\right]
             -\lambda\gamma/b .
\end{align*}
Use $Z=Y\operatorname{arsinh}(\lambda p)$ in the previous decision rule. Under failure of $D$, subtract $\lambda\E[a_D+b_Dz]/s_D$ from $\E e^Z$ to obtain an upper bound, then maximize cell by cell over the box. For $A$ subtract $\lambda\E[a_A+b_Az]/(bs_A)$ from $\E e^{-Z}$ and add $\lambda(\E[Hz]-\gamma)/b$. These are precisely the two displayed bounds. Choose $\lambda$ as before. Neither the sizes nor the weights of this test use the conditional accuracy table.

For an alternative order, consider either orientation of the industry spread, relabelling $X$ with it to keep the book fixed. On both baskets retain the straddle and the nearest $j$ out-of-the-money strikes on each side, $0\le j\le7$. Recompute the premium, trading cost, sizing limit and test for each of these sixteen choices. Choose the smallest risk bound \emph{before} seeing any signals. The full list of tradable options stays available to the competing unlinked fund. The test uses one realized recommendation. We check the exponential moments of both the original and selected order by direct linear optimization over all $2n$ conditional sign means.

\paragraph{When the file also has to establish ability.}
At the independent target $p_G=(1+.0005/\E|H|)/2$ with $\sigma_i=\operatorname{sign}H_i$. There are no zero market innovations in the sample. A fixed license offered to both types gives no information at entry. Include its quarterly charge in $v$ and use $d(\eta)=v$ in the upper-bound argument of Proposition~\ref{prop:power}. The direct log bound there holds with any number of states by the fair-call price comparison. For a performance offer instead use the net requirement alone and Proposition~\ref{prop:term}. Both historical tests apply to independent draws and also to independent sign pairs conditional on these fixed states. At both firms hits are independent of the state and the private book. Sample requirements beyond the observed dates refer to new independent draws. Trading bounds concern future repeated draws from the population.

\subsection{Changing state prices and the outside portfolio together}\label{app:stress}

\paragraph{Scale of the price changes.}
The methodology of Cboe Global Indices (Section 1.1) defines the 30-day horizon. For the last S\&P 500 trading day $t$ of each month in 2017--2025 use the VIX close in percentage points. From the S\&P Dow Jones Indices daily close series in FRED compute
\[
   I_t=\mathrm{VIX}_t^2,\qquad
   R_t^{(30)}=\frac{365}{30}\sum_{t<s\le t+30}
                       (100\log(P_s/P_{s^-}))^2 ,
\]
where $s^-$ is the previous trading date. The last window extends into January 2026. The means are $406.870$ and $346.116$. We use their unrounded ratio $1.17553163\ldots$, along with the post-2020 ratio $1.41801142\ldots$ and scenarios including $.83$. The median of the 108 individual ratios is $1.916$. The windows need not be independent. A ratio of unconditional moments incorporates realized variance surprises. See also Bollerslev and Zhou (2007, Table 1) for the difference between implied and realized variation using intraday data. Our stress maps the ratio to a centered simple-return moment in a different market.

\paragraph{A common set of midpoints.}
Let $p$ be uniform on the $n=1{,}204$ observations and $L$ the $n$ by eleven matrix of centered linear payoffs. Minimize $\KL(q\Vert p)$ over probability vectors with $L^\top q=0$ and $\E_q H^2=r\E_p H^2$. The exponential tilt by these columns solves the problem when the moments hold, by the entropy inequality. For the relative price test minimize entropy from this solution preserving those moments and $\E_q R^2$ and imposing $\E_q HR=\rho_q\sqrt{\E_q H^2\E_q R^2}$ for a pricing correlation $\rho_q=0,\pm.05,\pm.10$. This changes the difference of basket second moments by four times the change in $\E_q HR$. All fitted weights are positive. Both baskets and all linear assets face the same pricing vector in a given comparison.

Let $P_j$ be the nonnegative payoff of a leg, $\pi_j=q^\top P_j$ and $\tau_j$ its relative half-spread. Ignore identically zero payoffs. The matrix $O$ contains both directions
\[
             P_j/\pi_j-1-\tau_j,\qquad 1-\tau_j-P_j/\pi_j.
\]
Denote the corresponding spreads by the vector $\tau$. Then $O^\top q=-\tau$. For the original interpolation weights $a_j$ take $C=\sum_j a_j(P_j-\pi_j)$ and $\omega=\sum_j|a_j|\pi_j\tau_j$. Charging for each direction separately precludes crossing a trade in the client account with one in the delegated sleeve. The private investor can freely net trades within the account.

\paragraph{Outside opportunity.}
Write $d_i=bR_i$, $s_{xi}=1+xd_i$ and $\mu_x=1/2$. The physical law remains $p_i s_{xi}/2$. For each $x$ solve
\[
 \max_{W_x>0}\ \E_p s_x\log W_x,\qquad
          W_x=\1+Lu_x+Ot_x,\quad t_x\ge0.
\]
The computed portfolio is denoted $W_x^*$. A damped Newton method adds profitable option directions and removes positions when they hit zero. The checks below bound missed utility independently of solver convergence. The smallest private wealth over both stress exercises exceeds $.10$. The investor can set aside $.05$ in cash and keep $W_x^*-.05$ as a nonnegative residual book.

For a density $D$ let $e$ be its ordinary orthogonal projection onto the columns of $L$. Set
\[
 a(D)=\max\left\{0,\ \max_i\frac{e_i}{nq_i},\
                  \max_j\frac{[O^\top(D-e)]_j}{n\tau_j}\right\},\qquad
 D'=D-e+a(D)nq .
\]
Then $D'\ge D$, $L^\top D'=0$ and $O^\top D'\le0$. For any nonnegative portfolio $V$ of cost $z$ we have $\E_p DV\le z\E_p D'$. Write $h(D)=\E_p D'-1$. For $D_x=s_x/W_x^*$, concavity of log implies that even the best private investor improves on the computed portfolio by at most $\sum_x\mu_x h(D_x)$. We subtract its nonnegative part from the gains. Across all 1,394 comparisons the largest correction is below $.000001$ monthly log basis point.

\paragraph{Two feasible trades and the price of implementation.}
Use $(F_x,c_x)$ equal to $(H-bC,b\omega)$, $((1+x)C,(1+x)\omega)$ and $(H+xbC,b\omega)$ for the first fund, second fund and direct plan. The second holds cash when $x=-1$. Trim the sizes from Table~\ref{tab:license} (low spread for the mixed schedule) just enough to keep $s\max_{x,i}(|F_{xi}|+c_x)\le .05(1-10^{-8})$. The monthly gain in cell $(i,x,y)$ is
\[
        \log\left(1+\frac{s(yF_{xi}-c_x)}{W_{xi}^*}\right).
\]
The carry scenario subtracts another $-\log(1-.05f_c/4)/3$ for financing at an annual rate $f_c$ billed quarterly on sleeve assets. The bill is separate from the advisory charge.

With the conditional sign margin $G_i$ fixed, use the intervals $I_i$ for $m_i$ in Appendix~\ref{app:license}. Let $L_j(m)$ be the expectation of the displayed log gain for choice $j$. It is affine in the unknown interactions. A single bit selects the better fund, so the guarantee before charges is
\[
    \min_{m_i\in I_i}\max\{L_A(m),L_D(m)\}
    =\max_{0\le t\le1}\min_{m_i\in I_i}
                    \{tL_A(m)+(1-t)L_D(m)\}.
\]
Bilinear minimax applies on compact convex sets. Each $t$ gives a lower bound by summing the smaller endpoint contributions. We verify the value by linear programming and at the dual knots. Minimize the direct gain over the same box.

For the finite test in Section~\ref{sec:finiteprice} set $r=1.176$ and add the private utility correction to $v$. Recompute the sizes in Appendix~\ref{app:license} before matching, with loss per unit $(|F_{xi}|+c_x)/W_{xi}^*$ and physical weights $p_i s_{xi}/2$. Evaluate both the population decision and the test at these sizes with the cell gains above. The intervals $I_i$ remain fixed. At $5.9\%$ the smallest net population lower bound at these sizes is $.01043$ monthly log basis point.

\paragraph{Can a single unlinked order already pay the same fee?}
Give the alternative any nonnegative subscriptions $n_x\le1$ and a nonnegative personal book of cost $1-n_x$. The fund can trade every leg in either direction. Require a standing policy across dates, as in Table~\ref{tab:license}. If subscriptions are positive in aggregate, write $n_x=\bar n(1+x\theta)$ with $\bar n=(n_++n_-)/2$. For $-1\le\theta\le1$, define the state vectors
\[
   l=\tfrac12\sum_x(1+x\theta)D_x,\qquad
   c=\tfrac12\sum_x(1+x\theta)D_x(x-d).
\]
Under the true conditional means $G+(x-d)v$ the weighted sign density of the fund is $lG+cv$. The following calculation allows a small pricing error in this density and charges for it in relative entropy.

On a closed interval of ratios choose vectors $u,w$ such that
\[
          |u-lG|\le .8|c|/(1+|d|)
\]
componentwise throughout the interval. The constraint on $u$ need only be checked at the two ends and each coordinate's possible zero of $c$. Take $v=(u-lG)/c$ where defined and zero at a zero. Thus both conditional means are feasible and their weighted mean conditional on the state is $G$. For pricing use a reference law that adds $\epsilon=(w-u)/l$ to both conditional means, holding the private marginal fixed. The fund now has signed density $w$. Price the two nonnegative gross payoffs at $l+w$ and $l-w$. The personal book faces $D_x$ as before.

Let $V$ be the total gross wealth. Under the reference law the expectation of $V/W_X^*$ is at most $1+E$, with
\[
 E=\max\left\{0,\max_x h(D_x),\
             \max_{\theta\text{ at endpoints}}\{h(l+w)+h(l-w)\}/2\right\}.
\]
Indeed the personal books cost $1-\bar n$ on average and the common fund costs $\bar n$. Each price correction is convex in the density, so endpoints suffice. With zero subscriptions use the personal bound alone. Ratios outside a particular interval can use different adverse matches.

Let $v^*$ and $\epsilon^*$ denote componentwise maxima of the absolute values at the endpoints. The same bounds apply throughout by linear fractionality. At a zero of $c$ the numerator also vanishes, and the nonzero ratios on that coordinate are constant. Put $M=|G|+(1+|d|)v^*+\epsilon^*$ and require $M_i<1$. Changing back to the true law gives
\[
 \E_{\rm true}\log(V/W_X^*)\le
             E+\frac1{2n}\sum_i\frac{(\epsilon_i^*)^2}{1-M_i^2}.
\]
To see this, subtract the log likelihood ratio inside the expectation, apply Jensen and use $\log(1+E)\le E$. The divergence of two binary signs is bounded by the second term after averaging, by Taylor expansion in the true mean, whose entropy curvature in absolute value is $1/(1-m^2)$. This price comparison uses a feasible private book, so replacing it by the exact optimum preserves the upper bound.

The search alternates projection onto pricing restrictions and clipping to the feasible interval for $u$, subdividing the ratio interval as needed. Success depends only on the final inequalities. Across the three tilted rows with both tests, 151 complete covers use 1,983 intervals. A separate calculation reconstructs the knots, probabilities and both bid and ask restrictions. The greatest upper bound used is below $.04150$ monthly log basis point against a fee of $.041667$ rounded. Counts intersect the successful covers with purchases that clear the fee. Incomplete covers are left open.

\paragraph{A sharper bound for the finite purchases.}
For each purchase passing the finite test, keep one pricing vector $w$ per interval but let the true match adjust within the interval. For each state define
\[
   r_i^*=\max_\theta |w_i/l_i-G_i|,\quad
   u_i^*=\min_\theta\frac{|c_i|}{(1+|d_i|)l_i},\quad
   \epsilon_i=(r_i^*-u_i^* t_i)_+ .
\]
Both extrema use endpoints by linear fractionality, with the minimum set to zero at a crossing of $c_i$. Choose any $0\le t_i\le .965$ with $M_i=|G_i|+t_i+\epsilon_i<1$. At the given ratio clip $(w-lG)/c$ to $\pm t/(1+|d|)$ to obtain $v$, taking zero at $c=0$. The means $G+(x-d)v$ preserve the two margins. Shifting both by $(w-lG-cv)/l$ gives signed pricing density $w$. Clipping bounds the absolute shift by $\epsilon$, hence both sets of means by $M$ in absolute value. The preceding argument gives an upper bound
\[
        \log(1+E)+\frac{1}{2n}\sum_i\frac{\epsilon_i^2}{1-M_i^2}.
\]
Only the adverse match varies with the order. The bound holds throughout each interval.

At the lower spread the intervals cover $[-1,1]$ in 54 pieces for HiTec-Shops and 33 for NoDur-HiTec at each precision. The largest gross bounds at the unrounded ratio are $.035460$ and $.035237$ monthly log basis point, rounded up. The fee costs $.041667$ rounded. The calculation checks all 174 intervals in double precision. It leaves Manuf-HiTec and NoDur-Hlth open at the unrounded ratio. No purchase passes the finite test at the higher spread under either version of this stress.

\section{Why the number of funds determines the test}\label{sec:proof}

We give the argument for any number of reports. For a matrix $A$ with $m$ rows let
\[
                A^\top\C_i=\{A^\top Z:Z\in\C_i\}.
\]

\begin{lemma}[Weighted frequencies]\label{lem:projection}
There is no positive improvement with $k$ funds if and only if
\begin{equation}\label{eq:proj}
           \bigcap_i A^\top\C_i\ne\varnothing
                 \quad\text{for every }A\in\R^{m\times k}.
\end{equation}
The result allows the sets in \eqref{eq:C} to be replaced by arbitrary nonempty compact convex subsets, separately by state, to reflect additional matching information.
\end{lemma}
\begin{proof}
Given subscriptions set $A_{xj}=\mu_x\lambda_x a_{xj}$. If the intersection contains $M$, pick one match $Z_i$ per state such that $A^\top Z_i=M$. Bound utility by its tangent at $W_x^0$. By \eqref{eq:FOC}, the personal book $B_x-W_x^0$ has zero linearized value because it costs zero. The contribution of the funds is
\[
    \sum_{i,j,y} q_i (A^\top Z_i)_{jy}(F^j_y(i)-1)
         =\sum_{j,y} M_{jy}\sum_i q_i(F^j_y(i)-1)=0.
\]
This match rules out any positive gain for those subscriptions.

Conversely, if the intersection is empty for some $A$, the compact convex product of the sets $A^\top\C_i$ misses the closed subspace of constant tuples $(M,\ldots,M)$. Strict separation gives matrices $H_i$ satisfying
\begin{equation}\label{eq:sep}
       \sum_i H_i=0,\qquad
       \min_{Z_i\in\C_i}\sum_i\langle H_i,A^\top Z_i\rangle>0,
\end{equation}
where the inner product sums entrywise products. The first restriction follows because a linear functional bounded on a subspace annihilates it. Use $a_{xj}=A_{xj}/(\mu_x\lambda_x)$ and funds with payoffs $1+t H_i(j,y)/q_i$ in state $i$. These have price one and are positive for small $t>0$. Set $B_x=W_x^0$. The derivative of expected utility is the separated expression, uniformly positive over all matches. Finitely many positive initial wealths give a uniform $o(t)$ remainder. Thus one small position works for every matching.
\end{proof}

\begin{proof}[Proof of Theorem~\ref{th:main}]
For two reports the second column in $A^\top Z$ is determined by the first. The effective dimension is at most $k$. If a profitable mandate exists, Lemma~\ref{lem:projection} and Helly's theorem exhibit at most $k+1$ projected sets with empty intersection. The corresponding unprojected sets cannot have a common point.

Conversely, let $S$ be a failed test. Separate the product of $\C_i$, $i\in S$, from the constant tuples using only the first column. This gives vectors $h_i\in\R^m$ with $\sum_{i\in S}h_i=0$ and a strictly positive minimum of $\sum_{i\in S}h_i^\top z_i$. They span at most $|S|-1$ dimensions. Take their basis as the columns of $A$. Their coordinates in this basis also sum to zero. Use these coordinates for the first column of $H_i$ in \eqref{eq:sep}, with all other entries zero. The resulting trades are supported on $S$. The same argument with $A$ the identity proves the direct-access assertion, since $m$ funds can implement any joint plan by assigning one fund to each investor signal.
For the unlevered assertion, first solve the auxiliary log problem with the same prices and signals. The direct-value argument in Appendix~\ref{sec:value} derives a portfolio from the two marginal records alone. Proposition~\ref{prop:upper} gives nonnegative subscriptions $a^L$, funds $F$ and a book $B^L$ with a uniform strict log gain on the failed test. Total wealth changes only on $S$. Its tangent gain at $W^{0,L}$ is at least this large by concavity. For utility $U$ retain $F$ and set
\[
  t_x=t\lambda_x^L/\lambda_x^U,\quad a^U_{xj}=t_x a^L_{xj},\quad
  B^U_x=W_x^{0,U}+t_x(B_x^L-W_x^{0,L}).
\]
The book costs one. By \eqref{eq:FOC}, under every match the first-order change is $t$ times the log tangent gain. The total change still vanishes off $S$. With finitely many cells and positive initial wealth, for small $t>0$ the personal book after subscriptions is positive and the remainder is uniformly $o(t)$. This transfers strict improvement to $U$.
\end{proof}

The proof shows why it is insufficient to find two \emph{mixtures} of states that separate the records. Investors in a fund do not enter the trade with the same marginal utility in every constituent of a mixture. Pooling subsumes only those differences that can be expressed through capital committed before $Y$. An investor who learns $Y$ before choosing subscriptions can trade the underlying claims directly.

\section{New securities can eliminate demand for a fund}\label{sec:assets}

Consider a market in which the aggregate outcome is down or up with equal probability. In an up market one of $m\ge2$ sectors leads, each equally likely. Label the down state zero and the up states $1,\ldots,m$. Take $q=p$ for convenience. The investor forecasts the sector, the manager forecasts the market. Specifically, for $0<\rho,\gamma<1$,
\begin{align}
  w_0&=u,\quad w_j=(1-\rho)u+\rho e_j,\quad u=\1/m, \label{eq:sector}\\
  \E[Y\mid i]&=\gamma h_i,\quad h_0=-1,\quad h_j=1\quad (j>0),\qquad Y\in\{-1,1\}.\label{eq:sign}
\end{align}
Here $e_j$ is a coordinate vector. The investor's signal is uniform and independent of the aggregate outcome. In up markets the investor names the leading sector with probability $\rho+(1-\rho)/m$. The manager predicts the sign correctly with probability $(1+\gamma)/2$. Neither accuracy restricts the level of the other. The two signals need not be independent of each other.

Define the gain from knowing the manager's forecast alone and a critical level of accuracy by
\begin{align}
     d(\gamma)&=\tfrac12(1+\gamma)\log(1+\gamma)
                    +\tfrac12(1-\gamma)\log(1-\gamma),\label{eq:d}\\
     t_k(m,\rho)&=\min\left\{\frac{\rho}{2-\rho},
                       \frac{\rho(m-k)}{2k+\rho(m-k)}\right\},
                                  \quad 1\le k\le m. \label{eq:t}
\end{align}

\Needspace{5\baselineskip}
\begin{theorem}[Trading opportunities and fund demand]\label{th:sector}
Start with the safe asset and a traded claim on an up market. Add all sector claims in up markets. Keep the records \eqref{eq:sector}--\eqref{eq:sign} fixed, even when individual sector outcomes are not tradable. For log utility the following statements hold.
\begin{enumerate}[leftmargin=1.8em,itemsep=1pt]
\item With aggregate trading alone a single fund delivers $V_1=V_D=d(\gamma)$.
\item With sector trading, $V_D=d(\gamma)$ and $V_k=0$ exactly when $\gamma\le t_k(m,\rho)$ for $1\le k\le m$. A menu of $m$ unlevered funds delivers $d(\gamma)$.
\item In particular, for $0<\gamma\le\rho/(2m-2+\rho)$ every menu with fewer than $m$ funds has zero guaranteed incremental value. This holds although the manager's report realizes the entire log-score gain under direct purchase.
\end{enumerate}
\end{theorem}
\begin{proof}
In both markets let the investor multiply the initial optimal payoff by
\begin{equation}\label{eq:mult}
                             1+\gamma Yh_i.
\end{equation}
The investor initially spends one half in each aggregate branch at every $x$. Hence the new portfolio has unit price for every report. Its log gain depends only on $i,Y$ and averages to $d(\gamma)$ for every match. To bound all policies, use the law $P^0$ under which $X,Y$ are independent conditional on $i$. They are also unconditionally independent since $X$ does not predict the sign. Under $P^0$ the posterior updates exactly by the factor in \eqref{eq:mult}. The policy is then log optimal with both inputs. In the aggregate market the initial portfolio is cash for every investor and one fund implements it. In the sector market offer one fund for each initial position. The investor selects fund $x$ with the entire initial dollar.

For the positive-value test let $z_x$ now denote the simulated mean of the signed report, so $-1\le z_x\le1$. Any subset omitting zero passes using $z_x=\gamma$. Include zero and $\ell<m$ up states. Writing $\bar z=m^{-1}\sum_x z_x$, the equations are
\[
         \bar z=-\gamma,\qquad
         (1-\rho)\bar z+\rho z_j=\gamma
                    \quad(j\text{ in the selected set}).
\]
Every selected coordinate must equal $(2/\rho-1)\gamma$. The average of the rest must be $-\gamma[1+2\ell/(\rho(m-\ell))]$. Both must lie in $[-1,1]$, and these conditions suffice by taking all the remaining coordinates equal. The most restrictive choice is $\ell=k$. With all up states included the means conflict for every positive $\gamma$. Theorem~\ref{th:main} now gives \eqref{eq:t}, including the equality case. The cutoff for $m-1$ funds gives the last claim.
\end{proof}

The mechanism is visible in the investor's preferred trade. After good news the investor wants to expand existing positions in proportion to current holdings. These proportions depend on the sector signal. Adding a market index buys too little of the favored sector relative to the others. A private signal can also change the performance of that additive trade in ways the two records cannot identify. At sufficiently low precision, every set of subscriptions below the threshold can be made unattractive by some feasible overlap. The unfavorable match can differ across subscription rules. No single match makes the manager redundant for the investor with direct access.

There is no need to shrink research value as the market grows to make many funds indispensable. Holding $\gamma\le\rho/(2-\rho)$ fixed, \eqref{eq:t} gives
\[
 V_k=0\quad\Longleftrightarrow\quad
 \frac{k}{m}\le\frac{\rho(1-\gamma)}{\rho(1-\gamma)+2\gamma}
                     \qquad (1\le k\le m).
\]
With $m=20$, $\rho=.10$ and $\gamma=.05$, the investor keeps 90 percent of the up-market portfolio in the index and directs the remaining 10 percent to the favored sector. The manager is right 52.5 percent of the time. Even with unrestricted leverage, the tenth distinct strategy is the first that can create a positive guarantee. The direct fee ceiling is 12.50 basis points per investment period.

\section{Selecting the type that should trade}\label{sec:binarytest}

Suppose the manager's public table has already been verified. On each of $N$ independent links a custodian observes only $Z=XYH$. It must choose between the two type-specific mandates from Theorem~\ref{th:six}, now using a smaller multiplier $1+\eta YH$, $0<\eta<\gamma$. The realized mandate earns at least $d(\eta)/2$ exactly when the selected type has conditional score at least $\eta$. Failure means that the selected rule's expected log gain falls below the target.

\begin{proposition}[Price of an imprecise recommendation]\label{prop:majority}
For odd $N$ and $0<\gamma\le g_1$, majority vote minimizes the worst failure probability among all selectors of these two mandates from $Z$ alone. This probability, as a supremum, is
\[
  \Pr\!\left\{\operatorname{Bin}\left(N,\frac{1+\gamma-\eta}{2}\right)
                                  \le (N-1)/2\right\}.
\]
\end{proposition}
\begin{proof}
Both offers work for $|t|\le\gamma-\eta$. Beyond this interval the wrong sign fails. Since $Z$ is binary with mean $t$, the stated tail bounds majority failure and is approached at the boundary. To check sharpness while keeping the entire public table fixed, take $u_r=t/(1-2b^2/3)$ for every $r$. This gives $\E[XYH]=t$ and satisfies the box for $t$ in a neighborhood of both boundaries, since $b\le1/2$ and $\gamma\le1/7$. For opposite means just outside those boundaries the equal-prior likelihood ratio rule is majority, with equal error probabilities. The average error lower bounds any rule's worst error. Pass to the limit. For a positive boundary the tail decreases strictly with odd sample size. Adding two votes can reverse only a one-vote margin. At success probability $p>1/2$, the net reduction is $\Pr\{\operatorname{Bin}(N,p)=(N-1)/2\}\,p(2p-1)$.
\end{proof}

At $\gamma=.05$ and $\eta=.025$, a $1.56$ log basis point target requires 4,329 independent links for five percent worst failure among odd sample sizes. At 4,327 links the risk is just above five percent. Targeting the entire $6.25$ basis points with the same pair of designs leaves no room for sampling error. With 1,191 links the largest five-percent target from this rule is about $.0141$ log basis point. It matters whether the custodian sees the population or a short file. Section~\ref{sec:select} asks what changes when the institution can pay selectively for links to large exposures.

\subsection{A conservative test for one fund}

There is also a feasible single-fund screen. With a fixed $s$ and $T_N(\delta)=\alpha$, find the common signed score $g$ at which $B(s)-D(s)\delta=v$, replacing $\gamma$ by $g$ in \eqref{eq:armvalue}. Test separately within each spread level that the conditional success rate exceeds $(1+g)/2$. Use a level-$\alpha$ upper-tail binomial test conditional on each count and approve only when all pass. Then use the middle-file recommendation. If any rate is below the floor, approval requires that particular test to pass. If all meet the floor, the population gains are bounded below by \eqref{eq:armvalue} with $g$ and the actual middle mean, so the unconditional sign-error calculation controls false launch. The two cases are disjoint in the parameter space. The same observations can be used twice without adding the two error budgets.

For $s=.025$ and a target of five log basis points, the required hit rate is $.52398$. With exactly 397 observations per spread, a nonrandomized score screen requires at least 225 correct calls at each level. At true accuracy $.525$ the conditional probability of passing all three tests given those counts is only $.000148$. This particular conservative screen is far from the unrestricted ceiling. That gap cannot be attributed to a one-fund constraint alone.

\section{Departures from a proportional performance curve}\label{app:public}

Fix the empirical menu of Section~\ref{sec:public} with basis $L_1,\ldots,L_d$ orthonormal under the state probabilities. Compute
\[
   k_0=\frac1{\sqrt d}\min_{j,a,\ell\in\mathcal L':\ \E[L_j\ell]=1}
                                  \E[|\ell||R-a|],
\]
where $j$ ranges over the basis indices and $a$ ranges over the realized spread values. Every normalized $\ell$ has a coefficient of magnitude at least $1/\sqrt d$. Rescaling by this coefficient and using the weighted median property gives $\E[|\ell||R-a|]\ge k_0\|\ell\|_2$ for any $a$. The bound is useful when no nonzero traded direction is supported entirely at a single spread level.

Let $\|G'-G\|_\infty\le\delta$ for the conditional signed means. In the argument of Proposition~\ref{prop:public}, $|\E[\ell G']|$ is bounded above by $(\gamma/d_*+\delta/k_0)\E[|\ell||R-a|]$. The feasible radius for the $u$ box falls by at most $\delta/(1+b\|R\|_\infty)$. Therefore the fixed fund retains zero value at the full table $G'$ whenever
\[
 \frac{\gamma}{d_*}+\frac{\delta}{k_0}
       \le b\,\frac{1-\gamma\|H\|_\infty/\nu-\delta}{1+b\|R\|_\infty}.
\]
The matched guarantee still applies if the perturbed table meets the aggregate score floor. The original table has $\E[HG]=\gamma$, so that last condition restricts perturbations.

For the market, two spreads and the interaction, use the orthonormal basis from QR in that order. The four coordinate problems give $k_0=.0149872$ after taking the minimum and dividing by two. At $b=.5$ the inequality permits $\delta=.00142$, or $.071$ percentage point in each conditional positive-report probability. At $b=.1$ and $1$ the corresponding sufficient radii are $.0248$ and $.0364$ percentage point. These radii establish local robustness. They would be demanding precision targets if one had to estimate every cell. The implementable lower bound requires the score and the matched comparison alone.

\section{How much is direct access worth?}\label{sec:value}

We specialize to log utility to put the comparison in welfare units. Write $P$ for a law generated by \eqref{eq:C}, and $I_P(i;Y\mid X)$ for conditional mutual information in nats. In a complete market the price-weighted payoff of the log-optimal portfolio is the posterior state probability. Thus the value of perfect record linkage to the optimizer is closely connected to the entropy of the resulting posterior.

\Needspace{5\baselineskip}
\begin{proposition}[Direct value and implementation]\label{prop:upper}
For the original two records,
\begin{equation}\label{eq:UI}
         V_D=\min_P I_P(i;Y\mid X),\qquad
         V_{\min(m,n-1)}=V_D.
\end{equation}
If simulation fails on a set $S$, an unlevered investor can obtain a positive gain with $|S|-1$ funds.
\end{proposition}
\begin{proof}
For a fixed $P$, the investor who knows the law and both messages can choose price-weighted wealth $P(i\mid x,y)$, with zero components approached by limits. The log loss from any alternative is conditional relative entropy. Relative to the baseline this gives $I_P(i;Y\mid X)$, an upper bound for a guarantee. The minimization is the unique information problem of Bertschinger et al.\ (2014).

The dual problem gives an attaining portfolio (Makkeh et al., 2017, Corollary 3). Minimize
\[
         \sum_{xy}\sum_i P(i,x,y)
                    \log\frac{P(i,x,y)}{\sum_j P(j,x,y)}
\]
subject to both state-message records. Zero terms and empty cells contribute zero. There is a strictly positive feasible law using conditional independence given the state. Finite-dimensional convex optimality with affine constraints therefore gives multipliers $\ell_{ix},b_{iy}$ whose sum belongs to the subgradient of each cell's objective, extended by infinity outside the nonnegative orthant. Indeed the objective on a cell with vector $v$ is the supremum of $v^\top z$ over $\sum_i\exp(z_i)\le1$, by the log-sum inequality. A supporting $z$ must attain that supremum. Thus for positive $A_{xi}=\exp(\ell_{ix})$ and $B_{iy}=\exp(b_{iy})$ we have
\[
   \sum_i A_{xi}B_{iy}\le1,\qquad
   A_{xi}B_{iy}=P^*(i\mid x,y)\ \text{on occupied cells}
\]
for an optimum $P^*$. On an occupied cell every entry is positive because a finite support vector attains the supremum. An entry of zero with positive cell mass would require a zero exponential.

Spend $A_{xi}B_{iy}$ on each state $i<n$ and the rest on state $n$. This dominates the product in every state. The expected log of the product depends only on the two records. Under $P^*$ the budget binds on every occupied cell. Hence this rule achieves the upper bound.

For each $i<n$ let $M_i=\max_y B_{iy}$. One fund spends $B_{iy}/M_i$ on claim $i$ and the balance on claim $n$. An investor subscribes $A_{xi}M_i$ and puts any residual, possibly negative, in claim $n$. This gives the prescribed plan. Alternatively one fund per $x$ implements it. The use of $n-1$ funds is a direct consequence of the product form.

On $S$ solve the conditional problem with prices normalized on $S$. The initial log portfolio spends $r_x(S)=\sum_{i\in S}r_{xi}$ there. Replace only that part by the conditional rule with the same spending. Its gain is the conditional guarantee times $p(S)$. By the first equality in \eqref{eq:UI} applied on $S$, a zero conditional guarantee would give a minimizing law with $i$ and $Y$ conditionally independent given $X$ on $S$. The resulting kernel $\Pr(Y=y\mid X=x,i\in S)$ would simulate the manager in every state of $S$, contradicting the failed test. If the residual personal book contains a short position, mix the whole plan with enough of the initial portfolio to make the personal book nonnegative. This works uniformly over the finitely many positive initial positions. All subscriptions are nonnegative, and concavity preserves strict improvement.
\end{proof}

In particular, a lower bound on $V_k$ with signed outside trading is
\begin{equation}\label{eq:subset}
     \max_{S:\ 1\le |S|\le k+1}
       p(S)\min_{P} I_P(i;Y\mid X,i\in S).
\end{equation}
The within-set experiment uses the same two conditional records. It is feasible because the adversary's choices on distinct states are independent restrictions. A profitable test can thus be translated into a portfolio, a welfare bound, and a reservation fee. The bound may understate the value of a fund trading across many such sets.

\section{When does the client sign?}\label{sec:timing}

Consider a standing instruction approved before $X$ arrives. The initial approval binds future trades. Now suppose the client learns before signing that $X$ belongs to a nonempty set $G$ and seeks a guarantee conditional on that event. The direct policy may still use the exact $x$ and $y$ at execution. Each adverse conditional law must extend to both original records. Write $V_D(G)$ for the supremum of \eqref{eq:criterion} with expectations conditional on $X\in G$. Denote by $\C_i|_G$ the restrictions of the matrices in $\C_i$ to rows in $G$.

\Needspace{5\baselineskip}
\begin{proposition}[Interim purchase]\label{prop:interim}
In the complete market $V_D(G)>0$ if and only if $\bigcap_i \C_i|_G$ is empty. In the sector market set $a=|G|/m$ and $b=\rho+(1-\rho)a$. Then
\begin{equation}\label{eq:interim}
          V_D(G)=0\quad\Longleftrightarrow\quad
                     \gamma\le 1-\frac{2ab}{a+b}.
\end{equation}
Throughout the region $0<\gamma\le\rho/(2m-2+\rho)$ in which all $m$ funds are needed for a positive ex ante gain, every proper cell of every partition has zero direct conditional value.
\end{proposition}
\begin{proof}
The probability of $G$ is fixed across matches. Repeat the proof of Lemma~\ref{lem:projection} with the coordinate vectors for $G$ as the columns of $A$. The resulting trades can choose any direction separately for each retained message, and rows outside $G$ are immaterial. A common restriction annihilates all marginal trades. Otherwise separation gives a strict conditional improvement.

In the sector market a feasible common vector of signed means on $G$ can be averaged over simultaneous permutations of the messages and up states in $G$. Convexity then gives a constant $z$ on $G$. The remaining rows may vary by state. In state zero, $G$ has mass $a$. In a selected up state it has mass $b$, and in any other up state it has mass $(1-\rho)a\le b$. The constraints on $z\in[-1,1]$ are
\[
       |-\gamma-az|\le1-a,\qquad
       |\gamma-bz|\le1-b.
\]
The smaller positive-branch mass weakens the latter constraint since the remaining rows may also take the value $z$. For a weight $w$ and target mean $v$ the interval is $[1-(1-v)/w,-1+(1+v)/w]$ intersected with $[-1,1]$. Each contains $v$. Thus overlap is equivalent to the lower endpoint for the up branch lying below or at the upper endpoint for the down branch. This gives \eqref{eq:interim}. For a proper cell, $a\le(m-1)/m$ and $b\le1$, so the cutoff is at least $1/(2m-1)\ge\rho/(2m-2+\rho)$.
\end{proof}

This comparison isolates an assumption about commitment. The same conditional policy can be evaluated against different worst matches in different cells. Those adverse choices need not fit together in a single joint history. This is the familiar consistency issue for nonrectangular sets of priors (Epstein and Schneider, 2003). A plan free to keep the earlier instruction can continue to earn its ex ante guarantee. A manager selling to clients who demand a fresh guarantee after learning their type cannot count on that willingness to pay. By contrast, under the known law $P^0$ every individual message in the sector economy gives the direct buyer the same gain $d(\gamma)$.

\section{How much is account execution worth on equity returns?}\label{sec:measurement}

Three objects enter the comparison. Returns discipline attainable payoffs. A reconstructed or posited signal record determines how research relates to those payoffs. A guarantee then prices execution conditional on the record. An estimated policy can perform poorly outside the estimation sample even though a direct buyer could always choose to copy a fund.

\subsection{Two records that can be reconstructed}

Use Kenneth French's monthly US market excess return $M$ and value-weighted ten-industry portfolios from July 1926 through October 2026. Let $S$ be HiTec less Utils and $T$ Enrgy less NoDur. Divide all three excess payoffs by one plus the monthly bill return. Subtract each discounted payoff's sample mean in the estimation window. This prices the innovations at zero under the sample distribution and removes unconditional premia. We also evaluate fitted trades on the original discounted excess returns.

For the investor take the sign of the sum of the previous twelve monthly $S$ returns, and for the manager the corresponding market sign based on $M$. Use raw spreads before discounting for these sums. Both end in month $t-1$. Zero counts as positive. Classify each current month by the three raw signs $(M,S,T)$. For each of the eight cells use its frequency and three conditional mean discounted returns, centered as above. Only cash and the three resulting return vectors trade. Replacing returns with cell averages removes within-cell risk. Both signal rules are public. We can compute the joint table and then ask what would be lost if the dates were withheld.

There are 1,192 observations after forming the signals. The sector rule gets 52.01 percent of signs right and the market rule 59.48 percent. Always predicting an up market would give 60.49 percent. The market rule gives a positive report 73.32 percent of the time. At zero radius we use the observed conditional joint tables. For a positive radius, hold both state-message margins fixed and allow the joint probabilities $P$ to differ from the fitted table $\widehat P$ subject to one budget across the eight states,
\[
 \tfrac12\sum_{i,x,y}|P(i,x,y)-\widehat P(i,x,y)|\le\delta .
\]
The execution premium is the direct guarantee less the one-fund guarantee at that radius. Separate records admit every pairing. For comparison we also splice the two records together assuming conditional independence, a different known law at distance $.1272$ from the empirical match.

For each message pair restrict the total position in the innovations by
\[
           |\theta_M|+2|\theta_S|+2|\theta_T|\le L .
\]
This counts both legs of a spread. The same limit applies to the outside option. It constrains the combined account after trading, leaving subscription weights free. The $L=\infty$ rows in Table~\ref{tab:market} impose only positive wealth. In the uncapped matched case a computed direct portfolio uses gross positions above nine times wealth.

\begin{table}[htbp]
\centering
\caption{One fund versus two strategies in the eight-cell market. Values are monthly certainty-equivalent gains over the private book, $10^4(e^V-1)$. The middle columns use interval midpoints. The last column bounds the difference with outward rounding.}
\label{tab:market}
\small
\begin{tabular}{llrrr}
\toprule
$L$ & Record & One & Two or feed & CE loss with one\\
\midrule
1 & Matched &18.37&18.38&$[.001,.005]$\\
  & $\delta=.02$&18.08&18.08&$[0,.001]$\\
  & Separate&18.08&18.08&$[0,.001]$\\
\addlinespace
2 & Matched&31.22&31.24&$[.022,.026]$\\
  & $\delta=.01$&27.52&28.04&$[.519,.523]$\\
  & $\delta=.02$&26.48&27.00&$[.517,.522]$\\
  & Separate&26.35&26.35&$[0,.001]$\\
  & Known independence&31.37&34.90&$[3.523,3.527]$\\
\addlinespace
$\infty$ & Matched&57.81&58.27&$[.448,.461]$\\
  & $\delta=.02$&43.22&43.27&$[.048,.059]$\\
  & Separate&34.12&34.75&$[.624,.636]$\\
\bottomrule
\end{tabular}
\end{table}

Two strategies suffice because each can implement one client's contingent plan. With $L=2$ the log premium at $.02$ is between $.516$ and $.520$ basis points. At either endpoint it is below $.026$. At an extra processing charge of $.25$ log basis point, the investor prefers direct execution only at the middle of these three comparisons, provided both purchases are worthwhile and a second fund costs more than the charge. There is a tangible difference in orders. Upon a positive manager report the fitted direct rule at $.02$ buys about $.19$ of the energy spread per dollar for the positive client message and shorts $.27$ for the negative one. The one-fund rule has small long exposures for both, about $.14$ and $.03$. These are feasible policies close to the optima. Optimal weights need not be unique.

A matched record need not resemble conditional independence. At $L=2$, imposing independence on these same margins prices tailoring at over 3.5 basis points, far above the matched calculation. The signs of the changes in the premium between the endpoints and $.02$ reverse without a leverage limit. The radius governs the reliability of the record. Financing governs which orders can exploit it.

\subsection{Do these differences survive sampling?}\label{sec:validation}

First hold prices, payoffs and the investor frequencies fixed. In each state form a two-sided Clopper--Pearson interval for $\Pr(Y=+\mid i)$, with tail probabilities $.05/16$. This gives simultaneous coverage of at least 95 percent under independent sampling conditional on the state counts. It is a sensitivity benchmark for overlapping signals. The eight intervals overlap on $[.70390,.75164]$ up to rounding. A manager who reports a positive sign with probability $.73$ independently of everything is admissible. Under separate records both robust values are therefore \emph{exactly zero}. With each endpoint moved only a quarter of the distance from the point estimate toward the interval endpoint, the $L=2$ one- and two-strategy guarantees fall from about $26.32$ each to $3.55$ and $3.61$ log basis points. At half the distance each is below $.005$. Shrinking the intervals in this way has no stated coverage.

Second, resample the monthly vectors containing the two formed signals, cell and realized returns in circular blocks of 24 months. Refit the tables and payoffs in 199 draws. At $L=2$ the premium at $.02$ strictly exceeds both endpoint premia in 29 draws. In 166 it is smaller than at least one endpoint. The numerical intervals do not resolve four orderings. Only seven draws certify the two switches at a fixed extra charge of $.25$ log basis points. This is a stability check on a selected comparison. It gives little reason to treat the sample ordering as a regularity.

Third, fit portfolios to the first 600 signal months and freeze them for the next 120. Expand the estimation window and repeat, with 112 months in the last block. Evaluate both policies at each realized message pair on the actual three discounted returns, including within-cell variation. Table~\ref{tab:walk} reports the direct policy less the one-fund policy over 592 months. One evaluation subtracts the training means to match the innovation convention. The other uses ordinary excess returns.

\begin{table}[htbp]
\centering
\caption{Forward evaluation from July 1977 through October 2026. Monthly mean log differences in basis points, $L=2$. Parentheses give descriptive Bartlett HAC standard errors with 12 lags.}
\label{tab:walk}
\begin{tabular}{lrr}
\toprule
Training record & Less training means & Ordinary excess returns\\
\midrule
Matched & $-17.72\ (8.02)$ & $-44.36\ (8.96)$\\
$\delta=.02$ & $4.68\ (6.58)$ & $-11.54\ (6.53)$\\
Separate & $-0.20\ (0.57)$ & $-0.92\ (0.77)$\\
\bottomrule
\end{tabular}
\end{table}

The extra flexibility did not produce a reliable realized advantage. The matched direct rule did particularly poorly. The differences include estimation risk, changes in pricing and approximation error from the eight cells. The nested opportunity sets imply that a client with accurate inputs can copy the fund. They do not imply that a client optimizing on an estimated joint table will choose to copy it. The five evaluation windows use the same evolving series. Standard errors do not adjust for model selection. Neither exercise establishes that actual institutions would pay the sample premium.

\subsection{Removing the state bins}\label{sec:unbinned}

With a distinct state for each historical month, empirical conditional messages would be point masses and matching would be known. Instead use all 1,204 discounted, centered payoff triples $r_i$ unchanged and posit two stochastic signal records. Let $B_i=\beta r_{iS}$, $w_{ix}=(1+xB_i)/2$, and $\E[Y\mid i]=\gamma\operatorname{sign}(r_{iM})$. Then $W_x^0=1+xB$ exactly. For $\beta=.5$ the cross-month standard deviation of this private tilt is $.0290$. No product of two returns is added. This comparison keeps the manager's 52.5 percent conditional accuracy from Appendix~\ref{sec:assets} while giving up the favorable spanning structure. We allow signed trading and positive wealth, using conditional independence as the center.

\begin{table}[htbp]
\centering
\caption{Unbinned market and industry payoffs with imposed signal records. Monthly CE gains in basis points at $\beta=.5$, $\gamma=.05$. Rows use the same 1,204 payoffs and two signal margins.}
\label{tab:unbinned}
\begin{tabular}{lrrr}
\toprule
Record & One & Two or feed & CE loss with one\\
\midrule
Known independence & 6.25 & 6.25 & $[0,.004]$\\
$\delta=.02$ & 4.54 & 4.55 & $[.009,.018]$\\
Separate & 2.49 & 2.50 & $[.004,.013]$\\
\bottomrule
\end{tabular}
\end{table}

In Table~\ref{tab:unbinned}, the bulk of the loss comes from imprecise matching and limited trading opportunities. Tailoring recovers very little. At separate records the two-strategy log gain is about 6.09 basis points for $\beta=.1$ and below $.040$ for $\beta=1$. At $\beta=.5$ changing the imposed accuracy to 51 percent leaves less than $.005$ basis point, while 54 percent gives roughly 11.72 basis points.

For the cutoff calculation in Table~\ref{tab:windows}, use separate records. Appendix~\ref{app:solver} gives the linear programs for these two messages. A fair independent call neutralizes all trades at zero precision. Mixing it with a neutralizing match at any higher precision therefore covers every lower precision.

\begin{table}[htbp]
\centering
\caption{Where can direct value be positive while one fund has zero value? Separate records, unbinned payoffs. Accuracy is $100(1+\gamma)/2$. The lower endpoint is excluded and the upper included, before rounding. The last column bounds the entire direct log gain in the interval, in basis points.}
\label{tab:windows}
\begin{tabular}{rrrr}
\toprule
$\beta$ & Direct cutoff (\%) & One-fund cutoff (\%, bracket) & Upper bound\\
\midrule
.1 & 50.24457 & $[50.24480,50.24481]$ & .033\\
.5 & 51.19758 & $[51.19892,51.19893]$ & .192\\
1 & 52.33820 & $[52.34122,52.34124]$ & .442\\
\bottomrule
\end{tabular}
\end{table}

For the bound, let $\gamma_D$ be the direct cutoff. Mix a match neutralizing all direct trades there with weight $(\gamma-\gamma_D)/(1-\gamma_D)$ on a perfect manager. The first component gives any plan at most zero incremental value. The second gives at most $\log 2$, since even the complete market has at most one bit of additional information and the private book already equals the complete-market optimum. This gives the analytical envelope in the last column. The payoff restrictions make it loose. A direct numerical upper bound using Appendix~\ref{app:solver} is below $.00003$ log basis point throughout each of the three windows. We bound the value just above the computed upper endpoint in signed precision and use monotonicity. A higher-precision binary report can be flipped independently with the probability that reproduces a lower precision. The resulting matches are admissible at that lower precision. Taking conditional averages of the flipped trades removes private randomization by concavity. Thus the direct guarantee is weakly increasing in precision.

At the baseline tilt the accuracy window is just $.00135$ percentage point wide. The threshold is an existence result here, a poor guide to choosing a fund count from a short sample.

The twenty-sector example in Appendix~\ref{sec:assets} illustrates the sampling issue. Equation~\eqref{eq:t} gives $t_{10}=1/21$. Reducing the hit rate from $.525$ to $(1+1/21)/2$ removes the tenth fund's gain. Estimating one conditional probability to within that difference of $1/840$ would take about $675{,}964$ independent observations under the normal approximation $1.96^2(.525)(.475)/(1/840)^2$. A common parametric forecast across states reduces the data requirement by pooling observations, at the cost of a restriction on the manager's forecasts. It does not follow from an overall hit rate. In applications without a defensible common model, the informative procurement comparison is a range of cost differences over plausible matches and margins, including the possibility that neither product is worth purchasing.

\section{Computing the price of one common return}\label{app:solver}

\paragraph{Inputs and units.} Use the market factor and the first monthly (value-weighted) panel of the ten-industry file in the French data library, 202610 vintage. Returns in percent are converted to fractions. The replication package contains the code and the eight-cell sufficient statistics. The binary signs are stored in the order $+,-$. Let $r_i$ span the zero-price return vectors, centered and orthonormal under $p$. Numerically the coefficient unit is $.01$. The log values in the replication tables multiply natural logs by $10^4$. A CE improvement over the private benchmark uses $10^4(e^V-1)$ and a proportional access fee uses $10^4(1-e^{-V})$.

\paragraph{Worst law.} Write $b_i=\E[X\mid i]$, $g_i=\E[Y\mid i]$ and $z_{xi}=g_i+(x-b_i)u_i$. Intersecting the two boxes $|z_{xi}|\le1$ yields an interval for $u_i$. A displacement from its reference $\hat u_i$ costs $p_i(1-b_i^2)|u_i-\hat u_i|/2$. Set $d_{xi}=\frac12\log(W_{x,+}(i)/W_{x,-}(i))$. The slope of expected gain with respect to $u_i$ is $p_i(1-b_i^2)(d_{+,i}-d_{-,i})/2$. Move in the adverse direction in descending order of $|d_{+,i}-d_{-,i}|$ until the budget or the intervals are exhausted. An exchange of equal spending across two out-of-order movements proves optimality. This costs $O(n\log n)$ after computing the payoffs. At separate records, a band on $g_i$ instead gives a two-dimensional polygon for the pair of conditional means. Test its vertices in each state.

\paragraph{Portfolios.} Write the contingent wealth as
\[
         W^0_x(i)+r_i^\top(C_x+yD_x).
\]
The private optimum solves the conditional log problem. With a gross limit its residual error is bounded by maximizing its tangent over the weighted absolute-value ball. This error is subtracted from the lower bound. Two funds leave both rows of $D$ free. One fund imposes $D_-=tD_+$ or $D_+=tD_-$ for $|t|\le1$, covering all signed positions including a zero row. At a feasible trial point evaluate the worst law and its gradient. The value at that point is a lower bound for the relevant problem. A tangent for that law is an upper bound on the guarantee at \emph{every} feasible policy, by concavity and minimization over laws. Trial points for an upper plane need only be solvent. The plane remains valid in every subsequent ratio interval.

\paragraph{Bounding the nonconvex choice.} For each chart, orthant of its reference row and interval $[l,u]$, enclose the other row coordinatewise between $lD_{\rm ref}$ and $uD_{\rm ref}$, reversing the inequalities on negative coordinates. This relaxation allows a different ratio on each coordinate. Maximize the minimum of accumulated planes over that polyhedron with the exposure constraints. The resulting linear program bounds the entire interval. Each component of a unit-price positive portfolio in the orthonormal basis is an expectation of that return under probability weights $p_iW(i)$. Hence twice the largest absolute component of the return is a safe bound for the deviations and half differences. Positivity may be relaxed in the upper program. For lower bounds project onto a common ratio and shrink toward a feasible cash or private book to enforce the limits and strict solvency.

To check upper bounds, take the nonnegative cut multipliers returned by the linear program, normalize them to sum to one, and add nonnegative multiples of the constraint slacks to this convex combination of the original planes. Maximize the residual affine expression over the coefficient box. This gives an upper bound even with imperfect cancellation of the gradient. Bisect intervals that can still improve on the best feasible plan, adding cuts across all nodes. The computation stops on the observed upper-minus-lower gap. With $d$ independent returns there are $2^{d+1}$ initial charts and orthants, $4d+1$ variables in the master, and $2d$ interval rows in addition to cuts, coefficient bounds and exposure restrictions. We record numerical gaps and solve counts for each case. A separate linear program in joint probabilities reprices both feasible rules in all 40 historical specifications.

\paragraph{Cutoffs for Table~\ref{tab:windows}.}
Let $h_i=\operatorname{sign}(r_{iM})$, $g_i=\gamma h_i$ and $b_i=B_i$. Private wealth $1+xB_i$ cancels the same factor in the probability of $x$. With nonnegative subscriptions summing to one and difference $t$, a match makes every fund direction have zero derivative exactly when
\[
 \sum_i p_i r_i\{\gamma h_i+(t-B_i)u_i\}=0,\qquad
 |\gamma h_i+(x-B_i)u_i|\le1\quad(x=\pm1).
\]
Indeed, the vector on the left is proportional to the derivative for the difference in the fund's two trades. The private optimum already prices the common component. If feasible, concavity rules out any gain. Otherwise strict separation of the compact convex set of derivatives from zero gives a profitable small trade.

For a fixed direction the worst derivative is a sum of minima over the individual $u_i$ intervals. Its slope can change only at $t=B_i$, since the coefficient of $u_i$ changes sign only there. It suffices to check these knots and $t=\pm1$. Reversing the trade covers two negative subscriptions. With opposite signs, the coefficient $a_+(1-B_i)-a_-(1+B_i)$ has constant sign within each such quadrant. The worst derivative is linear there and the two bounding axes suffice. For direct execution both axis equations must hold with the same $u_i$.

Maximize $\gamma$ under the two axis equations for the direct cutoff. For the fund, maximize on one candidate direction and verify feasibility $10^{-7}$ below it on all 1,199 directions, up to solver tolerance. A shared variation budget requires the portfolio bounds above.

\paragraph{Computational tools.} OpenAI Codex (GPT-6, OpenAI) assisted with code development and testing. The scripts compute the results from the model parameters and return series. In particular, \texttt{region.py} computes the grid in \texttt{REGION.csv} and \texttt{figure.py} plots it with Matplotlib. The replication package records software versions and includes a separate verification of the matched-purchase test from the four joint signal cells.

\end{document}